\documentclass[sigconf,screen,nonacm]{acmart}

\setcopyright{none}
\acmDOI{}
\acmISBN{}
\AtBeginDocument{%
  }

\usepackage{stmaryrd} 
\usepackage{mathtools} 
\usepackage{xcolor}
\definecolor{codebg}{RGB}{245,245,245}
\usepackage{listings}
\begin{document}

\title{Abstract Interpretation for Linear Temporal Logic Semantics: Syntax-Directed Congruences for Temporal Verification}

\author{Zayn Wang}
\email{zayn.w@nyu.edu}
\orcid{0009-0006-4133-8181}
\affiliation{%
  \institution{New York University}
  \city{New York}
  \state{NY}
  \country{USA}
}

\author{Patrick Cousot}
\email{pcousot@cs.nyu.edu}
\orcid{0000-0003-0101-9953}
\affiliation{%
  \institution{Courant Institute, New York University}
  \city{New York}
  \state{NY}
  \country{USA}
}
\begin{abstract}
We construct finite-index monoid congruences directly from linear temporal logic (LTL) formulae over finite and infinite words. Our Until rule records the first occurrence of each suffix class, enabling substitution of equivalent blocks in finite and infinite concatenations. We prove size bounds and exhibit a fixed-alphabet family with doubly exponentially many syntax-directed classes and polynomially many automaton-induced classes.

Using closed linked pairs, we develop sound, terminating interval analyses of maximal program traces. In a worked example, the coarsest adequate quotient identifies two histories whose states share one interval box in the forward analysis. This box admits a spurious counterexample. The forward analysis verifies the property with a finer quotient, and a partitioned backward analysis verifies it with the coarsest quotient.
\end{abstract}

\ccsdesc[500]{Theory of computation~Formal languages and automata theory}
\ccsdesc[500]{Theory of computation~Logic and verification}
\ccsdesc[500]{Theory of computation~Modal and temporal logics}
\ccsdesc[500]{Theory of computation~Abstraction}
\ccsdesc[500]{Theory of computation~Program semantics}

\keywords{$\omega$-regular languages, Temporal Properties, Linear Temporal Logic, Abstract Interpretation}

\maketitle

\newtheorem{remark}{Remark}[section]
\newcommand{\labelprf}[1]{\hypertarget{#1}{}}
\newcommand{\refprf}[1]{\hyperlink{#1}{Appendix~\ref*{apx:prfs}}}

\newcommand{\Pc}{{\mathbb{P}\mathrm{c}}}
\newcommand{\sem}[1]{{\llbracket {#1} \rrbracket}}
\newcommand{\lat}[1]{{\mathsf{at}\sem{#1}}}
\newcommand{\laf}[1]{{\mathsf{af}\sem{#1}}}
\newcommand{\lin}[1]{{\mathsf{in}\sem{#1}}}
\newcommand{\cb}[1]{\texttt{#1}}
\newcommand{\Vars}{\mathbb{V}}
\newcommand{\Vals}{\mathbb{Z}}
\newcommand{\Labs}{\mathbb{L}}

\newcommand{\aexp}{A}
\newcommand{\bexp}{B}
\newcommand{\Stm}{S}
\newcommand{\Sl}{\mathit{Sl}}
\newcommand{\Prog}{P}
\newcommand{\cbx}{\cb{x}}
\newcommand{\cwhile}[1]{\cb{while(}{#1}\cb{)}}
\newcommand{\cif}[1]{\cb{if(}{#1}\cb{)}}
\newcommand{\cbk}[1]{\cb\{{#1}\cb\}}
\newcommand{\cmn}[2]{{{#1}\mathrel{\cb{-}}{#2}}}
\newcommand{\cpl}[2]{{{#1}\mathrel{\cb{+}}{#2}}}
\newcommand{\clt}[2]{{{#1}\mathrel{\cb{<}}{#2}}}
\newcommand{\cgt}[2]{{{#1}\mathrel{\cb{>}}{#2}}}
\newcommand{\cnand}[2]{{{#1}\mathrel{\cb{NAND}}{#2}}}
\newcommand{\cassign}[2]{{{#1}\mathrel{\cb{=}}{#2}\cb;}}

\section{Introduction}\label{sec:intro}

In the program of Section~\ref{sec:eval}, an execution may pass
through a positive or a negative marker before entering a loop.
The property requires that an execution that visits either marker
never subsequently reach $z$, the label of a branch guarded by
$x=0$. On their first visit to the loop header, positively and
negatively marked executions have $x=1$ and $x=-1$, respectively.
The loop preserves the sign of $x$, so neither can reach $z$.

The property treats the two markers alike, so its six-element canonical
quotient puts both histories in the same class. The forward
analysis stores one interval box for that class at the loop
header. Its $x$ interval is $[-1,1]$, which makes a visit to $z$
after a marker appear feasible.

Both the 815-element syntax-directed quotient and a 10-element
quotient induced by a five-state monitor distinguish the positive-
and negative-marker prefixes. With either quotient, forward interval
analysis excludes zero from both marked boxes and verifies the
property.

We study how temporal quotienting and numerical abstraction
interact when verifying linear temporal logic (LTL) properties
over finite and infinite maximal executions.

First, we introduce structural syntactic congruences (SSC).
The construction computes a finite-index monoid congruence
directly from the formula by combining the quotients of immediate
subformulae. With the alphabet and generator representatives fixed,
a local edit permits reuse of quotient tables for unchanged
subformulae. For a fixed continuation, each suffix class in
the rule for $\varphi\mathbin{\mathbf U}\psi$ has one of three
outcomes. It discharges the obligation if $\psi$ holds, fails
if neither operand holds, and leaves the obligation pending
otherwise. Repeated occurrences of a class have the same
outcome, so retaining only its first occurrence preserves
the first discharge or failure, if one occurs.

We prove that equivalent blocks can be substituted in finite
and infinite concatenations without changing satisfaction.
We give an effective enumeration procedure and explicit
size bounds, and exhibit a fixed-alphabet family for which SSC
has doubly exponentially many classes and an automaton-induced
quotient has polynomial size.

Second, we instantiate the closed linked-pair abstraction
of Hofmann and Chen~\cite{hofmann2014abstract} with
property-adequate quotients. We show that it represents
the target property exactly and gives a sound inclusion
test for the maximal traces of a program.

Third, we develop two state-correlated abstractions,
IIP and IVF, and give sound, terminating interval analyses
based on them. In the worked example, the canonical quotient
merges the two marked histories in forward IIP. Backward IVF
uses the same quotient and verifies the property by
distinguishing negative, zero, and positive values of $x$.

Section~\ref{sec:prelim} defines the trace and property
semantics. Sections~\ref{sec:cong} and~\ref{sec:ili}
develop the quotients and linked-pair abstraction.
Sections~\ref{sec:state-idempair}--\ref{sec:eval}
develop the analyses and present the worked example.

\section{Preliminaries}\label{sec:prelim}

\subsection{Program Syntax and Labels}\label{ssec:syn-lab}

\subsubsection{Syntax of Programs} 

\begin{definition}[Syntax of Programs]\label{def:syntax}
Let $\cbx \in \Vars$ be a variable with the constant value $\sigma(\cbx) \in \Vals$; for specification, we use integers. Consider a small imperative language syntax defined as:
\begin{itemize}
  \item An arithmetic expression is the integer $\cb1 \triangleq 1 \in \Vals$, a variable $\cbx \in \Vars$, or the difference of two arithmetic expressions:
  $\aexp \Coloneqq \cb{1} \mid \cbx \mid \cmn{\aexp_1}{\aexp_2}$.
  \item A Boolean expression is a less-than comparison between two arithmetic expressions, or the NAND of two Boolean expressions:
  $\bexp \Coloneqq \clt{\aexp_1}{\aexp_2} \mid \cnand{\bexp_1}{\bexp_2}$.
  \item A statement is a skip, an assignment, a conditional, a while loop, or a block containing a statement list:
  $\Stm \Coloneqq \cb{;} \mid \cbx \mathrel{\cb{=}} \aexp\cb{;} \mid \cif\bexp\Stm \mid \cwhile\bexp\Stm \mid \cbk\Sl$.
  \item A statement list is an empty list $\epsilon$, or a statement list followed by a statement:
  $\Sl \Coloneqq \epsilon \mid \Sl\,\Stm$.
  \item A program is a statement list:
  $\Prog \Coloneqq \Sl$.
\end{itemize}\end{definition}
We use other integer constants with parentheses as syntactic abbreviations. For example, $\cb0 \triangleq \cmn{\cb1}{\cb1}, \cb2 \triangleq \cmn{\cb1}{\cb(\cmn{\cb(\cmn{\cb1}{\cb1}\cb)}{\cb1}\cb)}$, where the soundness of the definition can be proved by induction on the syntax. We define $\cgt{\aexp_1}{\aexp_2} \triangleq \clt{\aexp_2}{\aexp_1}, \cpl{\aexp_1}{\aexp_2} \triangleq \cmn{\aexp_1}{\cb(\cmn{\cmn{\cb1}{\cb1}}{\aexp_2}\cb)}$, etc.

The set of program components of $P$ is $\Pc_P \triangleq \mathbb{S}_P \cup \mathbb{S}\mathrm{l}_P \cup \{P\}$ where $\mathbb{S}_P$ is the set of statements and $\mathbb{S}\mathrm{l}_P$ is the set of statement lists. We omit $P$ in $\Pc_P$ as $\Pc$ when the context makes it clear which program $P$ is specified. Program components are occurrences in the abstract syntax tree of $P$,  including empty statement lists. Distinct occurrences may have identical syntax.

\subsubsection{Labels of Programs} We use labels defined in Def.~\ref{def:lab} to specify the program points or components within a program. For any $c \in \Pc$, there exists an associated label at $c$, specified by $\lat{c}$ \cite{cousot2019syntactic}.

Because labels are finitary for any finitary-syntax program, finitary ordinals are used to identify labels in a program. The inductive definition is based on the program's syntax \cite[Section~4.1]{cousot2021principles}. For example, for any program $P$:
\begin{verbatim}
l_1: { x = 1;
l_2:   while (x > 1 - 1) 
l_3:   { if (x < 1 - (1 - 1 - 1))
l_4:       x = x - 1;
       }
     }
l_5: ;
l_6:
\end{verbatim}
where \verb`l_n` is corresponding to $\ell_{\verb`n`}$ for the component start at that line with an ordinal \verb`n`. The curly braces are not classically linted to align the label in the statement list. We write $${}^{\ell_1}\cassign{\cbx}{\cb1} {}^{\ell_2}\cwhile{\cgt{\cbx}{\cb0}} {}^{\ell_3}\cif{\clt{\cbx}{2}} {}^{\ell_4}\cassign{\cbx}{\cmn{\cbx}{\cb1}} {}^{\ell_5}\cb; {}^{\ell_6}$$ in short, which can be defined as explicit labeling \cite[Section~4.2.3]{cousot2021principles}. We assume that labels are distinct except for the identifications in Def.~\ref{def:lab}.

With Def.~\ref{def:inlabs} specifying all labels inside a component as in-labels, we define the labels of a program $P$ as $\Labs_P \triangleq \lin{P} \cup \{\laf{P}\},$ or $\Labs$ if the context is clear.

\subsection{Concrete and Structural Maximal Trace Semantics}\label{ssec:cmt-smt}

\newcommand{\Envs}{\mathbb{E}}
\newcommand{\Stts}{\mathbb{Q}}
\newcommand{\Bools}{\mathbb{B}}
\newcommand{\Ords}{\omega}
\newcommand{\true}{\mathrm{tt}}
\newcommand{\false}{\mathrm{ff}}
\newcommand{\cp}[1]{{\langle {#1} \rangle}}
\newcommand{\aintp}[1]{{\mathcal{A}\sem{{#1}}}}
\newcommand{\bintp}[1]{{\mathcal{B}\sem{{#1}}}}
\newcommand{\len}[1]{{\operatorname{len}(#1)}}
\newcommand{\fst}[1]{{\operatorname{fst}(#1)}}
\newcommand{\lst}[1]{{\operatorname{lst}(#1)}}
\newcommand{\Trcs}{\mathbb{T}}
\newcommand{\Sem}{\mathcal{S}}
\newcommand{\tcdot}{\mathbin{\overset{\frown}{.}}} 
\newcommand{\assign}{\mathsf{assign}}
\newcommand{\test}{\mathsf{test}}
\newcommand{\ntest}{\overline{\mathsf{test}}}

\subsubsection{Concrete Operational Semantics} For any program $P$, a concrete environment $\sigma \in \Envs_P \triangleq \Vars_P \to \Vals_P$ is a function from variables to values (integers). A concrete program state $s \in \Stts_P \triangleq \Envs_P \times \Labs_P$ is an environment $\sigma \in \Envs_P$ associated with a program label $\ell \in \Labs_P$, i.e. a tuple $\cp{\sigma, \ell}$, or $\sigma^\ell$ in short. We write $\Envs, \Stts$ for environments and states without $P$ if the context is clear.

We interpret the arithmetic and boolean expressions in the Definition~\ref{def:syntax} with states and environments $\sigma$. For example, the interpretation of an arithmetic expression $\aintp{\cbx}\sigma = \sigma(\cbx)$, and a boolean expression $\bintp{\cgt{1}{0}}\sigma = \true.$ The formal definition is in Def.~\ref{def:exp-intp}. Then define the operational transition semantics for any program $P$ by defining the one-step relation $\to_P \subseteq \Stts \times \Stts$:

\begin{definition}[One-step Transition]\label{def:trans}
The transition, i.e., the one-step relation, is defined inductively: \begin{itemize}
  \item For an assignment $\Stm \Coloneqq \cassign{\cbx}{\aexp}$, $\sigma_0^{\lat{\Stm}} \to_P \sigma_1^{\laf{\Stm}}$ s.t. $\sigma_1 \triangleq \sigma_0[\cbx \mapsto \aintp{\aexp}\sigma_0].$
  \item For a skip $\Stm \Coloneqq \cb;$, $\sigma^{\lat{\Stm}} \to_P \sigma^{\laf{\Stm}}$.
  \item For a conditional $\Stm \Coloneqq \cif{\bexp}\Stm_t$: \begin{itemize}
    \item If $\bintp{\bexp}\sigma = \true$, $\sigma^{\lat{\Stm}} \to_P \sigma^{\lat{\Stm_t}}$.
    \item If $\bintp{\bexp}\sigma = \false$, $\sigma^{\lat{\Stm}} \to_P \sigma^{\laf{\Stm}}$.
  \end{itemize}
  \item For a while loop $\Stm \Coloneqq \cwhile{\bexp}\Stm_b$: \begin{itemize}
    \item If $\bintp{\bexp}\sigma = \true$, $\sigma^{\lat{\Stm}} \to_P \sigma^{\lat{\Stm_b}}$.
    \item If $\bintp{\bexp}\sigma = \false$, $\sigma^{\lat{\Stm}} \to_P \sigma^{\laf{\Stm}}$.
  \end{itemize}
\end{itemize}
\end{definition}
Statement lists and blocks do not introduce a transition.

\subsubsection{Concrete Maximal Trace (CMT) Semantics}

Define the finite trace $\pi \in \Trcs_P^+$ and infinite trace $\pi' \in \Trcs_P^\omega$ as the finite and infinite sequences of states satisfying Def.~\ref{def:trans}. Def.~\ref{def:fin-trace}~and~\ref{def:inf-trace} provide formal definitions. A zero-transition trace $\pi \Coloneqq s_0$ contains one concrete state and satisfies $\len{\pi}=0$. We define $\Trcs_P\triangleq\Trcs_P^+\cup\Trcs_P^\omega$.

\begin{definition}[CMT semantics]\label{def:cmt-sem}
  Let $c\in\Pc_P$, and write
  $\pi_i=\sigma_i^{\ell_i}$ for the states of a trace.

  The finite CMT semantics is
  $\Sem^+\sem{c}\triangleq
  \{\pi=s_0\ldots s_n\in\Trcs_P^+
  \mid \ell_0=\lat{c},\
  \ell_n=\laf{c},\
  \forall i<n: \ell_i\neq\laf{c}\}$.

  The infinite CMT semantics is
  $\Sem^\omega\sem{c}\triangleq
  \{\pi=s_0s_1\ldots\in\Trcs_P^\omega
  \mid \ell_0=\lat{c},\
  \forall i\in\mathbb{N}:
  \ell_i\neq\laf{c}\}$.

  The CMT semantics is defined as
  $\Sem\sem{c}\triangleq
  \Sem^+\sem{c}\cup\Sem^\omega\sem{c}$.
\end{definition}
We have the CMT lattice domain $\cp{\wp(\Trcs_P), \subseteq}$ for any program $P$ as our concrete domain for Galois Connection (GC) analysis, where $\subseteq$ is (set) inclusion as the partial order for the lattice.

\subsubsection{Structural Maximal Trace (SMT) Semantics}

We first define the trace concatenation. 

\begin{definition}[Trace Concatenation]\label{def:trcs-concat}
  For a program $P$, let
  $\pi=s_0\ldots s_n\in\Trcs_P^+$
  and $\pi'=s'_0s'_1\ldots\in\Trcs_P$,
  with $\lst{\pi}=\fst{\pi'}$, i.e. $s_n=s'_0$.
  We define
  $\pi\tcdot\pi'
  \triangleq s_0\ldots s_ns'_1s'_2\ldots$.

  If $\pi\in\Trcs_P^\omega$, then
  $\pi\tcdot\pi'\triangleq\pi$
  for any $\pi'\in\Trcs_P$.

  For $X\subseteq\Trcs_P$, define
  $X^+\triangleq X\cap\Trcs_P^+$ and
  $X^\omega\triangleq X\cap\Trcs_P^\omega$.

  For $X,Y\subseteq\Trcs_P$, define
  $X\tcdot Y\triangleq
  X^\omega\cup
  \{\pi\tcdot\pi'
  \mid \pi\in X^+,\ \pi'\in Y,\
  \lst{\pi}=\fst{\pi'}\}$.
\end{definition}

The definition gives associativity of composition $(X \tcdot Y) \tcdot Z = X \tcdot (Y \tcdot Z)$; left-absorbing of all infinite traces $\pi \in \Trcs^\omega \implies \pi \tcdot \pi' = \pi$; and monotonicity of set concatenation inheriting from the properties of word concatenation.

\begin{definition}[SMT Semantics]\label{def:smt-sem}
  For a component $c\in\Pc_P$, let
  $\hat\Sem\sem{c}\triangleq
  \hat\Sem^+\sem{c}\cup\hat\Sem^\omega\sem{c}$,
  where $\hat\Sem^+\sem{c}\subseteq\Trcs_P^+$
  and $\hat\Sem^\omega\sem{c}\subseteq\Trcs_P^\omega$.

  For a guarded statement $\Stm$ with guard $\bexp$
  and body $\Stm'$, define
  $\test\sem\Stm\triangleq
  \{\sigma^{\lat{\Stm}}\sigma^{\lat{\Stm'}}
  \mid \sigma\in\Envs,\
  \bintp{\bexp}\sigma=\true\}$
  and
  $\ntest\sem\Stm\triangleq
  \{\sigma^{\lat{\Stm}}\sigma^{\laf{\Stm}}
  \mid \sigma\in\Envs,\
  \bintp{\bexp}\sigma=\false\}$.

  The structural semantics is defined inductively
  over the syntax of program components.

  \begin{itemize}
    \item For a skip $\Stm\Coloneqq\cb{;}$,
    $\hat\Sem\sem{\Stm}\triangleq
    \{\sigma^{\lat{\Stm}}\sigma^{\laf{\Stm}}
    \mid \sigma\in\Envs\}$.

    \item For an assignment $\Stm\Coloneqq\cassign{\cbx}{\aexp}$, \\
    $\hat\Sem\sem{\Stm}\triangleq
    \{\sigma^{\lat{\Stm}}\
    (\sigma[\cbx\mapsto\aintp{\aexp}\sigma])^{\laf{\Stm}}
    \mid \sigma\in\Envs\}$.

    \item For an empty statement list $\Sl\Coloneqq\epsilon$,
    $\hat\Sem\sem{\Sl}\triangleq
    \{\sigma^{\lat{\Sl}}
    \mid \sigma\in\Envs\}$.

    \item For a conditional $\Stm\Coloneqq\cif{\bexp}\Stm_t$,
    $\hat\Sem\sem{\Stm}\triangleq
    \ntest\sem\Stm\cup
    (\test\sem\Stm\tcdot\hat\Sem\sem{\Stm_t})$.

    \item For a while loop
    $\Stm\Coloneqq\cwhile{\bexp}\Stm_b$,
    define the finite and infinite iteration traces
    $R_{\Stm}^+\triangleq
    \test\sem\Stm\tcdot\hat\Sem^+\sem{\Stm_b}$
    and
    $R_{\Stm}^\omega\triangleq
    \test\sem\Stm\tcdot\hat\Sem^\omega\sem{\Stm_b}$:

    The finite loop semantics is
    $\hat\Sem^+\sem{\Stm}\triangleq
    \mu X.\bigl(
    \ntest\sem\Stm\cup(R_{\Stm}^+\tcdot X)
    \bigr)$;
    the infinite loop semantics is
    $\hat\Sem^\omega\sem{\Stm}\triangleq
    \nu Y.\bigl(
    R_{\Stm}^\omega\cup(R_{\Stm}^+\tcdot Y)
    \bigr)$ where $\mu$ denotes the least fixed point (lfp) over
    $\wp(\Trcs_P^+)$ and $\nu$ denotes the greatest
    fixed point (gfp) over $\wp(\Trcs_P^\omega)$ ordered by inclusion.

    Therefore, $\hat\Sem\sem{\Stm} \triangleq \hat\Sem^+\sem{\Stm} \cup \hat\Sem^\omega\sem{\Stm}.$

    \item For a block $\Stm\Coloneqq\cbk{\Sl}$,
    $\hat\Sem\sem{\Stm}\triangleq
    \hat\Sem\sem{\Sl}$.

    \item For a statement list $\Sl\Coloneqq\Sl'\,\Stm$,
    $\hat\Sem\sem{\Sl}\triangleq
    \hat\Sem\sem{\Sl'}\tcdot
    \hat\Sem\sem{\Stm}$.

    \item For a program $\Prog\Coloneqq\Sl$,
    $\hat\Sem\sem{\Prog}\triangleq
    \hat\Sem\sem{\Sl}$.
  \end{itemize}
\end{definition}

The semantics separates finite termination from infinite
divergence. Under inclusion, the finite component is a least
fixed point and the infinite component is a greatest fixed
point, following the bi-inductive treatment of finite and
infinite behavior \cite{cousot2009biinductive}.

\begin{theorem}[Exactness of CMT and SMT]\label{thm:cmt-smt}
  For a program $P$ and for any component $c$, $\Sem\sem{c} = \hat\Sem\sem{c}$ with $\Sem^+\sem{c} = \hat\Sem^+\sem{c}$, $\Sem^\omega\sem{c} = \hat\Sem^\omega\sem{c}$.
\end{theorem}

The proof, by structural induction, is in \refprf{prf:cmt-smt}.

With Thm.~\ref{thm:cmt-smt}, the proof of morphisms within GC and soundness could use structural induction with SMT $\hat\Sem$ as CMT $\Sem$ for the equivalence, in the concrete lattice domain $\cp{\wp(\Trcs), \subseteq}$.

\subsection{In-label Words (ILW) Semantics}\label{ssec:ilw}

\newcommand{\GC}[2]{\mathrel{\mathop{\leftrightarrows}\limits_{\raisebox{0.5\height}[0pt][0pt]{$\scriptstyle {#1}$}}^{#2}}}
\newcommand{\ilw}{\mathrm{ilw}}
\newcommand{\Ils}{\Gamma}
\newcommand{\Ws}{\mathbb{W}}

\begin{definition}[Galois Connection (GC)]\label{def:GC}
  For any two partially ordered sets $\cp{C, \sqsubseteq}$ and $\cp{A, \sqsubseteq'}$ with two functions $\alpha \in C \to A, \gamma \in A \to C$, a Galois Connection (GC) is defined as a pair $\cp{\alpha, \gamma}$ s.t. $$\forall{c \in C,a \in A}: \alpha(c) \sqsubseteq' a \iff c \sqsubseteq \gamma(a).$$
  We write $\cp{C, \sqsubseteq}\GC{\alpha}{\gamma}\cp{A, \sqsubseteq'}.$
\end{definition}
We call $C$ or $\cp{C, \sqsubseteq}$ the concrete domain, $A$ or $\cp{A, \sqsubseteq'}$ the abstract domain with $\alpha$ the abstraction (function) and $\gamma$ the concretization (function).

\subsubsection{ILW Abstractions}

For any program $P$, let $\Ils_P \triangleq \lin{P}$ be the alphabet as in-labels, and let $\Ws_P \triangleq \Ils_P^* \cup \Ils_P^\omega$
be the set of finite and infinite in-label words.
The ILW abstract domain is $\cp{\wp(\Ws_P), \subseteq}$.

\begin{definition}[ILW Abstraction and Concretization]\label{def:ilw}
  For a finite trace
  $\pi \Coloneqq \sigma_0^{\ell_0}\ldots
  \sigma_n^{\ell_n} \in \Trcs_P^+$,
  define
  $\alpha_\ilw(\pi) \triangleq \ell_0\ldots\ell_{n-1}$,
  where $\alpha_\ilw(\pi)=\epsilon$ if $n=0$.
  For an infinite trace
  $\pi \Coloneqq
  \sigma_0^{\ell_0}\sigma_1^{\ell_1}\ldots
  \in \Trcs_P^\omega$,
  define $\alpha_\ilw(\pi)\triangleq\ell_0\ell_1\ldots$.

  The definition of ILW abstraction is extended to sets
  $\alpha_\ilw:\wp(\Trcs_P)\to\wp(\Ws_P)$
  with
  $\alpha_\ilw(X)\triangleq
  \{\alpha_\ilw(\pi)\mid\pi\in X\}$.

  The concretization
  $\gamma_\ilw:\wp(\Ws_P)\to\wp(\Trcs_P)$
  is defined as
  $\gamma_\ilw(L)\triangleq
  \{\pi\in\Trcs_P\mid\alpha_\ilw(\pi)\in L\}$.
\end{definition}

\begin{theorem}[GC between ILW and CMT]\label{thm:GC-ILW-CMT}
  $$\cp{\wp(\Trcs_P), \subseteq}
  \GC{\alpha_\ilw}{\gamma_\ilw}
  \cp{\wp(\Ws_P), \subseteq}.$$
\end{theorem}

\begin{proof}
  For all $X\subseteq\Trcs_P$ and
  $L\subseteq\Ws_P$,
  $\alpha_\ilw(X)\subseteq L
  \iff
  \forall\pi\in X:\alpha_\ilw(\pi)\in L
  \iff
  X\subseteq\gamma_\ilw(L)$
  by Def.~\ref{def:ilw}, so $\cp{\wp(\Trcs_P), \subseteq}\GC{\alpha_\ilw}{\gamma_\ilw}\cp{\wp(\Ws_P), \subseteq}$ by Def.~\ref{def:GC}.
\end{proof}

Therefore, define ILW semantics as
$\Sem_\ilw\sem{c}\triangleq
\alpha_\ilw(\Sem\sem{c})$
with
$\Sem_\ilw^+\sem{c}\triangleq
\alpha_\ilw(\Sem^+\sem{c}), \Sem_\ilw^\omega\sem{c}\triangleq
\alpha_\ilw(\Sem^\omega\sem{c})$.

\begin{definition}[Concatenation of Label Languages]
Let $\Gamma=\Ils_P$. For $U,V\subseteq\Gamma^*\cup\Gamma^\omega$,
define
$$
  U\cdot V
  \triangleq
  (U\cap\Gamma^\omega)
  \cup
  \{uv \mid u\in U\cap\Gamma^*,\ v\in V\}.
$$
The language $\{\epsilon\}$ is the identity for concatenation.
Define $U^0=\{\epsilon\}$, $U^{n+1}=U^n\cdot U$, and
$U^*=\bigcup_{n\geq 0}U^n$.

For $U\subseteq\Gamma^*$, define
$$
  U^\omega
  \triangleq
  \{
    \sup_{n\geq 0} u_0\cdots u_{n-1}
    \mid (u_i)_{i\in\mathbb N}\in U^{\mathbb N}
  \},
$$
where the supremum is taken in the prefix order on
$\Gamma^*\cup\Gamma^\omega$ and the empty product is $\epsilon$.

If $\epsilon\in U$, sequences with finitely many nonempty
blocks yield exactly $U^*$, and sequences with infinitely
many nonempty blocks yield $(U\setminus\{\epsilon\})^\omega$.
Thus, $U^\omega=U^*\cup(U\setminus\{\epsilon\})^\omega.$
In particular, $\{\epsilon\}^\omega=\{\epsilon\}$.
\end{definition}

\begin{definition}[Structural ILW Semantics]\label{def:struc-ilw}
  The structural ILW semantics
  $\hat\Sem_\ilw\sem{c}\subseteq\Ws_P$
  is defined inductively.
  Write
  $\hat\Sem_\ilw^+\sem{c}\triangleq
  \hat\Sem_\ilw\sem{c}\cap\Ils_P^*$
  and
  $\hat\Sem_\ilw^\omega\sem{c}\triangleq
  \hat\Sem_\ilw\sem{c}\cap\Ils_P^\omega$.

  For guarded statement $\Stm$, define
  $\test_\ilw\sem{\Stm}\triangleq\{\lat{\Stm}\}$
  and
  $\ntest_\ilw\sem{\Stm}\triangleq\{\lat{\Stm}\}$, 
  ignoring the environments compared with Def.~\ref{def:smt-sem}.

  \begin{itemize}
    \item For a skip $\Stm\Coloneqq\cb{;}$,
    $\hat\Sem_\ilw\sem{\Stm}
    \triangleq\{\lat{\Stm}\}$.

    \item For an assignment
    $\Stm\Coloneqq\cassign{\cbx}{\aexp}$,
    $\hat\Sem_\ilw\sem{\Stm}
    \triangleq\{\lat{\Stm}\}$.

    \item For an empty statement list
    $\Sl\Coloneqq\epsilon$,
    $\hat\Sem_\ilw\sem{\Sl}
    \triangleq\{\epsilon\}$.

    \item For a conditional
    $\Stm\Coloneqq\cif{\bexp}\Stm_t$,
    $\hat\Sem_\ilw\sem{\Stm}
    \triangleq
    \ntest_\ilw\sem\Stm\cup
    (\test_\ilw\sem\Stm\cdot
    \hat\Sem_\ilw\sem{\Stm_t})$.

    \item For a while loop
    $\Stm\Coloneqq\cwhile{\bexp}\Stm_b$,
    define
    $Q_{\Stm}^+\triangleq
    \test_\ilw\sem\Stm\cdot
    \hat\Sem_\ilw^+\sem{\Stm_b}$
    and
    $Q_{\Stm}^\omega\triangleq
    \test_\ilw\sem\Stm\cdot
    \hat\Sem_\ilw^\omega\sem{\Stm_b}$.

    The finite ILW semantics is
    $\hat\Sem_\ilw^+\sem{\Stm}\triangleq
    \mu X.\bigl(
    \ntest_\ilw\sem\Stm\cup
    (Q_{\Stm}^+\cdot X)\bigr)$.

    The infinite ILW semantics is
    $\hat\Sem_\ilw^\omega\sem{\Stm}\triangleq
    \nu Y.\bigl(
    Q_{\Stm}^\omega\cup
    (Q_{\Stm}^+\cdot Y)\bigr)$,
    where $\mu$ is taken over
    $\wp(\Ils_P^*)$ and $\nu$ over
    $\wp(\Ils_P^\omega)$, both ordered by inclusion.

    Therefore,
    $\hat\Sem_\ilw\sem{\Stm}
    \triangleq
    \hat\Sem_\ilw^+\sem{\Stm}\cup
    \hat\Sem_\ilw^\omega\sem{\Stm}$.

    \item For a block $\Stm\Coloneqq\cbk{\Sl}$,
    $\hat\Sem_\ilw\sem{\Stm}
    \triangleq\hat\Sem_\ilw\sem{\Sl}$.

    \item For a statement list
    $\Sl\Coloneqq\Sl'\,\Stm$,
    $\hat\Sem_\ilw\sem{\Sl}
    \triangleq
    \hat\Sem_\ilw\sem{\Sl'}\cdot
    \hat\Sem_\ilw\sem{\Stm}$.

    \item For a program $\Prog\Coloneqq\Sl$,
    $\hat\Sem_\ilw\sem{\Prog}
    \triangleq\hat\Sem_\ilw\sem{\Sl}$.
  \end{itemize}
\end{definition}

\begin{theorem}[Soundness of $\hat\Sem_\ilw$]\label{thm:sound-ilw}
  For any $c\in\Pc_P$:
  $\Sem_\ilw\sem{c}
  \subseteq\hat\Sem_\ilw\sem{c}$.
\end{theorem}

Proof in \refprf{prf:sound-ilw}.

The structural ILW semantics are sound but not exact in general because they abstract out the environments with a more imprecise $\test$ and $\ntest$ than SMT.

\subsection{Mixed-Regular properties and Linear Temporal Logic (LTL)}\label{ssec:mrp-ltl}

\newcommand{\atmt}{\mathcal{A}}
\newcommand{\nXt}{\mathbf{X}}
\newcommand{\Utl}{\mathbf{U}}
\newcommand{\Glb}{\mathbf{G}}
\newcommand{\Fnl}{\mathbf{F}}
\newcommand{\vp}{\varphi}
\newcommand{\Lang}{\mathcal{L}}

For any program $P$, let $\Gamma\triangleq\Ils_P$
be the finite in-label alphabet.

\begin{definition}[B\"uchi Automata (BA)]\label{def:BA}
  A nondeterministic B\"uchi automaton (BA) over $\Gamma$
  is a tuple $\atmt\triangleq(Q,\Gamma,Q_0,\delta,F)$,
  with a finite set of states $Q$,
  the set of initial states $Q_0\subseteq Q$,
  the transition relation $\delta\subseteq Q\times\Gamma\times Q$, and
  the set of accepting states $F\subseteq Q$.

  A run of $\atmt$ on an infinite word 
  $w\Coloneqq\ell_0\ell_1\ldots\in\Gamma^\omega$ is an infinite
  sequence $\rho\triangleq q_0q_1\ldots\in Q^\omega$
  s.t. $q_0\in Q_0, \forall i\in\mathbb{N}:
  (q_i,\ell_i,q_{i+1})\in\delta$.
  The run $\rho$ is accepting if for any natural $n$
  $\exists i\geq n:q_i\in F$.
  $\atmt$ accepts $w$ if there exists an accepting
  run on $w$.
  The language recognized by $\atmt$ is
  $\Lang(\atmt)\triangleq
  \{w\in\Gamma^\omega
  \mid\atmt\text{ accepts }w\}$.
\end{definition}

\begin{definition}[$\omega$-regular properties]
\label{def:omega-regular}
  An $\omega$-regular property
  is defined as an infinite-word language  $E^\omega\subseteq\Gamma^\omega$ s.t. $E^\omega=\Lang(\atmt)$
  with a BA $\atmt$ over $\Gamma$.
  A (finite-)regular property 
  is a language $E^*\subseteq\Gamma^*$ recognized by a finite automaton (FA).

  For any property $E\subseteq\Ws_P$, define
  $E^*\triangleq E\cap\Gamma^*$
  and $E^\omega\triangleq E\cap\Gamma^\omega$.
  We call $E$ a mixed regular property if
  $E^*$ is regular and $E^\omega$ is
  $\omega$-regular.
\end{definition}

\begin{definition}[Linear Temporal Logic (LTL)]
\label{def:ltl}
  For any $\ell\in\Gamma$, the syntax of an LTL formula
  $\vp$ is defined structurally:
  $\vp\Coloneqq
  \top\mid\ell\mid\neg\vp
  \mid(\vp_1\lor \vp_2)
  \mid\nXt\vp
  \mid(\vp_1\,\Utl\,\vp_2)$,
  where $\nXt$ denotes next and
  $\Utl$ denotes until.

  For $w\in\Gamma^+\cup\Gamma^\omega$, the satisfaction relation semantics
  $w,i\models\vp$ with an ordinal $i$ s.t.
  $i < |w|$
  is defined inductively:
  \begin{itemize}
    \item $w,i\models\top$.

    \item $w,i\models\ell
    \iff w_i=\ell$.

    \item $w,i\models\neg\vp
    \iff w,i\not\models\vp$.

    \item $w,i\models\vp_1\lor\vp_2
    \iff w,i\models\vp_1
    \lor w,i\models\vp_2$.

    \item $w,i\models\nXt\vp \iff i+1<|w|\land w,i+1\models\vp.$

    \item $w,i\models\vp_1\,\Utl\,\vp_2
    \iff\exists j < |w|:
    j\geq i$ with $w,j\models\vp_2$
    and
    $\forall k < |w|:
    (i \leq k<j\implies w,k\models\vp_1)$.
  \end{itemize}

  We write $w\models\vp$ for
  $w,0\models\vp$, and in this paper, we assume for LTL formulae $\vp$, $\epsilon \notin \sem{\vp}$. Satisfaction is defined only for nonempty words, so \(\epsilon\) belongs to no LTL language under our convention. Independently, our congruences isolate \(\epsilon\), allowing finite linked pairs to be distinguished from infinite linked pairs and preventing an empty period from representing an infinite word.

  The mixed-word property defined by $\vp$ is
  $\sem{\vp} \triangleq \Lang(\vp)\triangleq
  \Lang^*(\vp)\cup
  \Lang^\omega(\vp)$ with finite language $\Lang^*(\vp)\triangleq
  \{w\in\Gamma^+\mid w\models\vp\}$ and infinite language $\Lang^\omega(\vp)\triangleq
  \{w\in\Gamma^\omega\mid w\models\vp\}$.
\end{definition}

The temporal operators Finally and Globally 
are defined by
$\Fnl\vp\triangleq
\top\,\Utl\,\vp$
and
$\Glb\vp\triangleq
\neg\Fnl\neg\vp$. $\epsilon$ proves no LTL formula, and we assume all programs end with a skip ${^{\ell_n}\cb;}.$

\begin{theorem}[LTL Properties are Mixed-regular]
\label{thm:ltl-omega-regular}
  For any LTL formula $\vp$,
  $\Lang^\omega(\vp)$ is
  $\omega$-regular and
  $\Lang^*(\vp)$ is regular, i.e. $\Lang(\vp)$
  is a mixed regular property.
\end{theorem}

\begin{proof}
  The standard translation of LTL into first-order logic
  over ordered word positions applies both to finite
  words and to $\omega$-words, so both $\Lang^*(\vp)$ and
  $\Lang^\omega(\vp)$ are first-order definable,
  then monadic second-order definable, 
  which are respectively regular and $\omega$-regular by B\"uchi's characterizations
  \cite{buchi1960weak, richardbuchi1962decision}.
  Thus, $\Lang(\vp)$ is mixed-regular.
\end{proof}

Fix $a\in\Gamma$. The language
$\{a^{2n}:n\geq 1\}$ is mixed-regular, with an empty
infinite part. If an LTL formula defined it, the
first-order translation of that formula would define
the unary even-length language over finite words.
This contradicts the noncounting property of
first-order word languages~\cite{mcnaughton1971counterfree}.
For a related infinite-word example, Wolper
\cite{wolper1983temporal} shows that LTL
cannot require a proposition to hold at every even
position.

We use a variant of Extended B\"uchi Automata \cite{hofmann2014abstract} distinguishing finite acceptance from infinite acceptance, or Mixed automata, to recognize arbitrary mixed-regular properties over $\Gamma$.

\begin{definition}[Mixed Automata (MA)]\label{def:MA}
  A mixed automaton over $\Gamma$ is defined as a tuple
  $\atmt\triangleq(Q,\Gamma,Q_0,\delta,F_*,F_\omega),$
  where $Q,\Gamma,Q_0,\delta$ are defined as in
  Def.~\ref{def:BA} with finite accepting set $F_*$
  and infinite accepting set $F_\omega$.

  A run on a finite word
  $w=\ell_0\cdots\ell_{n-1}\in\Gamma^*$
  is a sequence $\rho=q_0\cdots q_n$ s.t.
  $q_0\in Q_0$ and
  $\forall i<n:(q_i,\ell_i,q_{i+1})\in\delta,$
  accepting iff $q_n\in F_*$;
  an infinite run is defined as in Def.~\ref{def:BA}.
  It is accepting iff
  $\forall n\in\mathbb N\;\exists i\in\mathbb N: i\ge n\land q_i\in F_\omega.$

  MA accepts a word iff there exists an accepting run on that word. Write
  the finite accepting language $\mathcal L^*(\atmt)$ and
  infinite accepting language $\mathcal L^\omega(\atmt)$ with
  $\mathcal L(\atmt)\triangleq\mathcal L^*(\atmt)\cup\mathcal L^\omega(\atmt).$

\end{definition}

A mixed automaton recognizes a regular finite part
via its finite acceptance condition and an
$\omega$-regular infinite part via its B\"uchi
acceptance condition. Conversely, take the disjoint
union of a finite automaton for the finite part and
a B\"uchi automaton for the infinite part, keeping
their accepting sets separate.

\subsubsection{An Example of Verification}\label{sssec:verif}

For a program $P$ ending with a terminal skip
${}^{\ell_n}\cb;$, universal termination is equivalent to $\Sem_\ilw\sem{P}\subseteq\sem{\Fnl\ell_n}.$
By soundness, establishing
$\hat\Sem_\ilw\sem{P}\subseteq\sem{\Fnl\ell_n}$
is sufficient to verify termination.

Consider
$$
  P\Coloneqq
  {}^{\ell_1}\cassign{\cbx}{\cb1}
  {}^{\ell_2}\cwhile{\cgt{\cbx}{\cb0}}
  {}^{\ell_3}\cassign{\cbx}{\cpl{\cbx}{\cb1}}
  {}^{\ell_4}\cb;.
$$
Every execution is infinite, so $\Sem_\ilw\sem{P} = \{\ell_1(\ell_2\ell_3)^\omega\}, \Sem_\ilw^+\sem{P}=\emptyset.$
However, structural ILW semantics forgets that $\cbx$
remains positive and admits infeasible exits: $\hat\Sem_\ilw^+\sem{P} = \{\ell_1(\ell_2\ell_3)^n\ell_2\ell_4 \mid n\geq0\}.$
Computing this language by finite loop unrolling does not
stabilize after finitely many steps.
This concerns the structural ILW iteration; the exact finite
trace iteration for this example does stabilize.

The example motivates two developments.
A finite property-directed quotient supports a terminating
abstract fixed-point computation.
State correlation addresses the numerical feasibility
lost by the label-only interpretation.

\section{Property-Directed congruences}\label{sec:cong}

A summary of a program fragment must support its use in a
larger program. In particular, the same fragment may execute
once in a sequence or contribute to a period of an infinite
execution. Two finite traces can agree on the specification
when evaluated in isolation and still differ in these
contexts. For example, the one-letter words $a$ and $b$ both
fail $\nXt a$, but $ca$ satisfies it, and $cb$ fails it.

We therefore compare finite words by their effect on property
membership under sequencing and repetition. Sequencing becomes
monoid multiplication, and linked pairs represent finite and
infinite behaviors in a common finite domain. The resulting
domain supports the structural program analysis developed
below. Its elements can also index numerical state information,
so the analysis can track which temporal behaviors are feasible
from which states.

We distinguish the canonical quotient determined by the
property from two ways to construct adequate quotients.
One starts from automata, following the trace-effect
construction of \cite{hofmann2014abstract}. The other, SSC,
constructs the quotient directly from the syntax of an LTL
formula.

\subsection{Mixed-Property Congruence}\label{ssec:mp-cong}

Write $E^*=E\cap\Gamma^*$ and $E^\omega=E\cap\Gamma^\omega$.
On nonempty words, the relation below intersects the
ordinary syntactic congruence of $E^*$ with Arnold's iteration congruence of $E^\omega$
\cite{arnold1985syntactic,maler1997syntactic}.
We extend this intersection to $\Gamma^*$ by making
$\{\epsilon\}$ a separate class. We recall the congruence,
saturation, finite-index, and factorization properties
in this mixed setting
\cite{perrin2004semigroups, wilke1993algebraic}:

\begin{definition}[Mixed Property Congruence]\label{def:mixed-cong}
For $E\subseteq\Gamma^*\cup\Gamma^\omega$ and $u, v \in \Gamma^*$, define simple equivalence $$u \simeq_E v \triangleq \forall{x \in \Gamma^*},\forall{\beta \in \Gamma^*\cup\Gamma^\omega}: xu\beta \in E \iff xv\beta \in E;$$ infinite equivalence $$u \approx_E v \triangleq \forall{x, y \in \Gamma^*}: x(uy)^\omega \in E \iff x(vy)^\omega \in E;$$ and the mixed property congruence $$u \equiv_E v \triangleq (u = v = \epsilon) \lor (u,v \in \Gamma^+ \land u \simeq_E v \land u \approx_E v)$$ with the quotient $M_E \triangleq \Gamma^*/\equiv_E$.
\end{definition}

\begin{theorem}[The Mixed-Property Relation Is a Monoid Congruence]\label{thm:cong-monoid}
  For $E\subseteq\Gamma^*\cup\Gamma^\omega$,
  $\equiv_E$ is a monoid congruence on $\Gamma^*$, i.e.
  $(M_E,\cdot,[\epsilon]_E)$ is a monoid, where
  $[u]_E\cdot[v]_E\triangleq[uv]_E.$
\end{theorem}

\begin{proof}\labelprf{prf:cong-monoid}
Assume $u\equiv_Ev$ with $u,v\neq\epsilon$, and fix finite contexts $a,b$.

For simple equivalence, $x(aub)\beta=(xa)u(b\beta),$
so $u\simeq_Ev$ gives $x(aub)\beta\in E \iff x(avb)\beta\in E.$

For the periodic test, fix finite $x,y$. Then $x(auby)^\omega = xa(ubya)^\omega.$

The periodic condition for $u,v$, using prefix $xa$ and right context $bya$, gives $xa(ubya)^\omega\in E \iff xa(vbya)^\omega\in E.$

Finally, $xa(vbya)^\omega=x(avby)^\omega.$
Thus, $aub\equiv_Eavb$. The empty-word case is immediate, and equivalence on nonempty words follows from equality of all contextual tests. 
\end{proof}

The map $\alpha_E:\Gamma^*\to M_E$ with $\alpha_E(u)\triangleq[u]_E$, then is a surjective monoid homomorphism.

\begin{theorem}[Saturation of Mixed-Regular Properties]
\label{thm:sat-mrp}
  If $E$ is mixed-regular, then for every $P,S\in M_E$,
  $$
    PS^\omega\cap E\ne\emptyset
    \quad\Longrightarrow\quad
    PS^\omega\subseteq E.
  $$
\end{theorem}

\begin{proof}\labelprf{prf:sat-mrp}
  If $S=[\epsilon]_E=\{\epsilon\}$, then $PS^\omega=P$.
  Every word in $P$ agrees on membership in $E^*$ by
  the finite-word part of $\equiv_E$.

  Now suppose $S\ne[\epsilon]_E$. Its words are nonempty,
  so $PS^\omega$ consists of infinite words. If also
  $P\ne[\epsilon]_E$, then each of $P$ and $S$ is contained
  in a class of Arnold's iteration congruence. Indeed, simple equivalence supplies the infinite-continuation tests,
and $x(yuz)^\omega=xy(uzy)^\omega$ puts a period with a left context
in the form tested by the periodic clause. Since $E^\omega$ is $\omega$-regular,
  Arnold's saturation theorem~\cite{arnold1985syntactic}
  implies that $PS^\omega$ is contained in $E^\omega$ or
  disjoint from it.

  Finally, if $P=[\epsilon]_E$, then
  $PS^\omega=S^\omega=SS^\omega$. Apply the preceding
  case with $S$ as the prefix class.
\end{proof}

\begin{theorem}[Finite Index of the Mixed-Property Congruence]\label{thm:fin-mrp}
  If $E$ is a mixed-regular property, then $$|\Gamma^*/\equiv_E| < \aleph_0.$$
\end{theorem}

\begin{proof}\labelprf{prf:fin-mrp}
  Since $E$ is mixed-regular, there exists a mixed automaton
  $\mathcal A=(Q,\Gamma,Q_0,\delta,F_*,F_\omega)$
  recognizing $E$.

  For each $w\in\Gamma^*$, define two relations on $Q$:
  $$
  \begin{aligned}
    R_w&\triangleq
    \{(p,q)\in Q^2
    \mid \text{exists a path from $p$ to $q$ reading $w$}\},\\
    B_w&\triangleq
    \left\{
    (p,q)\in Q^2
    \;\middle|\;
    \begin{array}{l}
    \text{there exists a path from }p\text{ to }q\\
    \text{reading }w\text{ and visiting }F_\omega
    \end{array}
    \right\}.
  \end{aligned}
  $$
  Visits to $F_\omega$ include the endpoints of the path, $R_{uv} = R_u \circ R_v, B_{uv} = (B_u \circ R_v) \cup (R_u \circ B_v).$

  An auxiliary equivalence relation is
  $$
    u\sim_{\mathcal A}v
    \triangleq
    (u=v=\epsilon)
    \lor
    \bigl(
      u,v\in\Gamma^+
      \land R_u=R_v
      \land B_u=B_v
    \bigr).
  $$
Since $B_w\subseteq R_w$, each ordered pair of states
lies outside $R_w$, in $R_w\setminus B_w$, or in $B_w$.
Thus there are at most $3^{|Q|^2}$ profiles $(R_w,B_w)$
of nonempty words. The singleton class $\{\epsilon\}$
adds one class. We now show that $\sim_{\mathcal A}$
refines $\equiv_E$:

  Assume $u\sim_{\mathcal A}v$.
  The case $u=v=\epsilon$ is trivial.
  For the case $u,v\in\Gamma^+$ and their two relations agree:

  First, for $x\in\Gamma^*$ and
  $\beta\in\Gamma^*\cup\Gamma^\omega$, and
  for accepting run on $xu\beta$, replace the segment reading $u$
  by a path reading $v$ with the same
  endpoints as $R_u=R_v$.
  If $\beta$ is finite, the final state is unchanged.
  If $\beta$ is infinite, the infinite suffix of the run
  is unchanged, so the run remains accepting.
  The reverse replacement is also possible.
  So
  $xu\beta\in E\iff xv\beta\in E,$
  i.e. $u\simeq_E v$.

  Next, fix $x,y\in\Gamma^*$ and assume
  $x(uy)^\omega\in E$.
  Choose an accepting run on this word.
  Replace every segment reading $u$ by a path reading $v$
  with the same endpoints.
  If an original $u$-segment visits $F_\omega$, choose a
replacement $v$-segment that also visits $F_\omega$.
Such a replacement exists because $B_u=B_v$. Leave
every $y$-segment unchanged. Thus every period block
that visited $F_\omega$ still has a visit after
replacement. The original run has infinitely many such
blocks, and $vy$ is nonempty, so the replacement run
visits $F_\omega$ at unbounded positions.
  Thus, the resulting run is accepting.
  By symmetry,
  $$
    x(uy)^\omega\in E\iff x(vy)^\omega\in E,
  $$
  i.e. $u\approx_E v$.
  $u\equiv_E v$.

Therefore, every $\equiv_E$-class is a union of
$\sim_{\mathcal A}$-classes, so
$$
  |\Gamma^*/{\equiv_E}|
  \leq |\Gamma^*/{\sim_{\mathcal A}}|
  \leq 1+3^{|Q|^2}
  <\aleph_0.
$$
\end{proof}

\begin{definition}[Adequate morphism]
\label{def:property-adequacy}
Let $h:\Gamma^*\twoheadrightarrow M$ be a morphism onto a
finite monoid with $h^{-1}(\{1_M\})=\{\epsilon\}$. Write
$[p]_h=h^{-1}(\{p\})$. We call $h$ adequate for $E$ if
$[p]_h[s]_h^\omega$ is contained in $E$ or disjoint from
$E$ for all $p,s\in M$.
\end{definition}

This is recognition of the finite part and strong
recognition of the infinite part
\cite{perrin2004semigroups}. It suffices to check linked
pairs. For $s=1_M$, $(p,s)$ is already linked. For
$s\ne1_M$, choose $k\geq1$ such that $e=s^k$ is idempotent.
Group consecutive period blocks in groups of $k$ and
absorb the first group into the prefix. This gives
$$
  [p]_h[s]_h^\omega\subseteq[pe]_h[e]_h^\omega,
$$
where $(pe,e)$ is linked.

\begin{theorem}[Canonical adequate quotient]
\label{thm:canonical-adequate-quotient}
For mixed-regular $E$, the quotient map
$\alpha_E:\Gamma^*\twoheadrightarrow M_E$ is adequate.
For every adequate $h:\Gamma^*\twoheadrightarrow M$,
there is a unique surjective monoid morphism
$\pi:M\twoheadrightarrow M_E$ such that
$\alpha_E=\pi\circ h$.
\end{theorem}

\begin{proof}
Adequacy of $\alpha_E$ follows from saturation.
Suppose $h(u)=h(v)$. The identity condition handles the
empty-word case, so consider nonempty $u,v$.
For a finite continuation $\beta$, the words $xu\beta$
and $xv\beta$ belong to the same fiber and agree on
membership in $E$. For an infinite continuation,
Ramsey factorization gives
$\beta\in[p]_h[s]_h^\omega$ with $s\ne1_M$.
Then $xu\beta$ and $xv\beta$ both belong to
$[h(xu)p]_h[s]_h^\omega$ and again agree on membership.

For the periodic tests, $h(uy)=h(vy)$, so
$x(uy)^\omega$ and $x(vy)^\omega$ both belong to
$[h(x)]_h[h(uy)]_h^\omega$. Thus $u\equiv_E v$.
It follows that $\pi(h(w))=\alpha_E(w)$ is well-defined
and multiplicative. Surjectivity of $\alpha_E$ gives
surjectivity of $\pi$, and surjectivity of $h$ gives
uniqueness.
\end{proof}

\subsection{Galois Connection Between Properties and Quotients}\label{ssec:gc-prop-quot}

\newcommand{\MonQuo}{\mathcal{Q}}
\newcommand{\mcong}{C}
\newcommand{\mquot}{Q}
\newcommand{\E}{\mathcal{E}}

\newcommand{\ctc}{\mathrm{ctc}}
\newcommand{\ssc}{\mathrm{ssc}}
\newcommand{\tail}{\mathbf{t}}
\newcommand{\red}{\mathsf{red}}

\begin{definition}[Abstraction and Concretization of Mixed Congruences]\label{def:cong-abs-con}
  Define the mixed-regular languages over characters $\Gamma_P$ as $\Gamma^\Omega_P \triangleq \{E \subseteq \Gamma^* \cup \Gamma^\omega \mid \text{$E$ is mixed-regular}\}$, and $\MonQuo_P \triangleq \{\Gamma^*/\rho \mid \text{$\rho$ is a monoid congruence on $\Gamma^*_P$}\}$. For monoid congruences $\rho, \rho'$, $\rho \sqsubseteq_\mcong \rho' \triangleq u\rho v \impliedby u \rho' v,$ and for quotients of monoid congruences $Q, Q'$, $Q \sqsubseteq_\mquot Q' \triangleq \rho_Q \sqsubseteq_\mcong \rho_{Q'}$ where $\rho_Q$ is the congruence of $Q$.

  Concretization $\gamma_\mcong: \MonQuo_P \to \wp(\Gamma^\Omega_P)$ with $\gamma_\mcong(Q) \triangleq \{F \in \Gamma^\Omega_P \mid \equiv_F \sqsubseteq_\mcong \rho_Q\}.$ And abstraction $\alpha_\mcong: \wp(\Gamma^\Omega_P) \to \MonQuo_P$ with $\alpha_\mcong(\E) \triangleq \Gamma^*/(\bigcap_{E \in \E}\equiv_E)$ with $\bigcap_{E\in\emptyset}\equiv_E \triangleq (\Gamma_P^*)^2.$
\end{definition}
The set of monoid congruences is closed under intersection, including the empty intersection
$(\Gamma_P^*)^2$. So $\alpha_\mcong$ is well-defined.

\begin{theorem}[GC of congruences]\label{thm:gc-cong}
  $$\cp{\wp(\Gamma^\Omega_P), \subseteq}\GC{\alpha_\mcong}{\gamma_\mcong}\cp{\MonQuo_P, \sqsubseteq_Q}.$$
\end{theorem}

\begin{proof}

  For $\E\subseteq\Gamma_P^\Omega$ and
  $Q\in\MonQuo_P$, by Def.~\ref{def:cong-abs-con}:
  $$
  \begin{aligned}
    \alpha_\mcong(\E)\sqsubseteq_\mquot Q
    &\iff
    (\bigcap_{E\in\E}\equiv_E)
    \sqsubseteq_\mcong \rho_Q\\
    &\iff
    \rho_Q\subseteq\bigcap_{E\in\E}\equiv_E\\
    &\iff
    \forall E\in\E:\ \rho_Q\subseteq\equiv_E\\
    &\iff
    \forall E\in\E:\
      \equiv_E\sqsubseteq_\mcong\rho_Q\\
    &\iff
    \E\subseteq\gamma_\mcong(Q).
  \end{aligned}
  $$
  So $\wp(\Gamma^\Omega_P)\GC{\alpha_\mcong}{\gamma_\mcong}\MonQuo_P$ by Def.~\ref{def:GC}.
\end{proof}

\begin{theorem}[Best Congruence Abstraction under the GC]
  $\Gamma^*/\equiv_E$ is the best abstraction of $E$, i.e. for $E\in\Gamma_P^\Omega$,
  $Q_E\triangleq\Gamma_P^*/{\equiv_E}$, then
  $E\in\gamma_\mcong(Q) \iff Q_E\sqsubseteq_\mquot Q.$
\end{theorem}

\begin{proof}
  By Def.~\ref{def:cong-abs-con},
  $\alpha_\mcong(\{E\})=\Gamma_P^*/{\equiv_E}=Q_E.$
  By the GC,
  $E\in\gamma_\mcong(Q)\iff \{E\}\subseteq\gamma_\mcong(Q)\iff Q_E\sqsubseteq_\mquot Q.$
  $Q\Coloneqq Q_E$ gives $E\in\gamma_\mcong(Q_E)$ establishing its leastness.
\end{proof}

\subsection{Automaton-Induced Congruences}\label{ssec:ma-cong}

Another way to have the congruence is through Extended BA \cite{hofmann2014abstract}. Here we show their construction is compatible with ours:

\begin{corollary}[Automaton-Induced Refinement]
  Let a MA $\mathcal A$ recognizes $E$.
  Let $\sim_{\mathcal A}$ identify nonempty words having
  the same reachability and B\"uchi-visit relations,
  with $[\epsilon]_{\sim_{\mathcal A}}=\{\epsilon\}$ \cite[Sec.~3.1]{hofmann2014abstract}.
  Then $\sim_{\mathcal A}$ is a finite-index monoid
  congruence satisfying
  $\equiv_E\sqsubseteq_\mcong\sim_{\mathcal A}.$
\end{corollary}

\subsection{Syntax-Directed Congruences for LTL formula}

\begin{definition}[Structural Syntactic Congruences (SSC)]\label{def:ssc}
  $$\tail_m^w \triangleq \begin{cases}\epsilon & m \geq |w| \\ w_mw_{m + 1}\ldots w_{|w| - 1} & 0 \leq m < |w|.\end{cases}$$
  By Def.~\ref{def:ltl}, $\vp\Coloneqq
  \top\mid\ell\mid\neg\vp
  \mid(\vp_1\lor \vp_2)
  \mid\nXt\vp
  \mid(\vp_1\,\Utl\,\vp_2).$ Structurally define:
  \begin{itemize}
    \item For $\vp \Coloneqq \top$, $u \equiv^\ssc_\vp v \triangleq (u=v=\epsilon)\lor(u,v\in\Gamma_P^+).$
    \item For $\vp \Coloneqq \ell \in \Gamma_P$, $u\equiv^\ssc_\ell v \triangleq (u=v=\epsilon)\lor (u,v\in\Gamma_P^+\land (u_0=\ell\iff v_0=\ell)).$
    \item For $\vp \Coloneqq \neg \vp',$ $u \equiv^\ssc_\vp v \triangleq u \equiv^\ssc_{\vp'} v.$
    \item For $\vp \Coloneqq \vp_1 \lor \vp_2,$ $u \equiv^\ssc_\vp v \triangleq u \equiv^\ssc_{\vp_1} v \land u \equiv^\ssc_{\vp_2} v.$
    \item For $\vp \Coloneqq \nXt \vp',$  Then, $u \equiv^\ssc_\vp v \triangleq (u = v = \epsilon) \lor (u, v \in \Gamma^+_P \land \\ u \equiv^\ssc_{\vp'} v \land \tail^u_1 \equiv^\ssc_{\vp'} \tail^v_1).$
    \item For $\vp \Coloneqq \vp_1 \Utl \vp_2,$ let $u \rho v\Coloneqq u \equiv^\ssc_{\vp_1} v \land u \equiv^\ssc_{\vp_2} v, \\  M \Coloneqq \Gamma^*_P/\rho.$ Define the reduction of a list of classes $\red$ as the deletion of all occurrences of a class after the first occurrence, e.g. $\red(p, q, p, r, q) = (p, q, r).$ For $u=u_0\cdots u_{n-1}$, define $$K_\rho(u) \triangleq \red([\tail_0^u]_\rho,\ldots,[\tail_{n-1}^u]_\rho)$$ with $K_\rho(\epsilon)\triangleq().$ Then, $u \equiv^\ssc_\vp v \triangleq K_\rho(u) = K_\rho(v).$
  \end{itemize}
  In the Next case, the signature of a nonempty word $w$ is the
pair consisting of its operand class and the operand class of the
suffix obtained by deleting its first letter. The empty word has a
separate identity signature.

  Python code of the construction is provided: \url{https://github.com/zayn7lie/ssc4ltl}. With the given alphabet and an LTL formula, the program lists all classes of the quotient and the accepting idempairs (Def.~\ref{def:idempair}).
\end{definition}

In Sec.~\ref{sssec:verif}, for a program whose last statement is a skip ${}^{\ell_4}\cb; {}^{\ell_5}$, termination is expressed by reaching the terminal skip: $\Fnl\ell_4\triangleq\top\Utl\ell_4.$

Let $\Gamma_{\neq4}\triangleq
\Gamma_P\setminus\{\ell_4\}$.
The corresponding mixed-regular property is $E_{\Fnl\ell_4} \triangleq \sem{\Fnl\ell_4} = \Gamma_P^*\ell_4\Gamma_P^* \cup \Gamma_P^*\ell_4\Gamma_P^\omega.$
Thus, the property accepts every finite or infinite word
containing $\ell_4$.

For the displayed program, reaching $\ell_4$ is followed
by the terminal skip and exit.
Consequently, $\Sem_\ilw\sem{P}\cap E_{\Fnl\ell_4} = \Sem_\ilw^+\sem{P}.$
The equivalence between termination and the specification
holds on these maximal executions, rather than on all
words over $\Gamma_P$.

\begin{example}[SSC Quotient for the Termination Specification]
\label{eg:ssc-term}
  For $\Fnl\ell_4=\top\Utl\ell_4$, the auxiliary
  congruence used by the until rule has three classes: $\{\epsilon\}, O\triangleq\Gamma_{\neq4}\Gamma_P^*, T\triangleq\ell_4\Gamma_P^*.$
  The reduced lists are precisely
  $(), (O), (T), (O,T),(T,O).$
  They record the order of first occurrences of the
  two nonempty suffix classes.

  So the SSC quotient has five classes: $M_{\ssc-\Utl}=\{e,A,B,C,D\},$
  where $e=\{\epsilon\}, A=\Gamma_{\neq4}^+, B=\ell_4^+, C=\Gamma_{\neq4}^+\ell_4\Gamma_P^*, D=\ell_4^+\Gamma_{\neq4}\Gamma_P^*.$
  All five classes are idempotent.
  Moreover, $CX=C,DX=D$ for $(X\in M_{\ssc-\Utl}).$
  Direct multiplication gives
  $|M_{\ssc-\Utl}^\circ|=15$. We can represent $\sem{\Fnl\ell_4}$ with idempairs $\{(B,e),(B,B)\}\cup(\{C,D\}\times M_{\ssc-\Utl})$ which will be specified later in Def.~\ref{def:idempair}.
\end{example}

\begin{lemma}[Congruence Property of SSC]\label{lem:ssc-monoid}
  For an LTL formula $\vp$, $\equiv^\ssc_\vp$ is a monoid
  congruence on $\Gamma_P^*$ with an identity
  $[\epsilon]_{\equiv_\vp^\ssc} = \{\epsilon\}$.
\end{lemma}

\begin{proof}\labelprf{prf:ssc-monoid}
  Structural induction:
  \begin{itemize}
    \item $\top$ and atoms follow the first character under concatenation; negation preserves the relation; and disjunction takes an intersection of congruences by Def.~\ref{def:ssc}.
    \item For $\nXt\vp'$, 
      let signatures of nonempty $u,v$ be $(p,q)$ and $(r,s)$, respectively, 
      then $uv$ has signature $(pr,qr)$ since $\tail_1^{uv}=\tail_1^u v$.
    \item For $\vp_1\,\Utl\,\vp_2$, $M=\Gamma_P^*/\rho$ is a monoid by Def.~\ref{def:ssc} and IH.
      For $A=(a_1,\ldots,a_k)$, $A\cdot m\triangleq(a_1m,\ldots,a_km),$
      with list concatenation $\mathbin{\Vert}$. Then,
      $K_\rho(uv)=\red((K_\rho(u)\cdot [v]_\rho)\mathbin{\Vert}K_\rho(v)).$
      So the product depends only on $K_\rho(u)$
      and $K_\rho(v)$ since $[v]_\rho$ is the first entry of $K_\rho(v)$ when
      $v\neq\epsilon$, and is the identity o/w.
  \end{itemize}
\end{proof}

\begin{lemma}[LTL Compatibility of SSC]\label{lem:ssc-ltl}
  Let $\kappa\in\mathbb N\cup\{\omega\}$,  $(u_i)_{i<\kappa}$ and $(v_i)_{i<\kappa}$ be sequences of nonempty finite words. If $\forall i<\kappa:u_i\equiv^\ssc_\vp v_i,$ then
  $$
    \prod_{i<\kappa}u_i \in \sem\vp
    \iff
    \prod_{i<\kappa}v_i \in \sem\vp.
  $$
\end{lemma}

\begin{proof} 
  For $\kappa=0$, the case is trivial since both concatenations are $\epsilon$.
  For $\kappa>0$, structural induction gives: \begin{itemize}
    \item $\top$ and atoms follow from Def.~\ref{def:ssc}.
    \item Negation and disjunction follow from IH and Def.~\ref{def:ssc}.
    \item For $\varphi=\mathbf X\varphi'$, delete the first letter of the
  first block on each side. By the Next rule, the resulting block
  suffixes are equivalent for $\varphi'$. Since the operand
  congruence isolates the empty word, both suffixes are empty or
  both are nonempty. In the nonempty case, use
  them as the first blocks and apply the induction hypothesis to
  the remaining concatenations. If both are empty, drop them and
  apply the induction hypothesis to the later blocks. If there
  are no later blocks in this last case, both words have length
  one and strong Next is false on both.
    \item For $\varphi=\varphi_1\,\mathbf U\,\varphi_2$, the first entries of
  the equal reduced lists give $u_i\rho v_i$ for every block $i$,
  where $\rho$ is the common refinement of the operand
  congruences. Fix a block $i$ and write $\beta_i$ and $\beta_i'$
  for the concatenations of the later blocks on the two sides.
  If $s$ and $t$ are nonempty suffixes of $u_i$ and $v_i$ in the
  same $\rho$-class, the induction hypotheses imply that
  $s\beta_i$ and $t\beta_i'$ agree on both operands. The later
  blocks are pairwise $\rho$-equivalent, as required by those
  hypotheses. By using the same later blocks on both sides, the
  same argument applies to repeated occurrences of a class
  within one block.

  Each suffix class in the block has one of three outcomes.
It discharges the Until obligation if $\varphi_2$ holds, makes
it fail if both operands are false, and leaves it pending otherwise.
Call discharge and failure decisive. The first decisive position,
if any, is the first occurrence of its suffix class, since every
occurrence of that class has the same outcome. Deleting later
occurrences therefore preserves the first decisive outcome.

Corresponding blocks thus have the same first decisive outcome,
or both leave the obligation pending throughout. The first block
with a decisive outcome determines satisfaction of Until. If every
block leaves the obligation pending, strong Until is false on both
concatenations.
  \end{itemize}
\end{proof}

Let $M=\Gamma_P^*/\rho$ be the joint operand quotient at
an Until node. Lists of distinct elements of $M\setminus
\{1_M\}$ form a monoid under concatenation followed by
deletion of repeated entries. Write $\star$ for this
product. Right multiplication by $n\in M$, followed by
deletion of repetitions, gives an endomorphism $R_n$ of
the list monoid. The identity convention ensures that
the entries remain nonidentity. The multiplication of
Until signatures is therefore the right semidirect
product law
$$
  (m,A)(n,D)=(mn,R_n(A)\star D).
$$
The map $w\mapsto([w]_\rho,K_\rho(w))$ is a morphism.
For nonempty $w$, the first entry of $K_\rho(w)$ is
$[w]_\rho$. The empty list determines the identity.
Hence the image is isomorphic to the Until quotient.
This identifies the product used by SSC in the
semidirect-product framework of Th\'erien and Wilke
\cite{therien2002temporal}.

\begin{theorem}[Soundness of SSC]\label{thm:ssc-sound}
  Write $\equiv_\vp\triangleq\equiv_{\Lang(\vp)}.$
  For an LTL formula $\vp$, $u \equiv^\ssc_\vp v \implies u \equiv_\vp v.$
\end{theorem}

\begin{proof}
  Assume $u\equiv^\ssc_\vp v$.
  If either word is empty, the case is trivial with both empty.
  Otherwise, Lem.~\ref{lem:ssc-ltl} permits replacing $u$ by $v$
  within identical surrounding blocks, including infinitely
  many replacements.
  Therefore, for $x,y\in\Gamma_P^*$ and
  $\beta\in\Gamma_P^*\cup\Gamma_P^\omega$,
  $$
    \begin{aligned}
      xu\beta\models\vp
      &\iff xv\beta\models\vp,\\
      x(uy)^\omega\models\vp
      &\iff x(vy)^\omega\models\vp.
    \end{aligned}
  $$
  Together with separation of $\epsilon$, these are the
  defining conditions of $u\equiv_\vp v$.
\end{proof}

\subsubsection{Size and Construction Cost}

Let $n$ be the syntax-tree size of $\vp$, and write
$M_\theta=\Gamma_P^*/{\equiv^\ssc_\theta}$ and
$q_\theta=|M_\theta|$ for each subformula $\theta$.
We assume $\Gamma_P\neq\emptyset$.
All letters absent from the atoms of $\vp$ have the same
generator signature, by induction on the SSC construction.
We therefore use $k$ letter representatives, where
$k\leq\min\{|\Gamma_P|,n+1\}$.

\begin{theorem}[Finiteness and size of SSC]
\label{thm:ssc-conv}
  The SSC quotient is finite and effectively constructible.
  The base and negation cases satisfy $q_\top=2$,
  $q_\ell\leq3$, and $q_{\neg\theta}=q_\theta$.
  For two operands, let $r$ be the number of class pairs
  realized by the same word. Then
  $$
    q_{\theta_1\lor\theta_2}=r
    \leq 1+(q_{\theta_1}-1)(q_{\theta_2}-1).
  $$
  For next, put $A_\theta=\{[c]_\theta:c\in\Gamma_P\}$.
  Then
  $$
    q_{\nXt\theta}
    =1+\sum_{t\in M_\theta}|A_\theta t|
    \leq 1+kq_\theta.
  $$
  For until, with $r$ the joint operand index,
  $$
    q_{\theta_1\Utl\theta_2}
    \leq \mathsf{List}(r-1),
    \qquad
    \mathsf{List}(m)=\sum_{j=0}^m\frac{m!}{(m-j)!}.
  $$
\end{theorem}

\begin{proof}
  The empty word contributes a separate class. For a
  Boolean combination every nonempty word contributes a
  pair of nonidentity classes. For next, every nonempty
  word has the form $cu$, with signature
  $([c]_\theta[u]_\theta,[u]_\theta)$. For each possible
  second coordinate $t$, this gives exactly $|A_\theta t|$
  signatures. For until, the reduced list contains only
  nonempty suffix classes and never repeats an entry.
  There are at most $r-1$ available entries.

  Starting at the identity, repeatedly prepend each letter
  representative to the discovered classes. The congruence
  property makes these transitions well-defined. Every
  finite word is generated this way, so saturation
  enumerates exactly the realizable signatures.
\end{proof}

The local until bound is attained. Over
$\{a_1,\ldots,a_m\}$, the formula
$\top\Utl(a_1\lor\cdots\lor a_m)$ records the order of
first occurrences of letters. Every ordered list of
distinct letters occurs, giving $\mathsf{List}(m)$
classes even though the formula holds on every nonempty
finite and infinite word.

\paragraph{Cost of enumerating realizable signatures.}
Construct subformula tables and joint operand tables
bottom-up. For a table $\nu$, let $q_\nu$ be its number of
reached signatures and let $s_\nu$ be its maximum stored
signature length in integer identifiers, at least one.
Store transitions for prepending a generator. At an until
node, prepending $c$ to $w$ adds $[cw]_\rho$ to the front of
$K_\rho(w)$ and deletes its previous occurrence, if any.
The new class $[cw]_\rho$ is a lookup in the operand table.
Thus a transition takes $O(s_\nu)$ time including expected
hash lookup, using the word-RAM model.

\begin{proposition}[Enumeration cost]
\label{prp:ssc-construction-cost}
  With integer identifiers and hashed signatures, the
  enumeration takes expected time
  $$
    O\left(n+|\Gamma_P|+k\sum_\nu q_\nu s_\nu\right)
  $$
  and space
  $$
    O\left(n+|\Gamma_P|+\sum_\nu q_\nu(s_\nu+k)\right).
  $$
  Explicitly constructing the final multiplication table
  adds $O(q_\vp^2)$ time and space. With that table,
  enumerating the linked pairs takes $O(q_\vp^2)$ time.
\end{proposition}

\begin{proof}
  Each reached signature has $k$ generator transitions
  and is stored once. For the multiplication table, record
  the discovery parent of each nonidentity class $p$ as
  $p=[c]r$, where $r$ was discovered earlier. Compute
  $pt=[c](rt)$ in discovery order, using one generator
  lookup for each table entry. Enumerate the linked pairs
  by testing $ps=p$ and $s^2=s$.
\end{proof}

These costs cover quotient construction and linked-pair
enumeration. They exclude marking the accepting pairs,
computing overlap closure, and running the program analysis.

\subsubsection{Size Bounds, Succinctness, and Quotient Selection}

Standard translations produce a nondeterministic finite-word
automaton \cite{degiacomo2013linear} and a nondeterministic
B\"uchi automaton \cite{vardi1994reasoning}, each
with $2^{O(n)}$ states. Their disjoint union gives a mixed
automaton with $N=2^{O(n)}$ states. The induced monoid of
Sec.~\ref{ssec:ma-cong} then has at most
$1+3^{N^2}=2^{2^{O(n)}}$ classes. This is a bound on the
monoid supplied to the same downstream analysis.

\begin{proposition}[Fixed-alphabet separation]
\label{prp:ssc-separation}
Over $\Gamma=\{a,b,c\}$, let $\vp_d=\Fnl(c\lor\nXt^d a)$ for $d\ge1$.
With $\nXt^d$ expanded, $\vp_d$ has size $\Theta(d)$. Its SSC quotient
has at least $\mathsf{List}(2^d)=2^{2^{\Theta(d)}}$ elements.
The same mixed language is recognized by a deterministic mixed
automaton with $d+2$ states whose identity-isolated profile monoid
has $O(d^2)$ elements.
\end{proposition}

\begin{proof}

Over $\Gamma_P=\{a,b,c\}$, consider
$\vp_d=\Fnl(c\lor\nXt^d a)$, for $d\geq1$.
In the joint operand quotient for the outer until, a suffix
beginning with $c$ and followed by $d$ letters from
$\{a,b\}$ has a class that identifies those $d$ letters
and distinguishes it from a suffix beginning with $a$ or
$b$. Indeed, the SSC signature for $\nXt^d a$ records which
of the first $d+1$ positions are $a$, including whether
each position exists.

Given any ordered list of distinct payloads
$w_1,\ldots,w_j\in\{a,b\}^d$, form the word
$cw_1\cdots cw_j$. The subsequence of the outer until
signature consisting of classes that start with $c$
recovers the payload list in order. Hence
$$
  q_{\vp_d}\geq\mathsf{List}(2^d)=2^{2^{\Theta(d)}}.
$$

The same property has a deterministic mixed automaton with
$d+2$ states. It accepts on seeing $c$, or on seeing $a$
after the first $d$ positions. It counts up to $d$ and
uses one absorbing state that is both finite-accepting and
B\"uchi-accepting. Since acceptance is absorbing, its
reachability and accepting-visit profile is determined by
its word transformation. A word containing $c$ sends every
state to the accepting state. For a word without $c$,
the transformation is determined by its length capped at
$d$ and the zero-based position of its last $a$, capped
at $d$, with a separate value for absence of $a$.
The induced monoid therefore has $O(d^2)$ classes even
before minimization.
\end{proof}

\begin{proposition}[Triply exponential growth at Until depth two]
\label{prp:ssc-depth-two}
Over the fixed alphabet $\Gamma=\{a,b,c,\#\}$, let
$$
  \theta_d=\Fnl(c\lor\nXt^d a),
  \qquad
  \psi_d=\Fnl(\#\lor\theta_d),
  \qquad d\geq 1.
$$
Then $\psi_d$ has Until depth two and size $\Theta(d)$.
Its SSC quotient has at least
$\bigl((2^d)!\bigr)!=2^{2^{2^{\Theta(d)}}}$ classes.
\end{proposition}

\begin{proof}
Let $N=2^d$. For each permutation $\pi=(w_1,\ldots,w_N)$
of $\{a,b\}^d$, form the block
$$
  B_\pi=\#cw_1cw_2\cdots cw_N.
$$
Consider a concatenation of distinct such blocks. At the start
of a block $B_\pi$, the $\theta_d$ signature of the remaining
suffix recovers $\pi$. Indeed, among the entries of its reduced
list, the atom $c$ selects those starting with $c$. Each such
entry determines the following $d$ letters by the $\nXt^d a$
signature, as in Proposition~\ref{prp:ssc-separation}. Every
payload occurs in $B_\pi$, so its first occurrence in the
remaining suffix lies in $B_\pi$.

In the outer Until signature, retain the entries whose suffixes
start with $\#$. Each records the permutation in its block
through the $\theta_d$ component. Distinct permutation blocks
therefore give distinct entries, and the reduced list preserves
their order. Permuting all $N!$ blocks gives $(N!)!$ distinct
outer signatures. The stated asymptotic bound follows from
Stirling's formula.
\end{proof}

For fixed alphabet and formulae of until depth at most one,
the bounds of Theorem~\ref{thm:ssc-conv} give a doubly
exponential upper bound in formula size. Until-free
operands have singly exponential index, and their
ordered-list bound is doubly exponential. Boolean and
next operators above those until nodes preserve this
upper bound. Thus the doubly exponential scale is attained
already at until depth one.

SSC constructs a quotient from subformula tables without
an LTL-to-automaton translation. With the alphabet and
generator representatives fixed, a local formula edit
allows reuse of tables for unaffected subformulae.

The automaton-induced monoid has a doubly exponential
upper bound in formula size for arbitrary LTL formulae.
For SSC over a fixed alphabet, we prove a doubly
exponential bound at until depth at most one, and the
separation family attains this scale. 
At Until depth two, the recurrence of Theorem~\ref{thm:ssc-conv}
gives a triply exponential upper bound over a fixed alphabet.
Proposition~\ref{prp:ssc-depth-two} matches this tower height,
ruling out a uniform doubly exponential upper bound for SSC.
At greater Until depths, the recurrence gives a tower bound
whose height depends on the depth.

\paragraph{Choosing a quotient for program analysis.}
Both constructions produce adequate quotients and can be
reduced to the same canonical $M_E$ by
Theorem~\ref{thm:canonical-adequate-quotient}. For example,
one can extend the partition refinement of
\cite{fleischer2015efficient} to the mixed setting by
including finite acceptance and separating the identity.
Start with the acceptance profiles for an element in the
prefix and period positions of a lasso, and refine under
left and right multiplication by generators.

Reduction decreases the number of classes and linked
pairs available to the downstream analysis. It still
requires constructing the input quotient. A finer
adequate quotient may also preserve distinctions that
help the numerical analysis, for instance when merging
two temporal histories forces their numerical supports
into a single interval. The canonical quotient thus
provides a baseline for temporal adequacy, while
state-correlated analysis can benefit from finer
quotients.\section{In-Label Idempair Abstraction}\label{sec:ili}

\newcommand{\cip}{\mathrm{cip}}
\newcommand{\ili}{\mathrm{ili}}
\newcommand{\cl}[1]{{\mathsf{cl}({#1})}}
\newcommand{\icdot}{\odot}

In this section, for a program $P$, assume a quotient $M \in \MonQuo_P$ is finite with $[\epsilon]_M=\{\epsilon\}$. We write $[a]$ for $[a]_M$.

\subsection{Linked Pairs and Interpretation}\label{ssec:idempair-interp}

\begin{definition}[Idempair]\label{def:idempair}
  An idempair is $(P, S) \in M \times M$ s.t. $P \cdot S = P, S \cdot S = S.$ The set of idempairs of the quotient is $M^\circ \triangleq \{(P, S) \in M^2 \mid P \cdot S = P, S \cdot S = S\},$ with interpretation or concretization $\gamma_\cip((P, S)) = PS^\omega,$ and extending to $\gamma_\cip(I) \triangleq \bigcup_{(P, S) \in I}PS^\omega$.

  The finite idempairs form
$M^{\circ+}\triangleq M\times\{[\epsilon]\}$.
The infinite idempairs form
$M^{\circ\omega}\triangleq M^\circ\setminus M^{\circ+}$.
In particular, $\gamma_\cip((P,[\epsilon]))=P$.
We use the idempair interpretation of Hofmann and
Chen~\cite[Def.~2]{hofmann2014abstract}.
Since $M^\circ\subseteq M^2$, we have $|M^\circ|\leq |M|^2$.
\end{definition}

\begin{theorem}[Finiteness and Coverage of Idempairs]\label{thm:idempair-cov-sat}
  $|M^\circ| < \aleph_0$ and $\gamma_\cip(M^\circ) = \Gamma^\omega_P \cup \Gamma^*_P.$
\end{theorem}

\begin{proof}\labelprf{prf:idempair-fin-sat}
  Cardinality bound follows from finitarity of the quotient.

  For $w \in \Gamma^*_P$, $w \in \gamma_\cip([w], [\epsilon])$ with $([w], [\epsilon]) \in M^\circ.$ For $w \in \Gamma^\omega_P$, the finite-semigroup form of Ramsey's theorem \cite[Theorem~A, p.~264]{ramsey1930problem} \cite[Lemma~1]{richardbuchi1962decision} gives $w=ps_1s_2\cdots$ with $s_i \neq \epsilon, P, S \in M$ s.t. $[p] = P, [s_i] = S, PS = P, SS = S.$ So $w \in \gamma_\cip(P, S)$ with $(P, S) \in M^\circ$.
\end{proof}

\subsection{Overlap Closure and Abstraction}\label{ssec:ili-closure-gc}

For $\Gamma_P \Coloneqq \{\ell_1, \ell_2\}$ with $M = \{\{\epsilon\}, A \Coloneqq \Gamma^*_P\ell_1, B \Coloneqq \Gamma^*_P\ell_2\}$, $w \Coloneqq (\ell_1\ell_2)^\omega = \ell_1(\ell_2\ell_1)^\omega$ belongs to two different idempairs, i.e. $w \in \gamma_\cip(B, B)$ and $w \in \gamma_\cip(A, A)$. To have the GC, the closure is required.

\begin{lemma}[Overlap and conjugacy]\label{lem:overlap-and-conj}
Let $(p,e)$ and $(q,f)$ be infinite idempairs.
Their concretizations intersect if and only if there
exist $x,y\in M$ with $px=q$, $xy=e$, and $yx=f$.
\end{lemma}

\begin{proof}
Suppose $w$ belongs to both concretizations. Choose
interleaved cut positions $a_i<b_i<a_{i+1}$ in its two
factorizations. The prefixes at the $a_i$ have image
$p$ and those at the $b_i$ have image $q$, by linkedness.
By finiteness, there are $i<j$ for which the segments
$w[a_i,b_i)$ and $w[a_j,b_j)$ have the same image $x$.
Let $y$ be the image of $w[b_i,a_j)$. The prefix ending
at $b_i$ gives $px=q$. The segment from $a_i$ to $a_j$
has image $e$, and the segment from $b_i$ to $b_j$ has
image $f$. Thus $xy=e$ and $yx=f$.

Conversely, choose words $u,v,t$ representing $p,x,y$.
The periods $vt$ and $tv$ are nonempty because
$e,f\ne1_M$. The word $u(vt)^\omega=uv(tv)^\omega$
belongs to both concretizations.
\end{proof}

The equations in the lemma define the usual conjugacy
equivalence on infinite idempairs
\cite{perrin2004semigroups}. Finite idempairs
have pairwise disjoint fibers. Hence the mixed overlap
classes are the singleton finite pairs and the conjugacy
classes of infinite pairs. In the standard
$\omega$-semigroup construction, the latter form the
infinite sort.

\begin{definition}[Closure of Idempairs and ILI Abstraction]\label{def:idempair-clo}
  For $I\subseteq M^\circ$, define
$$
  \cl{I}=
  \{j\in M^\circ\mid
    \exists i\in I,\ 
    \gamma_\cip(i)\cap\gamma_\cip(j)\ne\emptyset\}.
$$
This takes the union of all overlap classes met by $I$.
It is extensive, monotone, and idempotent, so the
closure is reached in one expansion from $I$. Let $M^\cl{\circ} \triangleq \{\cl{I} \mid I \subseteq M^\circ\}.$

  So $\alpha_\cip(L) \triangleq \cl{\{i \in M^\circ \mid \gamma_\cip(i) \cap L \neq \emptyset\}},$ and $\alpha_\ili \triangleq \alpha_\cip \circ \alpha_\ilw.$
\end{definition}

For a quotient adequate for $E$, this abstraction
represents $E$ exactly, as shown in
Theorem~\ref{thm:ili-verification}.

\begin{proposition}[Properties of ILI Closure]\label{prp:ili-closure}
  The operator $\cl{\cdot}$ is extensive, monotone,
  and idempotent. Therefore, $M^{\cl{\circ}}=\{I\subseteq M^\circ\mid\cl{I}=I\}$
  is a finite complete lattice ordered by inclusion.
\end{proposition}

\begin{proof}
  Overlap is reflexive and symmetric. For transitivity, suppose
$(p,e)$ overlaps $(q,f)$ via $(x_1,y_1)$ and $(q,f)$ overlaps
$(r,g)$ via $(x_2,y_2)$. Put $x=x_1x_2$ and $y=y_2y_1$.
Then $px=r$, $xy=x_1fy_1=e^2=e$, and $yx=y_2fx_2=g^2=g$.
Lemma~\ref{lem:overlap-and-conj} therefore gives overlap of $(p,e)$ and $(r,g)$. Finite idempairs form
  singleton classes and do not overlap infinite idempairs.
  Thus $\cl{I}$ is the union of the overlap classes that meet
  $I$. The closed sets are exactly unions of these classes.
  Arbitrary unions and intersections of closed sets are closed,
  and the lattice is finite because $M^\circ$ is finite.
\end{proof}

Define $H(L) \triangleq \{i \in M^\circ \mid \gamma_\cip(i) \cap L \neq \emptyset\}$, then:
\begin{lemma}[Closed sets are determined by their concretization]\label{lem:ili-concr-inters}
  For $I \in M^\cl\circ$, $I = H(\gamma_\cip(I)).$
\end{lemma}

\begin{proof}\labelprf{prf:ili-concr-inters}
  Let $I \in M^\cl\circ$:
  \begin{itemize}
    \item $\subseteq$: Let $i \in I$, then $\gamma_\cip(i) \cap \gamma_\cip(I) \neq \emptyset.$ So $i \in H(\gamma_\cip(I)).$
    \item $\supseteq$: Let $i \in H(\gamma_\cip(I))$, then $\gamma_\cip(i)\cap \gamma_\cip(I) \neq \emptyset.$ So $i \in \cl{I} = I$ by the definition of overlap closure in Def.~\ref{def:idempair-clo} with $I \in M^\cl\circ$. 
  \end{itemize}
\end{proof}

\begin{theorem}[GC of ILI]\label{thm:ili-gc}
  $\cp{\wp(\Gamma^*_P \cup \Gamma^\omega_P), \subseteq}\GC{\alpha_\cip}{\gamma_\cip}\cp{M^\cl\circ, \subseteq}$ with $\forall{I \in M^\cl\circ}:\alpha_\cip(\gamma_\cip(I))=I$, i.e. forming a Galois Retraction.
\end{theorem}

\begin{proof}\labelprf{prf:ili-gc}
  With Lem.~\ref{lem:ili-concr-inters}, assume $L\subseteq\gamma_\cip(I)$, $H(L)\subseteq H(\gamma_\cip(I)) = I$.
  So $\alpha_\cip(L)=\cl{H(L)}\subseteq\cl{I}=I.$
  Conversely, assume $\alpha_\cip(L)\subseteq I$.
  For $w\in L$, Thm.~\ref{thm:idempair-cov-sat}
  gives $i\in M^\circ$ with $w\in\gamma_\cip(i)$.
  So $i\in H(L)\subseteq\alpha_\cip(L)\subseteq I,$
  then $w\in\gamma_\cip(I)$, i.e. $L\subseteq\gamma_\cip(I)$.
  Therefore, $\cp{\wp(\Gamma^*_P \cup \Gamma^\omega_P), \subseteq}\GC{\alpha_\cip}{\gamma_\cip}\cp{M^\cl\circ, \subseteq}$.

  Since $\alpha_\cip(\gamma_\cip(I))\subseteq I,$
  and $I = H(\gamma_\cip(I))\subseteq\alpha_\cip(\gamma_\cip(I)).$
  Therefore,
  $\alpha_\cip(\gamma_\cip(I))=I.$
\end{proof}

\begin{definition}[In-Label Idempairs (ILI) semantics]\label{def:ili}
  For the fixed quotient $M$ and a program component $c$,
  define
  $\Sem_\ili\sem{c}\triangleq\alpha_\cip(\Sem_\ilw\sem{c})\in M^{\cl{\circ}}.$
\end{definition}

\subsection{Structural ILI Semantics}\label{ssec:struc-ili}

\begin{definition}[ILI Concatenation]\label{def:ili-concat}
  For $I,J\in M^{\cl{\circ}}$, 
  $I^+\triangleq I\cap M^{\circ+},I^\omega\triangleq I\cap M^{\circ\omega}$ are closed since finitary and infinitary interpretations are disjoint.

  $I\odot J\triangleq I^\omega\cup\cl{\{(P\cdot Q,S)\mid(P,[\epsilon])\in I^+,\ (Q,S)\in J\}}$, which is well-defined since $Q\cdot S=Q, S\cdot S=S\implies(P\cdot Q)\cdot S=P\cdot Q.$
\end{definition}

\begin{lemma}[Basic Properties of ILI Operations]\label{lem:ili-operations}
  Abstraction preserves unions and both finite and infinite parts:
  $\alpha_\cip(\bigcup_jL_j)=\bigcup_j\alpha_\cip(L_j),$ with
  $\alpha_\cip(L\cap\Gamma_P^*)=\alpha_\cip(L)^+$ and $\alpha_\cip(L\cap\Gamma_P^\omega)=\alpha_\cip(L)^\omega.$

  $\alpha_\cip(X\cdot Y)\subseteq\alpha_\cip(X)\odot\alpha_\cip(Y),$
  where mixed-language concatenation retains infinite
  left operands:
  $X\cdot Y=(X\cap\Gamma_P^\omega)\cup(X\cap\Gamma_P^*)Y.$
\end{lemma}

\begin{proof}
  Preservation of unions follows from Thm.~\ref{thm:ili-gc}
  since unions are joins in both domains.
  Preservation of the two parts follows independently.

  Let $I,J\in M^{\cl{\circ}}$.
  If $w \in \gamma_\cip(I)$ is infinite,
  $w \in \gamma_\cip(I^\omega)$ and is retained by $I\odot J$.
  If $w\in\gamma_\cip(I)$ is finite, then
  $w\in P$ for some $(P,[\epsilon])\in I^+$.
  For $w'\in\gamma_\cip(J)$, let $(Q,S)\in J$ with
  $w'\in QS^\omega$.
  Then $ww'\in(P\cdot Q)S^\omega\subseteq\gamma_\cip(I\odot J).$
  So $\gamma_\cip(I)\cdot\gamma_\cip(J)\subseteq\gamma_\cip(I\odot J).$

  Let $I=\alpha_\cip(X)$ and $J=\alpha_\cip(Y)$,
  the GC gives
  $X\cdot Y\subseteq\gamma_\cip(\alpha_\cip(X)\odot\alpha_\cip(Y)),$
  and gives the abstraction inclusion.
\end{proof}

\begin{definition}[Structural ILI semantics]\label{def:struc-ili}
  The structural semantics
  $\hat\Sem_\ili\sem{c}\in M^{\cl{\circ}}$
  is defined inductively.
  Let
  $
    \hat\Sem_\ili^+\sem{c}
    \triangleq
    \hat\Sem_\ili\sem{c}\cap M^{\circ+},
    \hat\Sem_\ili^\omega\sem{c}
    \triangleq
    \hat\Sem_\ili\sem{c}\cap M^{\circ\omega}.
  $

  For a finite word $w$, define a singleton
  $\eta_\cip(w)\triangleq\{([w],[\epsilon])\}.$
  For a guarded statement $\Stm$, 
  $
    \test_\cip\sem{\Stm}
    \triangleq\eta_\cip(\lat{\Stm}),
    \ntest_\cip\sem{\Stm}
    \triangleq\eta_\cip(\lat{\Stm}).
  $

  \begin{itemize}
    \item For a skip $\Stm\Coloneqq\cb{;}$,
    $\hat\Sem_\ili\sem{\Stm}\triangleq\eta_\cip(\lat{\Stm}).$

    \item For an assignment
    $\Stm\Coloneqq\cassign{\cbx}{\aexp}$,
    $\hat\Sem_\ili\sem{\Stm}\triangleq\eta_\cip(\lat{\Stm}).$

    \item For an empty statement list
    $\Sl\Coloneqq\epsilon$,
    $\hat\Sem_\ili\sem{\Sl}\triangleq\eta_\cip(\epsilon).$

    \item For a conditional
    $\Stm\Coloneqq\cif{\bexp}\Stm_t$,
    $\hat\Sem_\ili\sem{\Stm}\triangleq\ntest_\cip\sem{\Stm}\cup(\test_\cip\sem{\Stm}\odot\hat\Sem_\ili\sem{\Stm_t}).$

    \item For a while loop
    $\Stm\Coloneqq\cwhile{\bexp}\Stm_b$, define
    $Q_{\Stm}^+ \triangleq \test_\cip\sem{\Stm} \odot\hat\Sem_\ili^+\sem{\Stm_b},$ and 
    $Q_{\Stm}^\omega \triangleq \test_\cip\sem{\Stm} \odot\hat\Sem_\ili^\omega\sem{\Stm_b}.$

    Define
    $\hat\Sem_\ili^+\sem{\Stm} \triangleq \mu X.(\ntest_\cip\sem{\Stm} \cup(Q_{\Stm}^+\odot X)),$
    over $\wp(M^{\circ+})$.
    Define
    $\hat\Sem_\ili^\omega\sem{\Stm} \triangleq \nu Y.(Q_{\Stm}^\omega \cup(Q_{\Stm}^+\odot Y)),$
    over
    $\{I\in M^{\cl{\circ}}\mid I\subseteq M^{\circ\omega}\}.$
    Both lattices are ordered by inclusion.

    Therefore, $\hat\Sem_\ili\sem{\Stm} \triangleq \hat\Sem_\ili^+\sem{\Stm} \cup \hat\Sem_\ili^\omega\sem{\Stm}.$

    \item For a block $\Stm\Coloneqq\cbk{\Sl}$, $\hat\Sem_\ili\sem{\Stm} \triangleq\hat\Sem_\ili\sem{\Sl}.$

    \item For a statement list
    $\Sl\Coloneqq\Sl'\,\Stm$,
    $\hat\Sem_\ili\sem{\Sl} \triangleq \hat\Sem_\ili\sem{\Sl'} \odot\hat\Sem_\ili\sem{\Stm}.$

    \item For a program $\Prog\Coloneqq\Sl$,
    $\hat\Sem_\ili\sem{\Prog} \triangleq\hat\Sem_\ili\sem{\Sl}.$
  \end{itemize}
\end{definition}

For a finitary $I\subseteq M^{\circ+}$, define
$I^{(*)}\triangleq\mu X.(\eta_\cip(\epsilon)\cup(I\odot X)).$
For $I\subseteq M^{\circ+}$ with
$([\epsilon],[\epsilon])\notin I$, define
$I^{(\omega)}\triangleq
\alpha_\cip(\gamma_\cip(I)^\omega)$
\cite[Def.~4]{hofmann2014abstract}.

In the iteration case of Def.~\ref{def:struc-ili}, the gfp
definition is sound, but $\alpha_\cip$ does not in general
preserve greatest fixed points.
The abstract $\omega$-iteration instead satisfies
$$
  \alpha_\cip(L^\omega)
  =
  \bigl(\alpha_\cip(L)\bigr)^{(\omega)}
  \qquad(L\subseteq\Gamma_P^+),
$$
by the finite-quotient Ramsey argument of
\cite[Lemma~5 and Theorem~4]{hofmann2014abstract}.
This is completeness for $\omega$-iteration, rather than
preservation of arbitrary greatest fixed points.

Another sound infinite-loop definition using abstract
$\omega$-iteration gives a variant
$\hat\Sem_{\ili,\mathrm{pow}}$:
$$
  \hat\Sem_{\ili,\mathrm{pow}}^\omega\sem{\Stm}
  \triangleq
  ((Q_{\Stm,\mathrm{pow}}^+)^{(*)}
    \odot Q_{\Stm,\mathrm{pow}}^\omega)
  \cup
  (Q_{\Stm,\mathrm{pow}}^+)^{(\omega)}.
$$
Here $Q_{\Stm,\mathrm{pow}}^\tau
\triangleq\test_\cip\sem{\Stm}\odot
\hat\Sem_{\ili,\mathrm{pow}}^\tau\sem{\Stm_b}$.
The other structural clauses are unchanged, with
$\hat\Sem_{\ili,\mathrm{pow}}$ in place of $\hat\Sem_\ili$.
Soundness follows from the decomposition into finitely many
completed iterations followed by divergence within the body,
or infinitely many completed iterations, together with
Lemma~\ref{lem:ili-operations} and the definition of
$I^{(\omega)}$.

\begin{theorem}[Soundness of structural ILI with $\omega$-iteration]
\label{thm:ili-pow-sound}
For every component $c$ and $\tau\in\{+,\omega\}$,
$$
  \alpha_\cip(\hat\Sem_\ilw^\tau\sem{c})
  \subseteq \hat\Sem_{\ili,\mathrm{pow}}^\tau\sem{c}.
$$
\end{theorem}

\begin{proof}
Proceed by structural induction. The nonloop cases follow from
Lemma~\ref{lem:ili-operations}. For a loop, let $L$ be the label
language of one completed iteration and $D$ the language of a
true-guard transition followed by divergence within the body.
The guard emits a letter, so $L\subseteq\Gamma_P^+$. The infinite
loop language is $L^*\cdot D\cup L^\omega$.

By the induction hypothesis for the body and soundness of
concatenation, $\alpha_\cip(L)\subseteq Q_{\Stm,\mathrm{pow}}^+$
and $\alpha_\cip(D)\subseteq Q_{\Stm,\mathrm{pow}}^\omega$.
Induction on the number of completed iterations gives
$\alpha_\cip(L^*)\subseteq(Q_{\Stm,\mathrm{pow}}^+)^{(*)}$.
Thus the first term of the power clause covers $L^*\cdot D$.
For the second term, exactness and monotonicity of abstract
$\omega$-iteration give
$$
  \alpha_\cip(L^\omega)
  =(\alpha_\cip(L))^{(\omega)}
  \subseteq (Q_{\Stm,\mathrm{pow}}^+)^{(\omega)}.
$$
Finite unrolling followed by a false-guard transition gives the
finite case.
\end{proof}

\begin{example}[Greatest fixed points]
Over $\{a,b\}$, consider the quotient with classes
$\{\epsilon\}$, $A=a^+$, and $B=\{w:w\text{ contains }b\}$.
Its infinite idempairs are $(A,A)$, $(B,A)$, and $(B,B)$.
Their concretizations distinguish words with no, a positive finite number of, and
infinitely many occurrences of $b$, respectively.

On infinite-word languages, $F(Y)=aY$ has greatest
fixed point $\{a^\omega\}$. Its abstraction is
$\{(A,A)\}$. The abstract transformer $F^\#(I)=\eta_\cip(a)\odot I$ fixes all three pairs because $AA=A$ and $AB=B$.
Its greatest fixed point therefore contains all three.
Consequently, abstracting the concrete greatest fixed
point gives a strictly smaller result than taking the
greatest fixed point of the abstract transformer.
\end{example}

\subsection{Soundness and Property Verification}\label{ssec:ili-sound}

\begin{theorem}[Soundness of Structural ILI Semantics]\label{thm:ili-sound}
  For every program component $c$,
  $\alpha_\cip(\hat\Sem_\ilw\sem{c})\subseteq\hat\Sem_\ili\sem{c},$
  and then,
  $\Sem_\ili\sem{c}\subseteq\hat\Sem_\ili\sem{c}.$
\end{theorem}

\begin{proof}
  Prove $\alpha_\cip(\hat\Sem_\ilw^\tau\sem{c})
    \subseteq\hat\Sem_\ili^\tau\sem{c},
    \tau\in\{+,\omega\}$ by structural induction.
  The base cases follow from the definition of $\eta_\cip$.
  The conditional, block, statement-list, and program cases
  follow from the IH and Lem.~\ref{lem:ili-operations}.

  For a loop, let $F,G$ be its finite and infinite
  structural ILW transformers, and let
  $F^\#,G^\#$ be the corresponding ILI transformers.
  The IH for the body and
  Lem.~\ref{lem:ili-operations} give
  $$\alpha_\cip(F(X)) \subseteq F^\#(\alpha_\cip(X)), \alpha_\cip(G(Y)) \subseteq G^\#(\alpha_\cip(Y)).$$

  For the finite case, let $A\Coloneqq \mu F^\#$.
  The Galois retraction gives $\alpha_\cip(F(\gamma_\cip(A))) \subseteq F^\#(\alpha_\cip(\gamma_\cip(A)))=F^\#(A)=A,$ so $F(\gamma_\cip(A))\subseteq\gamma_\cip(A)$ by adjunction.
  Leastness of $\mu F$ yields $\mu F\subseteq\gamma_\cip(A), \alpha_\cip(\mu F)\subseteq A=\mu F^\#.$

  For the infinite case, let $Z\Coloneqq\alpha_\cip(\nu G)$.
  Then $Z =\alpha_\cip(G(\nu G)) \subseteq G^\#(\alpha_\cip(\nu G)) =G^\#(Z).$
  By the gfp, $\alpha_\cip(\nu G)=Z\subseteq\nu G^\#.$

  Therefore, soundness of structural ILW semantics gives
  $$\Sem_\ili\sem{c} =\alpha_\cip(\Sem_\ilw\sem{c}) \subseteq \alpha_\cip(\hat\Sem_\ilw\sem{c}) \subseteq\hat\Sem_\ili\sem{c}.$$
\end{proof}

\begin{theorem}[Property Verification by ILI]
  \label{thm:ili-verification}
  Let $E\in\Gamma^\Omega_P,\rho_M\subseteq\equiv_E$, where $\rho_M$ is the
  congruence defining $M$.
  Then $\gamma_\cip(\alpha_\cip(E))=E.$
  Therefore, $\hat\Sem_\ili\sem{\Prog}\subseteq\alpha_\cip(E) \implies \Sem_\ilw\sem{\Prog}\subseteq E.$
\end{theorem}

\begin{proof}
  By Thm.~\ref{thm:sat-mrp} and $\rho_M\subseteq\equiv_E$,
  every interpretation $\gamma_\cip(i)$ is either contained
  in $E$ or disjoint from $E$.
  Since these interpretations are nonempty,
  $H(E)=\{i\in M^\circ\mid\gamma_\cip(i)\subseteq E\}.$
  The set is overlap-closed:
  if an interpretation overlaps one contained in $E$,
  it meets $E$ and then is contained in $E$.
  So $\alpha_\cip(E)=H(E)$.
  Coverage gives $\gamma_\cip(\alpha_\cip(E))=E.$

  If
  $\hat\Sem_\ili\sem{\Prog}\subseteq\alpha_\cip(E)$,
  soundness and the GC give
  $$
    \begin{aligned}
      \Sem_\ilw\sem{\Prog}
      &\subseteq
        \gamma_\cip(\Sem_\ili\sem{\Prog})\\
      &\subseteq
        \gamma_\cip(\hat\Sem_\ili\sem{\Prog})\\
      &\subseteq
        \gamma_\cip(\alpha_\cip(E))
       =E.
    \end{aligned}
  $$
\end{proof}

To compute the accepting idempairs for an LTL specification, retain
one representative word $u_m$ for each class $m\in M$ during quotient
enumeration. For a finite idempair $(p,1_M)$, test the specification on
$u_p$, using the empty-word convention if necessary. For an infinite
idempair $(p,s)$, test it on $u_pu_s^\omega$. This test can be performed
on the finite graph consisting of the prefix followed by the loop.
Each chosen word belongs to the concretization of its idempair.
By adequacy, the test marks the idempair exactly when its entire
concretization is contained in the property. The resulting set is
already closed under overlap.

\begin{corollary}[Termination of Structural ILI Iteration]
  \label{cor:ili-termination}
  Each fixed-point iteration in
  Def.~\ref{def:struc-ili} stabilizes after finitely
  many steps.
\end{corollary}

\begin{proof}
  The transformers are monotone over finite lattices.
  Finite increasing iteration from the bottom gives 
  each lfp, and finite decreasing iteration from
  the top gives gfp.
\end{proof}

\section{State-Correlated Idempair Semantics}
\label{sec:state-idempair}

\newcommand{\Dom}{\mathcal{D}}
\newcommand{\iip}{\mathrm{iip}}
\newcommand{\ivf}{\mathrm{ivf}}
\newcommand{\1}{\mathbf{1}}
\newcommand{\dcdot}{\bullet}

Let a mixed-regular property $E$ and a finite quotient monoid $M$
refining $\equiv_E$ and whose identity class is
$[\epsilon]=\{\epsilon\}$, the closed-idempair lattice $\Dom_\cip \triangleq \{I\subseteq M^\circ\mid\cl{I}=I\}$.

Recall Def.~\ref{def:idempair-clo} that CIP abstracts observable words and ILI composes
CIP with the in-label abstraction: $\alpha_\ili \triangleq \alpha_\cip\circ\alpha_\ilw, \gamma_\ili \triangleq \gamma_\ilw\circ\gamma_\cip.$
We use the elementwise abstractions and their collecting
extensions:
$$
  \begin{aligned}
    \alpha_\cip(w)
      &\triangleq
      \cl{\{p\in M^\circ\mid w\in\gamma_\cip(p)\}},
    \\
    \alpha_\cip(L)
      &\triangleq
      \bigcup_{w\in L}\alpha_\cip(w),
    \\
    \alpha_\ili(\pi)
      &\triangleq
      \alpha_\cip(\alpha_\ilw(\pi)),
    \\
    \alpha_\ili(T)
      &\triangleq
      \bigcup_{\pi\in T}\alpha_\ili(\pi).
  \end{aligned}
$$

ILI retains temporal information but forgets other information
carried by concrete traces. We refine it using an auxiliary abstract domain $\cp{\Dom',\sqsubseteq'}$ with auxiliary
trace abstraction $\cp{\wp(\Trcs_P),\subseteq} \GC{\alpha'}{\gamma'} \cp{\Dom',\sqsubseteq'}$
where $\Dom'$ is a complete lattice with bottom $\bot'$,
top $\top'$, and joins $\bigsqcup'$, and that $\gamma'(\bot')=\emptyset.$

No particular trace observation is imposed on $\Dom'$.
For example,
$\Dom'\triangleq\wp(\Trcs_P)$ with identity abstraction retains
complete finite and infinite traces.
State observations can be obtained through suitable
specializations.

The constructions below retain correlations between idempair
memberships and information in $\Dom'$.
Their semantics includes both finite and infinite behavior.
Effective computation and convergence are addressed separately.

IIP asks which abstract states support a given temporal behavior; IVF asks which temporal behaviors are possible for a given abstract state query. Both preserve correlations absent from ILI, but their effective representations expose different approximation mechanisms.

\subsection{ILI Indexed Product (IIP)}
\label{ssec:iip}

The IIP domain associates each idempair with an abstract support
of concrete traces.

\begin{lemma}[Concretization of a closed singleton]
\label{lem:ili-closed-singleton}
  For $p\in M^\circ$ and $\pi\in\Trcs_P$, $p\in\alpha_\ili(\pi) \iff \pi\in\gamma_\ili(\cl{\{p\}}).$
\end{lemma}

\begin{proof}
  The overlap closure saturates connected components of the
  idempair overlap graph.
  Thus, $p$ belongs to the closure of the idempairs whose
  interpretations contain $\alpha_\ilw(\pi)$ iff that word
  belongs to the interpretation of an idempair in
  $\cl{\{p\}}$.
\end{proof}

The finite-prefix specialization of IIP is an instance
of trace partitioning~\cite{rival2007trace}.
It partitions prefix histories by their monoid image and
stores an abstract numerical support for the endpoint
environments in each class.
\begin{definition}[ILI Indexed Product]

\label{def:iip}
  Define $\Dom_\iip\triangleq M^\circ\to\Dom'$ with pointwise order and lattice operations.

  With Lem.~\ref{lem:ili-closed-singleton}, define $\alpha_\iip(T)(p) \triangleq \alpha'(T\cap\gamma_\ili(\cl{\{p\}})),$
  i.e.,
  $$
    \alpha_\iip(T)(p)
    =
    \bigsqcup_{\substack{
      \pi\in T\\
      p\in\alpha_\ili(\pi)}}'
      \alpha'(\{\pi\}).
  $$
  $$
    \gamma_\iip(F)
    \triangleq
    \{\pi\in\Trcs_P
      \mid
      \forall p\in\alpha_\ili(\pi):
      \pi\in\gamma'(F(p))\}.
  $$
\end{definition}

A trace may have several idempair memberships.
The universal condition in $\gamma_\iip$ requires every
applicable coordinate to admit that trace.

\begin{theorem}[IIP Galois connection]
\label{thm:iip-sound}
  $$
    \cp{\wp(\Trcs_P),\subseteq}
    \GC{\alpha_\iip}{\gamma_\iip}
    \cp{\Dom_\iip,\sqsubseteq_\iip}.
  $$
\end{theorem}

\begin{proof}
  For $T\subseteq\Trcs_P$ and $F\in\Dom_\iip$,
  $$
    \begin{aligned}
      \alpha_\iip(T)\sqsubseteq_\iip F
      &\iff
        \forall p\in M^\circ:
        T\cap\gamma_\ili(\cl{\{p\}})
        \subseteq\gamma'(F(p))
      \\
      &\iff
        \forall\pi\in T\;
        \forall p\in\alpha_\ili(\pi):
        \pi\in\gamma'(F(p))
      \\
      &\iff T\subseteq\gamma_\iip(F).
    \end{aligned}
  $$
\end{proof}

\begin{definition}[IIP projections]
\label{def:iip-projections}
  Define
  $$
    \alpha_\cip^\iip(F)
    \triangleq
    \cl{\{p\in M^\circ\mid F(p)\neq\bot'\}},
  $$
  and $\alpha_{\Dom'}^\iip(F) \triangleq \bigsqcup_{p\in M^\circ}'F(p).$
  with concretization
  $$
    \gamma_\cip^\iip(I)(p)
    \triangleq
    \begin{cases}
      \top'&p\in I\\
      \bot'&p\notin I
    \end{cases},
    \gamma_{\Dom'}^\iip(d)(p)\triangleq d.
  $$
\end{definition}

\begin{proposition}[Projection Galois connections]
\label{prp:iip-projection-gc}
  $$
    \Dom_\iip
    \GC{\alpha_\cip^\iip}{\gamma_\cip^\iip}
    \Dom_\cip,
    \qquad
    \Dom_\iip
    \GC{\alpha_{\Dom'}^\iip}{\gamma_{\Dom'}^\iip}
    \Dom',
  $$
  with $\alpha_\cip^\iip(\alpha_\iip(T)) =\alpha_\ili(T), \alpha_{\Dom'}^\iip(\alpha_\iip(T)) =\alpha'(T).$
\end{proposition}

\begin{proof}
  For a closed $I$, $\alpha_\cip^\iip(F)\subseteq I \iff F\sqsubseteq_\iip\gamma_\cip^\iip(I).$
  Also, $\bigsqcup_{p\in M^\circ}'F(p)\sqsubseteq'd \iff F\sqsubseteq_\iip\gamma_{\Dom'}^\iip(d).$

  Since $\gamma'(\bot')=\emptyset$,
  $\alpha'(X)=\bot'$ iff $X=\emptyset$.
  This gives the first marginal equality.
  The second follows from idempair coverage and preservation
  of joins by $\alpha'$.
\end{proof}

\subsubsection{IIP Concatenation}

For a finite idempair and an arbitrary idempair, $(P,[\epsilon])\icdot(Q,S)\triangleq(PQ,S).$
An infinite left idempair is absorbing.
The corresponding closed-set operation is $I\icdot J \triangleq I^\omega \cup \cl{\{q\icdot r\mid q\in I^+,\ r\in J\}}.$
In particular, the infinite part is retained even when
$J=\emptyset$.

Assume a monotone auxiliary-domain composition $\dcdot'$
satisfying $\gamma'(d)\tcdot\gamma'(e) \subseteq \gamma'(d\dcdot'e).$
Its best semantic reference is
$d\dcdot'_{\mathrm{best}}e \triangleq \alpha'(\gamma'(d)\tcdot\gamma'(e)).$
An effective implementation may supply any operator satisfying
the soundness condition.
Right-strictness is not required because infinite left traces
survive an empty right operand.

\begin{definition}[IIP concatenation]
\label{def:iip-concat}
  For $F,G\in\Dom_\iip$, define
  $$
    (F\dcdot_\iip G)(p)
    \triangleq
    F^\omega(p)
    \sqcup'
    \bigsqcup_{\substack{
      q\in M^{\circ+},\ r\in M^\circ\\
      F(q)\neq\bot',\ G(r)\neq\bot'\\
      p\in\cl{\{q\icdot r\}}}}'
      \bigl(F(q)\dcdot'G(r)\bigr),
  $$
  where
  $$
    F^\omega(p)\triangleq
    \begin{cases}
      F(p),&p\in M^{\circ\omega},\\
      \bot',&p\in M^{\circ+}.
    \end{cases}
  $$
\end{definition}

\begin{lemma}[Soundness of IIP concatenation]
\label{lem:iip-concat-sound}
  For $F,G\in\Dom_\iip$, $\gamma_\iip(F)\tcdot\gamma_\iip(G) \subseteq \gamma_\iip(F\dcdot_\iip G),$
  i.e., for $X,Y\subseteq\Trcs_P$,
  $\alpha_\iip(X\tcdot Y) \sqsubseteq_\iip \alpha_\iip(X)\dcdot_\iip\alpha_\iip(Y).$
\end{lemma}

\begin{proof}
  Infinite left traces are admitted by every applicable
  coordinate of $F^\omega$.

  Consider compatible traces
  $\rho\in\gamma_\iip(F)\cap\Trcs_P^+$ and
  $\pi\in\gamma_\iip(G)$.
  Soundness of idempair concatenation gives
  $$
    \alpha_\ili(\rho\tcdot\pi)
    \subseteq
    \alpha_\ili(\rho)\icdot\alpha_\ili(\pi).
  $$
  Every output membership therefore arises from some
  $q\in\alpha_\ili(\rho)$ and
  $r\in\alpha_\ili(\pi)$ through
  $\cl{\{q\icdot r\}}$.

  The concretization assumptions give
  $\rho\in\gamma'(F(q))$ and
  $\pi\in\gamma'(G(r))$.
  Both coordinates are nonbottom.
  Soundness of $\dcdot'$ admits the concatenated trace
  in the corresponding output coordinate.
  This proves the concretization inclusion.
  The abstraction inequality follows by adjunction.
\end{proof}
\subsubsection{Structural IIP Semantics}

For $\tau\in\{+,\omega\}$, let
$$
  \Dom_\iip^\tau
  \triangleq
  \{F\in\Dom_\iip
    \mid
    \forall p\notin M^{\circ\tau}:F(p)=\bot'\}.
$$
These are complete lattices with their induced pointwise orders.

\begin{definition}[Structural IIP semantics]
\label{def:struc-iip}
  For $\ell\in\Labs_P$, define $\mathsf Z_\ell \triangleq \{\sigma^\ell\mid\sigma\in\Envs_P\}.$
  $F_c\triangleq\hat\Sem_\iip^+\sem{c}, W_c\triangleq\hat\Sem_\iip^\omega\sem{c}.$
  For a guarded component $c$, $t_c\triangleq\alpha_\iip(\test\sem{c}), n_c\triangleq\alpha_\iip(\ntest\sem{c}).$ Define the semantics structurally, for:
  \begin{itemize}
    \item For an assignment or skip $a$, $F_a\triangleq\alpha_\iip(\Sem\sem{a}), W_a\triangleq\bot_\iip.$
    \item For an empty statement list $c$, $F_c\triangleq\alpha_\iip(\mathsf Z_{\lat{c}}), W_c\triangleq\bot_\iip.$
    \item For $c\Coloneqq\cif{\bexp}c_t$, $F_c\triangleq n_c\sqcup_\iip(t_c\dcdot_\iip F_{c_t}), W_c\triangleq t_c\dcdot_\iip W_{c_t}.$
    \item For a statement list $c\Coloneqq c_1\,c_2$, $F_c\triangleq F_{c_1}\dcdot_\iip F_{c_2}, W_c\triangleq W_{c_1} \sqcup_\iip (F_{c_1}\dcdot_\iip W_{c_2}).$
    \item For $c\Coloneqq\cwhile{\bexp}c_b$, $R_c\triangleq t_c\dcdot_\iip F_{c_b}, V_c\triangleq t_c\dcdot_\iip W_{c_b}.$
    Define $F_c\triangleq \mu X.(n_c\sqcup_\iip(R_c\dcdot_\iip X))$
    over $\Dom_\iip^+$, and $W_c\triangleq \nu Y.(V_c\sqcup_\iip(R_c\dcdot_\iip Y))$
    over $\Dom_\iip^\omega$.
    \item Blocks and programs inherit the semantics of
    their statement lists.
  \end{itemize}

  Therefore, $\hat\Sem_\iip\sem{c} \triangleq F_c\sqcup_\iip W_c.$
\end{definition}

\begin{theorem}[Soundness of structural IIP]
\label{thm:struc-iip-sound}
  For every component $c$ and $\tau\in\{+,\omega\}$, $\alpha_\iip(\Sem^\tau\sem{c}) \sqsubseteq_\iip \hat\Sem_\iip^\tau\sem{c}.$
  Therefore, $\alpha_\iip(\Sem\sem{c}) \sqsubseteq_\iip \hat\Sem_\iip\sem{c}.$
\end{theorem}

\begin{proof}
  Use structural induction and
  Lemma~\ref{lem:iip-concat-sound}.
  The atomic cases are immediate.
  Conditionals and statement lists follow from the corresponding
  concrete structural equations.

  Every finite maximal loop trace consists of finitely many
  completed iterations followed by a false-guard transition.
  Induction on the number of iterations places its abstraction
  below a finite iterate of the abstract finite transformer.
  Since $\alpha_\iip$ preserves joins, its least fixed point
  contains the abstraction of every finite maximal loop trace.

  Every infinite maximal loop trace either diverges within the
  first body execution or completes an iteration followed by
  an infinite loop execution.
  Let $Z_c\triangleq\alpha_\iip(\Sem^\omega\sem{c})$.
  The induction hypothesis and
  Lemma~\ref{lem:iip-concat-sound} give
  $Z_c\sqsubseteq_\iip
  V_c\sqcup_\iip(R_c\dcdot_\iip Z_c)$.
  Thus $Z_c$ lies below the greatest fixed point.
\end{proof}

\subsection{ILI Value Function (IVF)}
\label{ssec:ivf}

IVF associates each abstract trace query with the idempair
memberships supported by traces satisfying that query.
Larger query regions must admit at least the possibilities
of smaller query regions.

The piecewise state representation is inspired by
Courant and Urban's ranking-function domains
\cite{courant2017precise}. Here the leaf at an entry-state
region is a closed set of possible temporal behaviors.

\begin{definition}[ILI Value Function]
\label{def:ivf}
  Let $\Dom_\ivf$ be the complete lattice of monotone functions $H:\Dom'\to\Dom_\cip$
  with pointwise inclusion and lattice operations.

  Define $\alpha_\ivf(T)(d) \triangleq \alpha_\ili(T\cap\gamma'(d)),$
  i.e.,
  $$
    \alpha_\ivf(T)(d)
    =
    \bigcup_{\substack{
      \pi\in T\\
      \alpha'(\{\pi\})\sqsubseteq'd}}
      \alpha_\ili(\pi).
  $$
  $$
    \gamma_\ivf(H)
    \triangleq
    \{\pi\in\Trcs_P
      \mid
      \forall d\in\Dom':
      \pi\in\gamma'(d)
      \Longrightarrow
      \alpha_\ili(\pi)\subseteq H(d)\}.
  $$
\end{definition}

All queries containing a trace constrain its permitted
idempair memberships.
Monotonicity gives the equivalent concretization $\gamma_\ivf(H) = \{\pi\in\Trcs_P \mid \alpha_\ili(\pi) \subseteq H(\alpha'(\{\pi\}))\}.$

\begin{theorem}[IVF Galois connection]
\label{thm:ivf-sound}
  $$
    \cp{\wp(\Trcs_P),\subseteq}
    \GC{\alpha_\ivf}{\gamma_\ivf}
    \cp{\Dom_\ivf,\sqsubseteq_\ivf}.
  $$
\end{theorem}

\begin{proof}
  For $T\subseteq\Trcs_P$ and $H\in\Dom_\ivf$,
  $$
    \begin{aligned}
      \alpha_\ivf(T)\sqsubseteq_\ivf H
      &\iff
        \forall d\in\Dom', \pi\in T\cap\gamma'(d):
        \alpha_\ili(\pi)\subseteq H(d)
      \\
      &\iff T\subseteq\gamma_\ivf(H).
    \end{aligned}
  $$
\end{proof}

\begin{definition}[IVF temporal projection]
\label{def:ivf-projection}
  $$
    \alpha_\cip^\ivf(H)
    \triangleq
    \bigcup_{d\in\Dom'}H(d)=H(\top'),
    \gamma_\cip^\ivf(I)(d)\triangleq I.
  $$
\end{definition}

Then $\alpha_\cip^\ivf(H)\subseteq I \iff H\sqsubseteq_\ivf\gamma_\cip^\ivf(I),$
so these maps form a Galois connection and $\alpha_\cip^\ivf(\alpha_\ivf(T)) = \alpha_\ili(T).$

A numerical trace summary can be recovered semantically as
$\alpha'(\gamma_\ivf(H))$.
No additional adjunction for this summary is assumed.

\subsubsection{IVF Composition and Backward Propagation}

\newcommand{\bpre}{\mathsf{bpre}}
\newcommand{\monoCtrans}{\mathcal{K}}

\begin{definition}[IVF composition]
\label{def:ivf-concat}
  For $H_1,H_2\in\Dom_\ivf$, define $H_1\dcdot_\ivf H_2 \triangleq \alpha_\ivf(\gamma_\ivf(H_1)\tcdot\gamma_\ivf(H_2)).$
\end{definition}

This is a semantic specification of composition.
An effective implementation may use any monotone
overapproximation of this operator.

\begin{lemma}[Soundness of IVF composition]
\label{lem:ivf-concat-sound}
  For $X,Y\subseteq\Trcs_P$, $\alpha_\ivf(X\tcdot Y) \sqsubseteq_\ivf \alpha_\ivf(X)\dcdot_\ivf\alpha_\ivf(Y).$
\end{lemma}

\begin{proof}
  $X\subseteq\gamma_\ivf(\alpha_\ivf(X)), Y\subseteq\gamma_\ivf(\alpha_\ivf(Y))$ by the units of the adjunction.
  Apply monotonicity of concrete concatenation and
  $\alpha_\ivf$.
\end{proof}

\begin{definition}[IVF backward prefix propagation]
\label{def:ivf-backward}
  For a finite-prefix summary $F\in\Dom_\ivf^+$, define $\bpre_\ivf[F](H) \triangleq F\dcdot_\ivf H,$
  where $\Dom_\ivf^\tau \triangleq \{H\in\Dom_\ivf \mid \forall d\in\Dom': H(d)\subseteq M^{\circ\tau}\}, \tau\in\{+,\omega\}.$
\end{definition}

Here $H$ describes continuation traces.
Prefixing propagates their information backward through
the represented finite executions.

In particular, if $R\subseteq\Trcs_P^+$ and
$C\subseteq\Trcs_P$ satisfy $\alpha_\ivf(R)\sqsubseteq_\ivf F, \alpha_\ivf(C)\sqsubseteq_\ivf H,$
then $\alpha_\ivf(R\tcdot C) \sqsubseteq_\ivf \bpre_\ivf[F](H).$

\subsubsection{Structural Backward IVF Semantics}

We first define finite component summaries.
These are used to represent completed loop iterations.

\begin{definition}[Finite IVF summaries]
\label{def:ivf-finite}
  $F_c^\ivf\triangleq\hat\Sem_\ivf^+\sem{c}.$
  For a guarded component $c$, $t_c^\ivf\triangleq\alpha_\ivf(\test\sem{c}), n_c^\ivf\triangleq\alpha_\ivf(\ntest\sem{c}).$

  Define:
  \begin{itemize}
    \item For an assignment or skip $a$, $F_a^\ivf\triangleq\alpha_\ivf(\Sem\sem{a}).$
    \item For an empty statement list $c$, $F_c^\ivf\triangleq\alpha_\ivf(\mathsf Z_{\lat{c}}).$
    \item For $c\Coloneqq\cif{\bexp}c_t$, $F_c^\ivf \triangleq n_c^\ivf \sqcup_\ivf (t_c^\ivf\dcdot_\ivf F_{c_t}^\ivf).$
    \item For $c\Coloneqq c_1\,c_2$, $F_c^\ivf \triangleq F_{c_1}^\ivf\dcdot_\ivf F_{c_2}^\ivf.$
    \item For $c\Coloneqq\cwhile{\bexp}c_b$, $R_c^\ivf \triangleq t_c^\ivf\dcdot_\ivf F_{c_b}^\ivf$ and define $F_c^\ivf \triangleq \mu X.(n_c^\ivf \sqcup_\ivf (R_c^\ivf\dcdot_\ivf X))$
    over $\Dom_\ivf^+$.
    \item Blocks and programs inherit the finite summaries
    of their statement lists.
  \end{itemize}
\end{definition}

\begin{definition}[Structural backward IVF semantics]
\label{def:struc-ivf}
  For a component $c$, define a monotone continuation
  transformer $\monoCtrans_c:\Dom_\ivf\to\Dom_\ivf.$

  \begin{itemize}
    \item For an assignment or skip $a$, $\monoCtrans_a(H) \triangleq F_a^\ivf\dcdot_\ivf H.$
    \item For an empty statement list $c$, $\monoCtrans_c(H) \triangleq F_c^\ivf\dcdot_\ivf H.$
    \item For $c\Coloneqq\cif{\bexp}c_t$, $\monoCtrans_c(H) \triangleq (n_c^\ivf\dcdot_\ivf H) \sqcup_\ivf (t_c^\ivf\dcdot_\ivf\monoCtrans_{c_t}(H)).$
    \item For $c\Coloneqq c_1\,c_2$, $\monoCtrans_c(H) \triangleq \monoCtrans_{c_1}(\monoCtrans_{c_2}(H)).$
    \item For $c\Coloneqq\cwhile{\bexp}c_b$, $J_c \triangleq \nu Y.((t_c^\ivf\dcdot_\ivf \monoCtrans_{c_b}(\bot_\ivf)) \sqcup_\ivf (R_c^\ivf\dcdot_\ivf Y))$
    over $\Dom_\ivf^\omega$.

    $$\monoCtrans_c(H) \triangleq (\mu X.((n_c^\ivf\dcdot_\ivf H) \sqcup_\ivf (R_c^\ivf\dcdot_\ivf X))) \sqcup_\ivf J_c,$$
    where this least fixed point is taken over $\Dom_\ivf$.

    \item Blocks and programs inherit the continuation
    transformers of their statement lists.
  \end{itemize}

  Define $\hat\Sem_\ivf^\omega\sem{c} \triangleq \monoCtrans_c(\bot_\ivf),$
  and $\hat\Sem_\ivf\sem{c} \triangleq \hat\Sem_\ivf^+\sem{c} \sqcup_\ivf \hat\Sem_\ivf^\omega\sem{c}.$
\end{definition}

The equations preserve pure-infinite continuations.
In particular, $\monoCtrans_c(\bot_\ivf)$ belongs to
$\Dom_\ivf^\omega$.

For a loop, the least-fixed-point term accounts for finitely
many completed iterations followed by an exit and the supplied
continuation.
The greatest-fixed-point term accounts for divergence within
a body execution or infinitely many completed iterations.

\begin{theorem}[Soundness of structural backward IVF]
\label{thm:struc-ivf-sound}
  For a component $c$ and continuation set
  $C\subseteq\Trcs_P$, $\alpha_\ivf(\Sem\sem{c}\tcdot C) \sqsubseteq_\ivf \monoCtrans_c(\alpha_\ivf(C))$, and $\alpha_\ivf(\Sem^\tau\sem{c}) \sqsubseteq_\ivf \hat\Sem_\ivf^\tau\sem{c}$ with $\tau\in\{+,\omega\}.$
\end{theorem}

\begin{proof}
  Soundness of finite summaries follows by structural induction,
  using Lemma~\ref{lem:ivf-concat-sound} and finite loop
  unrolling.

  Prove the continuation statement by structural induction.
  Atomic components follow from composition soundness.
  Conditionals follow by joining the two guarded cases.
  Statement lists follow from associativity of concrete
  concatenation and monotonicity of the continuation
  transformers.

  For a loop, each finite maximal loop execution has finitely
  many completed iterations followed by a false-guard
  transition. Its composition with $C$ is covered by the
  least-fixed-point term.

  Every infinite maximal loop execution either diverges within
  the first body execution or completes an iteration followed
  by an infinite loop execution.
  The induction hypothesis for
  $\monoCtrans_{c_b}(\bot_\ivf)$ covers the first case.
  The finite summary $R_c^\ivf$ and composition soundness cover
  the second case.
  Thus, the abstraction of the infinite loop behavior is a
  post-fixed point of the transformer defining $J_c$.

  Finally, $\Sem\sem{c}\tcdot\emptyset = \Sem^\omega\sem{c},$
  so the continuation statement at $C=\emptyset$ establishes
  soundness of the infinite component.
\end{proof}

These greatest-fixed-point constructions provide sound
overapproximations. Preservation of greatest fixed points
by the abstractions is not assumed.

\subsubsection{State-Based Specialization}

A state-based realization gives a pointwise interpretation
analogous to piecewise ranking functions
\cite{courant2017precise}.
Instead of an ordinal bound on the remaining execution length,
a state is assigned a closed set of possible idempairs: $G:\Envs_P\to\Dom_\cip.$

For an assignment at source label $\ell$, define
$$
  \bigl(
    \mathsf{bassign}_\ivf^\ell
      \sem{\cbx=\aexp;}G
  \bigr)(\sigma)
  \triangleq
  \alpha_\cip(\ell)\icdot
  G\bigl(
    \sigma[\cbx\mapsto\aintp{\aexp}\sigma]
  \bigr).
$$
For a guarded transition at source label $\ell$, define
$$
  \bigl(
    \mathsf{btest}_\ivf^\ell\sem{\bexp}G
  \bigr)(\sigma)
  \triangleq
  \begin{cases}
    \alpha_\cip(\ell)\icdot G(\sigma),
      &\bintp{\bexp}\sigma=\true,\\
    \emptyset,&\text{otherwise}.
  \end{cases}
$$

These operations propagate continuation values by state
substitution and temporal prefixing.
A piecewise representation stores the resulting closed
idempair values over state regions.

This realization requires a specified state observation or
region abstraction. It is a specialization of the correlation
being represented, rather than an identification of states
with arbitrary elements of the generic trace domain $\Dom'$.

\subsection{Relationships and Precision}
\label{ssec:iip-ivf-relat-prec}

Both constructions retain information about the same
trace-idempair memberships, but organize their abstractions
differently.
IIP abstracts the traces supporting each idempair:
$$
  p\mapsto
  \alpha'\bigl(
    T\cap\gamma_\ili(\cl{\{p\}})
  \bigr).
$$
IVF records the memberships supported by each abstract trace
query:
$$
  d\mapsto\alpha_\ili(T\cap\gamma'(d)).
$$

For the exact auxiliary domain
$\Dom'=\wp(\Trcs_P)$ with identity abstraction,
$$
  \alpha_\iip(T)(p)
  =
  T\cap\gamma_\ili(\cl{\{p\}}),
$$
and
$$
  \alpha_\ivf(T)(D)
  =
  \alpha_\ili(T\cap D).
$$

\begin{proposition}[Exact auxiliary domain]
\label{prp:exact-auxiliary-domain}
  With the identity trace abstraction,
  $\gamma_\iip(\alpha_\iip(T))=T, \gamma_\ivf(\alpha_\ivf(T))=T.$
\end{proposition}

\begin{proof}
  Idempair coverage gives $\bigcup_{p\in M^\circ}\alpha_\iip(T)(p)=T.$
  Together with the IIP adjunction, this proves the first
  equality.

  For IVF, if $\pi\notin T$, the singleton query
  $D=\{\pi\}$ gives
  $\alpha_\ivf(T)(D)=\emptyset$.
  Since $\alpha_\ili(\pi)\neq\emptyset$, concretization excludes
  $\pi$. The reverse inclusion follows from the adjunction.
\end{proof}

Thus, complete finite and infinite traces are retained in either
representation when the auxiliary abstraction is exact.

For a general auxiliary domain, define translations
$$
  \mathsf{to}_\ivf(F)
  \triangleq
  \alpha_\ivf(\gamma_\iip(F)),
  \qquad
  \mathsf{to}_\iip(H)
  \triangleq
  \alpha_\iip(\gamma_\ivf(H)).
$$
The units of the adjunctions give
$$
  \gamma_\iip(F)
  \subseteq
  \gamma_\ivf(\mathsf{to}_\ivf(F)),
$$
and
$$
  \gamma_\ivf(H)
  \subseteq
  \gamma_\iip(\mathsf{to}_\iip(H)).
$$
These translations are sound.
They do not establish a precision ordering between arbitrary
implementations of the two domains.

An exact relation between states and temporal behaviors
can be represented by supports or by values at states.
Precision depends on the abstraction used for that
relation. For example, let $\mathsf F$ be an overlap class of finite
idempairs and $\mathsf I$ an overlap class of infinite
idempairs. On the three states $x\in\{1,2,3\}$, suppose
$G(1)=G(3)=\mathsf I, G(2)=\mathsf F.$
Taking the interval hull of the support $\{1,3\}$ for
$\mathsf I$ gives $[1,3]$, which spuriously admits the
infinite behavior at $x=2$. A piecewise representation
with separate cells for the three states preserves the
distinction. A disjunctive support storing $\{1\}$ and
$\{3\}$ separately also preserves it.

\subsection{Property Verification}
\label{ssec:correlated-verification}

For either $A\in\{\iip,\ivf\}$, $\alpha_\cip^A(\alpha_A(T)) = \alpha_\ili(T).$
Thus, a sound correlated result yields a sound temporal result
through its CIP projection.

\begin{theorem}[Verification by correlated semantics]
\label{thm:correlated-verification}
  For $A\in\{\iip,\ivf\}$, if $\alpha_\cip^A(\hat\Sem_A\sem{P}) \subseteq \alpha_\cip(E),$
  then $\Sem_\ilw\sem{P}\subseteq E.$
\end{theorem}

\begin{proof}
  Structural soundness and monotonicity of the projection give
  $$
    \begin{aligned}
      \alpha_\ili(\Sem\sem{P})
      &=
      \alpha_\cip^A(\alpha_A(\Sem\sem{P}))
      \\
      &\subseteq
      \alpha_\cip^A(\hat\Sem_A\sem{P})
      \\
      &\subseteq
      \alpha_\cip(E).
    \end{aligned}
  $$
  Since
  $\alpha_\ili=\alpha_\cip\circ\alpha_\ilw$,
  the CIP adjunction gives $\Sem_\ilw\sem{P} \subseteq \gamma_\cip(\alpha_\cip(E)).$
  Property saturation for the chosen quotient gives $\gamma_\cip(\alpha_\cip(E))=E.$
\end{proof}

The finite idempair carrier bounds the number of IIP coordinates
and the number of possible IVF leaf values.
It does not make either correlated domain finite when $\Dom'$
is infinite.
Effective representations, implementations of the composition
operators, and convergence controls for the fixed-point
iterations are developed in the next section.

\section{Effective Analysis and Convergence}
\label{sec:analy-conv}

\newcommand{\boxdom}{\mathrm{box}}

Fix a finite property-adequate quotient $M$ with identity fiber
$\{\epsilon\}$. The effective analyses use the endpoint and entry
observations of Proposition~\ref{prp:effective-observations}.
Forward IIP propagates boxes along finite prefixes and recovers
infinite behaviors from the retained graph. Backward IVF propagates
remaining behaviors over entry-state cells.
Theorem~\ref{thm:box-analysis-sound-conv} proves soundness and
termination of these control-flow computations.

\subsection{Box Abstraction and Numerical Transfers}
\label{ssec:struc-trans-op}

We use the standard nonrelational interval domain
\cite[Sections~4.1,4.5,4.7]{mine2017tutorial}.
A nonbottom box $b$ maps each variable $v$ to a nonempty
integer interval $[l_v,u_v]$, allowing infinite endpoints.
Its concretization is
$$
  \gamma_\boxdom(b)
  =\{\sigma\in\Envs_P
       \mid\forall v:\sigma(v)\in b(v)\},
  \qquad
  \gamma_\boxdom(\bot_\boxdom)=\emptyset.
$$
For $X\neq\emptyset$, define
$$
  \begin{aligned}
    \alpha_\boxdom(X)(v)
      &\triangleq\left[
          \inf_{\sigma\in X}\sigma(v),
          \sup_{\sigma\in X}\sigma(v)
        \right],\\
    \alpha_\boxdom(\emptyset)&\triangleq\bot_\boxdom.
  \end{aligned}
$$
These maps form the usual box Galois connection.
Order is coordinate-wise inclusion, join is interval hull,
and meet is intersection, with an empty coordinate normalized
to bottom.

Ordinary interval widening is
$$
  [l,u]\nabla[l',u']\triangleq[L,U],
$$
where
$$
  \begin{aligned}
    L&=
      \begin{cases}
        l,&l'\geq l,\\
        -\infty,&\text{otherwise},
      \end{cases}\\
    U&=
      \begin{cases}
        u,&u'\leq u,\\
        +\infty,&\text{otherwise}.
      \end{cases}
  \end{aligned}
$$
We use $\bot\nabla b\triangleq b$, $b\nabla\bot\triangleq b$, and lift widening
pointwise to boxes.

Let a control-flow edge $e:\ell_e\to\ell'_e$ have guard $B_e$,
update $f_e$, and emitted label $\ell_e$.
Numerical postimages and preimages are effective, monotone,
strict at bottom, and satisfy
$$
  \begin{aligned}
    \mathsf{post}_e(\gamma_\boxdom(b))
      &\subseteq
        \gamma_\boxdom(\mathsf{post}_\boxdom[e](b)),\\
    \mathsf{pre}_e(\gamma_\boxdom(b))
      &\subseteq
        \gamma_\boxdom(\mathsf{pre}_\boxdom[e](b)).
  \end{aligned}
$$
Here the concrete operations are the guarded image and inverse
image of $f_e$.
Assignments are evaluated on their incoming information.
For example,
$\mathsf{post}_\boxdom[x:=x+1]([1,1])=[2,2]$.

The effective IIP analysis specializes the finite-prefix component of the generic construction. Infinite behavior is subsequently overapproximated through the finite prefix graph and its infinite paths. For a finite trace, write $\operatorname{outenv}(\pi)$ for its
last environment and $\operatorname{inenv}(\pi)$ for its first;
the latter also applies to infinite traces.
For finite-prefix IIP, the auxiliary observation on
$T\subseteq\Trcs_P^+$ is
$$
  \alpha'_{\mathrm{out}}(T)
  \triangleq
  \alpha_\boxdom
    \{\operatorname{outenv}(\pi)\mid\pi\in T\}.
$$
Thus, $\mathcal U_\ell(p)$ bounds final environments of prefixes
ending at $\ell$ with finite idempair $p$.
An edge acts by
$$
  (\mathsf{ext}_\iip[e](U))(p)
  \triangleq
  \bigsqcup_{\substack{
      q\in M^{\circ+}\\
      p\in\cl{\{q\icdot([\ell_e],[\epsilon])\}}
  }}^\boxdom
    \mathsf{post}_\boxdom[e](U(q)).
$$

Applying Definition~\ref{def:iip} to finite traces with
auxiliary observation $\alpha'_{\mathrm{out}}$ gives
$$
  \alpha_\iip^{\mathrm{out}}(T)(p)
  \triangleq
  \alpha_\boxdom
  (\{\operatorname{outenv}(\pi)\mid
           \pi\in T,\ p\in\alpha_\ili(\pi)\}),
  \qquad p\in M^{\circ+}.
$$
For a set $T$ of finite prefixes ending at $\ell_e$, let
$\operatorname{extend}_e(T)$ be the set obtained by
extending each prefix along $e$ whenever its guard holds.
Then
$$
  \alpha_\iip^{\mathrm{out}}(\operatorname{extend}_e(T))
  \sqsubseteq_\iip
  \mathsf{ext}_\iip[e](\alpha_\iip^{\mathrm{out}}(T)).
$$
Indeed, if a prefix has finite idempair $q$, its
extension has pair $p=q\icdot([\ell_e],[\epsilon])$.
The postimage of the box at $q$ contains the concrete
successor environment, and the join defining
$\mathsf{ext}_\iip[e]$ places that postimage at $p$.

State-based IVF assigns possible remaining behaviors to entry
environments:
$$
  G_T(\sigma)
  \triangleq
  \bigcup_{\substack{
      \pi\in T\\
      \operatorname{inenv}(\pi)=\sigma
  }}
    \alpha_\ili(\pi).
$$
Its concretization admits $\pi$ when
$$
  \alpha_\ili(\pi)
  \subseteq G(\operatorname{inenv}(\pi)).
$$
The corresponding Galois connection follows pointwise.

This realization is compatible with the generic IVF
construction. With the entry-state observation
$$
  \alpha'_{\mathrm{in}}(T)
  \triangleq
  \alpha_\boxdom
    \{\operatorname{inenv}(\pi)\mid\pi\in T\},
$$
put
$$
  H_G(b)\triangleq 
  \bigcup_{\sigma\in\gamma_\boxdom(b)}G(\sigma).
$$
Then $\alpha_\ivf(T)=H_{G_T}$.
In particular, an IVF query concerns entry environments.

\begin{proposition}[State observations used by the effective analyses]
\label{prp:effective-observations}
For finite prefixes ending at label $\ell$, the forward collecting
map is $\alpha_\iip^{\mathrm{out}}$. Its right adjoint admits a prefix
$\pi$ exactly when $\operatorname{outenv}(\pi)$ belongs to the box
at $\ell$ indexed by the finite pair
$([\alpha_\ilw(\pi)],[\epsilon])$.

For suffixes starting at label $\ell$, let $T_\ell$ be their
collecting semantics. On a partition cell
$C_i=\gamma_\boxdom(b_i)$, the backward collecting map is
$\alpha_\ivf(T_\ell)(b_i)$. Its right adjoint admits a suffix $\pi$
exactly when $\alpha_\ili(\pi)$ is contained in the value at
$(\ell,C_i)$ for the cell containing $\operatorname{inenv}(\pi)$.
\end{proposition}

\begin{proof}
The forward statement follows from the box adjunction at each
label and history coordinate. For the backward statement,
$\alpha_\ivf(T_\ell)(b_i)$ is the union of $\alpha_\ili(\pi)$ over
the suffixes in $T_\ell$ whose entry environments belong to $C_i$.
The stated concretization follows by the defining property of union.
\end{proof}

The semantic backward action of an edge is
$$
  (\mathsf B_eG)(\sigma)
  \triangleq 
  \begin{cases}
    \eta_\cip(\ell_e)\icdot G(f_e(\sigma)),
      &B_e(\sigma),\\
    \emptyset,&\text{otherwise}.
  \end{cases}
$$
Thus increment uses $G(x+1)$ and decrement uses $G(x-1)$.
Temporal information is prefixed while state information is
propagated through the update.

\subsection{IIP Widening}
\label{ssec:iip-wid}

Let $A_0\subseteq\gamma_\boxdom(b_0)$ be the permitted initial
environments. Write
$\ell_{\mathrm{in}}=\lat{P}$,
$\ell_{\mathrm{out}}=\laf{P}$, and
$p_\epsilon=([\epsilon],[\epsilon])$.
The seed $\mathcal B$ is bottom except for
$\mathcal B_{\ell_{\mathrm{in}}}(p_\epsilon)=b_0.$
The forward prefix transformer is
$$
  (\Phi_\iip^{\mathrm{pref}}(\mathcal U))_\ell
  \triangleq 
  \mathcal B_\ell
  \sqcup_\iip
  \bigsqcup_{e:\ell'_e=\ell}^\iip
    \mathsf{ext}_\iip[e](\mathcal U_{\ell_e}).
$$

Widening acts independently on each idempair coordinate:
$$
  (F\nabla_\iip G)(p)
  \triangleq 
  F(p)\nabla_\boxdom G(p).
$$
Lifting it also over labels, iterate from bottom:
$$
  \mathcal U_{n+1}
  \triangleq 
  \mathcal U_n\nabla_\iip
  \bigl(
    \mathcal U_n\sqcup_\iip
    \Phi_\iip^{\mathrm{pref}}(\mathcal U_n)
  \bigr).
$$
A fixed finite widening delay is permitted.
Optional narrowing runs for a fixed finite number of
rounds. From a pre-fixed point $\mathcal U$, a narrowing
step may return $\mathcal U'$ satisfying
$$
  \Phi_\iip^{\mathrm{pref}}(\mathcal U)
  \sqsubseteq_\iip \mathcal U'
  \sqsubseteq_\iip \mathcal U.
$$
By monotonicity of $\Phi_\iip^{\mathrm{pref}}$,
$\mathcal U'$ is again a pre-fixed point. Widening changes numerical supports; it does not merge
idempair coordinates.

\subsection{IVF State Partitions and Extrapolation}
\label{ssec:ivf-wid-refi}

For IVF, we use a bounded-partition specialization of the
state representation and domain-extrapolation pattern of
\cite[Sections~3--4]{courant2017precise}.
Leaves contain closed idempair sets rather than ordinal-valued
ranking functions. Their order is inclusion of possible behaviors.

Fix a finite box partition
$$
  \Pi\Coloneqq\{C_i=\gamma_\boxdom(b_i)\}_{i=1}^K
$$
of $\Envs_P$.
For $\sigma\in C_i$, define
$$
  \begin{aligned}
    (\mathsf{extrap}_\Pi G)(\sigma)
      &\triangleq\bigcup_{\tau\in C_i}G(\tau),\\
    G\nabla_{\ivf,\Pi}H
      &\triangleq\mathsf{extrap}_\Pi(G\sqcup H).
  \end{aligned}
$$
Extrapolation is monotone, extensive, and idempotent.
The widening contains both operands. For $\sigma\in C_i$,
$(\mathsf{extrap}_{\Pi}G_T)(\sigma) = H_{G_T}(b_i) = \alpha_\ivf(T)(b_i).$
In a decision-tree representation, extrapolation drops
unretained state tests and unions their leaves.
Its convergence control lies in the retained partition;
leaf values use ordinary CIP union.

For $G$ constant on $\Pi$, let $G_i$ denote its value on $C_i$.
Compile the backward action as
$$
  (\mathsf B^\#_{e,\Pi}G)_i
  \triangleq 
  \bigcup_{\substack{
      j\\
      b_i\sqcap_\boxdom
      \mathsf{pre}_\boxdom[e](b_j)
      \neq\bot_\boxdom
  }}
    \eta_\cip(\ell_e)\icdot G_j.
$$
Suppose $e$ takes $\sigma\in C_i$ to $f_e(\sigma)\in C_j$.
By soundness of the numerical preimage,
$$
  \sigma\in C_i\cap
  \gamma_\boxdom(\mathsf{pre}_\boxdom[e](b_j)).
$$
Thus the box meet in the definition of
$\mathsf B^\#_{e,\Pi}$ is nonbottom, so the union for
$C_i$ includes $\eta_\cip(\ell_e)\icdot G_j$.
Since $G$ is constant on each cell, $G_j=G(f_e(\sigma))$.
Hence $\mathsf B_eG\sqsubseteq\mathsf B^\#_{e,\Pi}G$.
The cell transitions can be computed once per partition
and reused throughout its iterations.

The finite backward transformer $\Phi_{\ivf,\Pi}^+$ has exit
value $\eta_\cip(\epsilon)$ and internal value
$$
  (\Phi_{\ivf,\Pi}^+(\mathcal G))_\ell
  \triangleq 
  \bigcup_{e:\ell_e=\ell}
    \mathsf B^\#_{e,\Pi}G_{\ell'_e}.
$$

For infinite suffixes, choose closed sound temporal bounds
$C_\ell^\omega$, with
$C_{\ell_{\mathrm{out}}}^\omega=\emptyset$, and define
$$
  (\Psi_{\ivf,\Pi}^{\omega,C}(\mathcal W))_\ell
  \triangleq 
  C_\ell^\omega\cap
  \bigcup_{e:\ell_e=\ell}
    \mathsf B^\#_{e,\Pi}W_{\ell'_e}.
$$
The default internal bound is $M^{\circ\omega}$.
The infinite-word language of the state-forgetting control-flow
graph can provide sharper bounds.
This restriction is useful because an abstract gfp can be
coarser than direct $\omega$-iteration
\cite{hofmann2014abstract}.

Starting with $\mathcal G_0^+\triangleq \bot$ and
$\mathcal W_{0,\ell}\triangleq C_\ell^\omega$, compute
$$
  \begin{aligned}
    \mathcal G_{n+1}^+
      &\triangleq 
      \mathcal G_n^+\nabla_{\ivf,\Pi}
      \Phi_{\ivf,\Pi}^+(\mathcal G_n^+),\\
    \mathcal W_{n+1}
      &\triangleq 
      \mathcal W_n\cap
      \Psi_{\ivf,\Pi}^{\omega,C}(\mathcal W_n).
  \end{aligned}
$$
All operations are pointwise over labels.
Fix $B\in\mathbb N$ and allow at most $B$ predicate
refinements. Each refinement effectively produces a
finite box partition of $\Envs_P$. For the new partition,
restart the finite backward iteration from bottom and
the infinite backward iteration from sound temporal
bounds. There are therefore at most $B+1$ backward
solving phases.

\begin{theorem}[Convergence and soundness]
\label{thm:iip-wid-conv}
\label{thm:ivf-wid-conv}
  IIP stabilizes at a pre-fixed point covering all reachable
  finite prefixes. For fixed $\Pi$, the IVF systems stabilize
  and cover finite and infinite remaining executions.
\end{theorem}

\begin{proof}
  The forward table has finitely many label--history
coordinates, each with finitely many interval endpoints.
After the finite delay, widening can make a nonbottom
lower endpoint decrease only by setting it to $-\infty$.
An upper endpoint can increase only by being set to
$+\infty$. Each endpoint therefore changes finitely
often, so the iteration stabilizes. Since widening
contains both operands, the stable table satisfies
$$
  \Phi_\iip^{\mathrm{pref}}(\mathcal U_*)
  \sqsubseteq_\iip \mathcal U_*.
$$
The seed covers every zero-transition prefix from $A_0$.
If a prefix is covered, soundness of the edge transfer
and the pre-fixed-point inequality cover its one-edge
extensions. Induction on prefix length gives the result.
The same argument applies to the result of bounded
narrowing.

  IVF has finitely many label--cell--idempair memberships.
  Finite updates add memberships and infinite updates remove
  them. Finite soundness follows by induction from the exit
  seed and soundness of the backward edge action.

  Let $Z_{\ell,i}$ be the union of $\alpha_\ili(\pi)$ over
  concrete infinite suffixes $\pi$ starting at label $\ell$
  with entry environment in $C_i$.
  Soundness of the temporal bounds gives
  $Z\sqsubseteq\mathcal W_0$.
  Every such suffix has a first edge followed by an infinite
  suffix. Temporal prefixing and cell-transition soundness give
  $$
    Z\sqsubseteq\Psi_{\ivf,\Pi}^{\omega,C}(Z).
  $$
  If $Z\sqsubseteq\mathcal W_n$, monotonicity therefore gives
  $$
    Z
    \sqsubseteq
    \mathcal W_n\cap
    \Psi_{\ivf,\Pi}^{\omega,C}(\mathcal W_n)
    =
    \mathcal W_{n+1}.
  $$
  Thus every descending iterate, including its stable result,
  covers the concrete infinite suffixes.
\end{proof}

The descending computation is not an application of ordinary
upper-bound widening to a gfp.
For example, the countdown loop
$\cb{while}(x>0)\ x:=x-1$ has decreasing infinite-candidate
supports $(n,\infty)$.
Their intersection is empty, but interval widening cannot
replace a nonempty candidate by bottom.
A fixed finite partition may retain a spurious unbounded tail.
Universal termination then requires a stronger progress
argument or a representation capable of discharging that tail.

\subsection{Precision of Component Products}
\label{ssec:box-product-precision}

The generic component products of
Sec.~\ref{sec:state-idempair} remain semantic specifications.
For IIP, their best abstract reference is
$$
  F\dcdot_\iip^{\mathrm{best}}G
  \triangleq
  \alpha_\iip
    (\gamma_\iip(F)\tcdot\gamma_\iip(G)).
$$
By Lemma~\ref{lem:iip-concat-sound} and the IIP adjunction,
$$
  F\dcdot_\iip^{\mathrm{best}}G
  \sqsubseteq_\iip
  F\dcdot_\iip G.
$$
A sound effective product overapproximates this reference.
The componentwise IIP construction need not attain it;
the generic IVF product is defined by its corresponding
whole-summary concretization.
The code-directed edge actions above are justified directly
by their guarded numerical transfers, rather than identified
with these whole-summary products.

More generally, for either generic correlation abstraction
and a sound effective product $\dcdot_A^\#$,
$$
  \begin{aligned}
    \alpha_A(X\tcdot Y)
      &\sqsubseteq_A
        \alpha_A
        \bigl(
          \gamma_A\alpha_A(X)
          \tcdot
          \gamma_A\alpha_A(Y)
        \bigr)\\
      &\sqsubseteq_A
        \alpha_A(X)\dcdot_A^\#\alpha_A(Y).
  \end{aligned}
$$
The first inclusion measures information discarded by the
operand summaries; the second isolates the additional loss
of implementing their composition.
Convergence controls can enlarge the result further.

Several losses should therefore be distinguished:
quotient reduction merges temporal histories; interval hull
fills holes in their numerical supports; endpoint-only
summaries discard entry--exit dependence; and widening or
partition merging removes further numerical distinctions.
These losses can interact.

The finite-prefix plus infinite-continuation case also depends
on the state observation.
Consider the alternative observation that records final
environments for finite traces and every visited environment
for infinite traces.
For compatible finite $\rho$ and infinite $\pi$,
$$
  \operatorname{vis}(\rho\tcdot\pi)
  =
  \operatorname{vis}(\rho)\cup\operatorname{vis}(\pi).
$$
A final box for $\rho$ does not bound its earlier states.
Thus $\top_\boxdom$ is a sound fallback, and can even be exact:
$x:=0$ from unrestricted inputs, followed by an infinite
execution staying at zero, has final-prefix and suffix boxes
$[0,0]$, but its collected visited states are all integers.

If a prefix-visit bound $V$ and an infinite-suffix visit bound
$C$ are available, the improved sound result is
$$
  \alpha_\boxdom
    (\operatorname{vis}(\rho\tcdot\pi))
  \sqsubseteq_\boxdom V\sqcup_\boxdom C.
$$
Such bounds can be propagated alongside a prefix state box $b$:
for
$b'=\mathsf{post}_\boxdom[e](b)\neq\bot_\boxdom$,
use
$$
  (b,V)\longmapsto(b',V\sqcup_\boxdom b'),
$$
starting with $(b_0,b_0)$ and widening both components
pointwise. A bottom postimage propagates no contribution.
This addresses omitted visits, while interface and convexity
losses may remain.

Practical refinements include:
typing summaries by entry and exit labels;
analyzing a suffix under its reachable prefix-exit box;
retaining input--output relations for modular summaries
\cite[Section~5.1.3]{mine2017tutorial};
protecting guard predicates during IVF extrapolation;
and splitting a temporal class or numerical support when a
merge creates a relevant spurious behavior.
Each refinement is budgeted.
Successful verification still depends on the distinctions
retained.

\subsection{Projection to Maximal Behaviors}
\label{ssec:prefix-refinement}
\label{ssec:wid-sound-conv}

For IIP, retain vertices $(\ell,p)$ and an edge
$(\ell_e,q)\xrightarrow{\ell_e}(\ell'_e,p)$ when
$$
  \begin{gathered}
    p\in\cl{\{q\icdot([\ell_e],[\epsilon])\}},\\
    \mathsf{post}_\boxdom[e]
      (\mathcal U_{*,\ell_e}(q))
      \neq\bot_\boxdom.
  \end{gathered}
$$
The initial vertex is $(\ell_{\mathrm{in}},p_\epsilon)$.
Accept finite paths only at the original exit, and accept
infinite paths.
Let $L_\iip$ be this mixed-regular language and put
$$
  \widehat I_\iip=\alpha_\cip(L_\iip).
$$
This abstraction is effectively computed by finite-word and
B\"uchi automata operations.
History coordinates are kept separate during edge-feasibility
checks.

For IVF, define
$$
  \widehat G_\ell\triangleq G_{*,\ell}^+\cup W_{*,\ell},
  \qquad
  \widehat I_\ivf\triangleq 
  \bigcup_{\sigma\in\gamma_\boxdom(b_0)}
    \widehat G_{\ell_{\mathrm{in}}}(\sigma).
$$
Only partition cells intersecting the initial box contribute,
so this union is finite at the representation level.

\begin{theorem}[Effective verification]
\label{thm:box-analysis-sound-conv}
\label{thm:prefix-refined-verification}
  Under the transfer conditions of
Section~\ref{ssec:struc-trans-op}, the widening and
narrowing conditions of Section~\ref{ssec:iip-wid},
and the partition, temporal-bound, and refinement
conditions of Section~\ref{ssec:ivf-wid-refi},
both analyses terminate.
  For maximal executions $\Sem\sem{P;A_0}$ starting in $A_0$,
  $$
    \alpha_\ili(\Sem\sem{P;A_0})
    \subseteq\widehat I_A,
    \qquad A\in\{\iip,\ivf\}.
  $$
  So
  $\widehat I_A\subseteq\alpha_\cip(E)$ implies
  $\alpha_\ilw(\Sem\sem{P;A_0})\subseteq E$.
\end{theorem}

\begin{proof}
  Theorem~\ref{thm:iip-wid-conv} gives termination of the
  forward iteration and of each fixed-partition backward
  phase. There are at most $B+1$ backward phases. The
  retained graph is finite, and the automata operations
  used for the forward projection are effective.

  Consider a concrete maximal execution starting in $A_0$.
  Each finite prefix ends at an environment covered by the
  forward box at its label and history coordinate.
  If the execution takes edge $e$ from that prefix, its
  successor belongs to the concretization of the
  corresponding numerical postimage. That postimage is
  therefore nonbottom, and the next history coordinate
  satisfies the temporal edge condition. Thus every edge
  of the execution is retained with its original label.
  A finite maximal execution reaches the original exit,
  and an infinite execution gives an infinite path.
  Hence $\alpha_\ilw(\Sem\sem{P;A_0})\subseteq L_\iip$,
  which yields the bound by $\widehat I_\iip$.

  For IVF, the finite and infinite suffix invariants
  cover the execution at its initial environment.
  That environment belongs to $\gamma_\boxdom(b_0)$,
  so its cell contributes to the union defining
  $\widehat I_\ivf$. This yields the backward bound.

  Finally, $\alpha_\ili=\alpha_\cip\circ\alpha_\ilw$.
  By adjunction, inclusion of either projected result
  in $\alpha_\cip(E)$ gives
  $$
    \alpha_\ilw(\Sem\sem{P;A_0})
    \subseteq \gamma_\cip(\alpha_\cip(E))=E,
  $$
  where the equality follows from adequacy.
\end{proof}

\section{Evaluation}
\label{sec:eval}

We give a worked calculation with finite enumeration and
reference transfer counts.
It compares precision and work under specified configurations.
The numerical domain is boxes throughout.
The reported counts do not constitute a runtime or memory
benchmark.

\subsection{Program and Specification}
\label{ssec:eval-specification}

Initial $x,y$ range over mathematical integers.
The labels \texttt{Lp}, \texttt{Lm}, and \texttt{Z} are observed;
write them as $\ell_+,\ell_-,z$, respectively.

\begin{verbatim}
l0: if (x > 0)
Lp:     x = 1;
l2: if (x < 0)
Lm:     x = -1;
l4: while (y > 0) {
l5:     x = x + x;
l6:     y = y - 1;
    }
l7: if (x == 0)
Z:      ;
l9: ;
l10:
\end{verbatim}

We verify
$$
  \varphi\Coloneqq
  \neg\mathbf F
    ((\ell_+\lor\ell_-)\land\mathbf F z),
  \qquad E\Coloneqq\sem{\varphi}.
$$
The formula tests three labels, $\ell_+$, $\ell_-$, and $z$.
Every other program label is mapped to a fourth letter $o$, so each
such transition still contributes one letter to the observed word.
Quotient enumeration over $\{o,\ell_+,\ell_-,z\}$ gives 815 SSC
classes. Restricting the alphabet to $\{\ell_+,\ell_-,z\}$ gives 64.

The SSC implementation is available at~\url{https://github.com/zayn7lie/ssc4ltl}.
The enumeration uses the alphabet $\{o,\ell_+,\ell_-,z\}$.

Thus, a marked execution must never subsequently reach $z$.
Doubling preserves the sign of $x$; initial zero executes
neither marker and reaches $z$.
All concrete executions satisfy $\varphi$.
They also terminate because $y$ decreases while positive.
We verify the safety property $\varphi$; this proof does not
require eliminating every spurious infinite execution.

The numerical calculation uses best interval abstractions of the images of reset, doubling, and translation, and best interval filters for the
unary guards. In particular,
$$
  [l,u]\xrightarrow{x:=x+x}[2l,2u],
  \qquad
  [l,u]\xrightarrow{y:=y-1}[l-1,u-1],
$$
on the updated coordinate.
Equality filters intersect with $\{0\}$; disequality takes
the interval hull after removing zero.
IVF uses the corresponding affine inverse images.

\subsection{SSC and Sound Quotient Reduction}
\label{ssec:eval-ssc}

Let $O=\Gamma_P\setminus\{\ell_+,\ell_-,z\}$.
Every letter in $O$ has the same SSC signature, denoted by $o$.
We therefore compute SSC over
$\bar\Gamma=\{o,\ell_+,\ell_-,z\}$.
We expand $\mathbf F\theta$ as $\top\mathbf U\theta$ and
conjunction by De Morgan's law.
These syntax choices fix the construction.

The intermediate quotient sizes are
$$
  \begin{array}{c|cccc}
    \text{formula}
      &\top
      &\ell_+\lor\ell_-
      &\mathbf F z
      &(\ell_+\lor\ell_-)\land\mathbf F z\\\hline
    \text{classes}&2&4&5&9
  \end{array}
$$
The nine operand classes $\rho$ for the outer until are
$e=\{\epsilon\}$ and, for $t\in\{o,\ell_+,\ell_-\}$,
$$
  \begin{aligned}
    A_t&=t\{o,\ell_+,\ell_-\}^*,&
    B&=z^+,\\
    C_t&=t\bar\Gamma^*z\bar\Gamma^*,&
    D&=z^+\{o,\ell_+,\ell_-\}\bar\Gamma^*.
  \end{aligned}
$$
The outer signature is the reduced list of these suffix classes.

There are $16$ signatures without $z$, including the empty
signature, and one for nonempty words containing only $z$.
For words containing both kinds of letters, there are
$49\cdot15$ signatures ending in a non-$z$ letter and
$15+48$ ending in $z$.
Here $15$ counts nonempty reduced lists of three classes, and
$$
  49=\sum_{k=0}^3(k+1)\frac{3!}{(3-k)!}
$$
counts reduced lists containing $D$ and any subset of the
three $C_t$ classes.
Consequently,
$$
  |M_\ssc|=16+1+49\cdot15+15+48=815.
$$
Multiplication uses Lemma~\ref{lem:ssc-monoid}.
Finite enumeration gives $19\,101$ idempairs.

Two smaller sound quotients are useful.
A three-state safety monitor records unmarked, marked, and
error: either marker sets the marked state, and $z$ then enters
the absorbing error.
A five-state refinement distinguishes the two markers and their
joint occurrence.
Separate $\epsilon$ from nonempty words in both transformation
monoids.
Denote the resulting monoids by
$M_\mathrm{m}$ and $M_\mathrm{s}$.

For the five states $(U,P,N,B,E)$, the letter transformations,
written as tuples of their images, are
$$
  \begin{array}{c|ccccc}
    &U&P&N&B&E\\\hline
    o&U&P&N&B&E\\
    \ell_+&P&P&B&B&E\\
    \ell_-&N&B&N&B&E\\
    z&U&E&E&E&E
  \end{array}
$$
Identifying $P,N,B$ gives the three-state monitor. To see
that the five-state monitor transformation is determined
by an SSC class, read the following information from its
reduced list. A marker $t\in\{\ell_+,\ell_-\}$ occurs
exactly when $A_t$ or $C_t$ appears in the list. A $z$
occurs exactly when $B$ or $D$ appears. A marker precedes
a $z$ exactly when $C_{\ell_+}$ or $C_{\ell_-}$ appears.

From $U$, the monitor reaches error exactly when a marker
precedes a $z$. From any of $P,N,B$, it reaches error
exactly when a $z$ occurs. A safe outcome records the
union of the initial and observed markers, and error is
absorbing. Thus the reduced list determines the entire
transformation. The empty signature represents the
separate identity. The resulting homomorphism from
$M_\ssc$ onto $M_\mathrm{s}$ is surjective by construction.
Identifying the marked states gives the homomorphism onto
$M_\mathrm{m}$.

Let $h_\mathrm{m}:\bar\Gamma^*\twoheadrightarrow M_\mathrm{m}$
be the word morphism of the three-state monitor. Write
$$
  a\Coloneqq h_\mathrm{m}(o),\qquad
  \lambda\Coloneqq h_\mathrm{m}(\ell_+)=h_\mathrm{m}(\ell_-),\qquad
  \zeta\Coloneqq h_\mathrm{m}(z).
$$
On the original program alphabet, we apply the monitor
after relabeling each letter in $O$ as $o$.
Let $v=\lambda\zeta$ be the absorbing error transformation.
In the separating quotient $M_\mathrm{s}$, the marker
images $\lambda_+$ and $\lambda_-$ are distinct. Write
$\lambda_{+-}=\lambda_+\lambda_-$.

\begin{lemma}[Canonical quotient of the worked property]\label{lem:canonical-monitor}
The empty-word-isolated transition monoid $M_{\mathrm m}$
of the three-state monitor is isomorphic to $M_E$.
\end{lemma}

\begin{proof}
The monitor recognizes the property by avoiding its
absorbing error state. For a finite word, the induced
transformation and the empty-word distinction determine
acceptance. For an infinite concatenation, the sequence
of block transformations determines the states at the
block boundaries. Since error is absorbing, it is reached
during the run exactly when it is reached at a boundary.
Thus the monitor morphism is adequate, and its kernel
refines $\equiv_E$ by
Theorem~\ref{thm:canonical-adequate-quotient}.

Conversely, suppose two nonempty words induce different
transformations. Choose a state on which the
transformations differ and a finite prefix reaching that
state from the initial state. Every monitor state is
reachable. An empty suffix distinguishes error from
either safe state, and the suffix $z$ distinguishes the
unmarked and marked safe states. Hence a finite context
distinguishes the two words in $E^*$. Both quotients
isolate $\epsilon$, so their kernels coincide.
\end{proof}

For any of the three quotients, the accepting idempairs are
$$
  \alpha_\cip(E)
  =
  \{(P,S)\in M^\circ:\pi_\mathrm{m}(P)\neq v\}
  \setminus\{(e,e)\},
$$
where $\pi_\mathrm{m}$ is the projection onto $M_\mathrm{m}$.
The empty pair is excluded by our LTL convention.
The idempair condition $PS=P$ ensures that a later period
cannot first introduce an error without the prefix class
already recording it.

\begin{table*}[t]
\centering
\begin{tabular}{lrrrrrr}
\hline
Quotient & $|M|$ & $|M^\circ|$ & $|\alpha_\cip(E)|$
 & Structural finite & Structural infinite & Violating\\\hline
$M_\ssc$ & 815 & 19\,101 & 544 & 8 & 4 & 3\\
$M_\mathrm{s}$ & 10 & 35 & 27 & 6 & 4 & 1\\
$M_\mathrm{m}$ & 6 & 17 & 11 & 4 & 2 & 1\\\hline
\end{tabular}
\caption{Quotient sizes and structural ILI values computed with the
$\omega$-iteration semantics of Theorem~\ref{thm:ili-pow-sound}.
The last column counts violating idempairs in the structural result.}
\label{tab:algebra-case}
\end{table*}

\subsection{Structural ILI Calculation}
\label{ssec:eval-ili}

Let $h$ be the SSC homomorphism, $a=h(o)$, $e=h(\epsilon)$,
and
$$
  m_{ijk}\triangleq h(o\ell_+^i o\ell_-^j oz^k o),
  \qquad i,j,k\in\{0,1\}.
$$
Their signatures are
$$
  \begin{aligned}
    K(m_{ij0})
      &\triangleq (A_o,\ A_+\text{ if }i,\ A_-\text{ if }j),\\
    K(m_{ij1})
      &\triangleq (C_o,\ C_+\text{ if }i,\ C_-\text{ if }j,
          D,A_o).
  \end{aligned}
$$
Here $K(m)$ denotes the reduced list defining the SSC class $m$.
Conditional entries are omitted when their bit is zero.

We have $a^2=a$.
A completed loop iteration has class $a$, the finite loop
contributes $a$, and direct infinite repetition contributes
$\Omega=\{(a,a)\}$.
Using the $\omega$-iteration variant of structural ILI,
$$
  \begin{aligned}
    \hat\Sem_{\ili,\mathrm{pow}}^+\sem{P}
      &=\{(m_{ijk},e):i,j,k\in\{0,1\}\},\\
    \hat\Sem_{\ili,\mathrm{pow}}^\omega\sem{P}
      &=\{(m_{ij0},a):i,j\in\{0,1\}\}.
  \end{aligned}
$$
These sets are closed.
For the infinite values, all loop blocks belong to $O^+$,
and the displayed patches are isolated in the overlap graph.
A finite value violates the property exactly when
$k=1$ and $i+j>0$, giving three violations.

The concrete ILI result is only
$$
  \Sem_\ili\sem{P}
  =
  \{(m_{100},e),(m_{010},e),(m_{001},e)\}.
$$
Projecting the structural result to $M_\mathrm{m}$ gives
$$
  \{(a,e),(\lambda,e),(\zeta,e),(v,e),
      (a,a),(\lambda,a)\}.
$$
In this display, $a=h_\mathrm{m}(o)$ and $e=h_\mathrm{m}(\epsilon)$. Its error value $(v,e)$ prevents verification.
Table~\ref{tab:algebra-case} gives the corresponding counts
for all three quotients.

\subsection{IIP: Widening and Temporal Distinctions}
\label{ssec:eval-iip}

The following recurrences count completed loop iterations;
the reference work counters below use edge-level sweeps.

With $M_\mathrm{s}$, loop-header prefix coordinates distinguish
the markers.
The resulting abstract intervals for $x$ after at most n completed iterations are
$$
  \begin{aligned}
    \mathcal U_n(p_+)(x)&=[1,2^n],\\
    \mathcal U_n(p_-)(x)&=[-2^n,-1],\\
    \mathcal U_n(p_0)(x)&=[0,0],
  \end{aligned}
$$
Here $p_\pm=(\lambda_\pm,e)$ and $p_0=(a,e)$.
In each calculation, $a$, $\zeta$, and $e$ denote the images
of $o$, $z$, and $\epsilon$ in the quotient under discussion.
The $y$ coordinate is unrestricted because the initial inputs
are unrestricted.
The first two chains do not stabilize.

Pointwise widening gives
$$
  \begin{aligned}
    [1,1]\nabla[1,2]&=[1,\infty),\\
    [-1,-1]\nabla[-2,-1]&=(-\infty,-1].
  \end{aligned}
$$
These bounds are inductive under doubling.
The $x=0$ edge is therefore infeasible for both marked
coordinates.
The resulting mixed abstraction is
$$
  \left\{
    (\lambda_+,e),(\lambda_-,e),(\zeta,e),
    (a,a),(\lambda_+,a),(\lambda_-,a)
  \right\}.
$$
It is contained in $\alpha_\cip(E)$.
SSC preserves the same distinction and also verifies the
property.

With $M_\mathrm{m}$, both marked histories share one support:
$$
  \mathcal U_n((\lambda,e))(x)=[-2^n,2^n].
$$
Zero is introduced by interval hull already at $n=0$.
Widening then gives
$$
  [-1,1]\nabla[-2,2]=\mathbb Z.
$$
The converged result is
$$
  \{(\lambda,e),(\zeta,e),(v,e),(a,a),(\lambda,a)\}.
$$
Thus widening ensures convergence but cannot repair the
convexity loss caused by merging the temporal histories.
Changing widening thresholds alone cannot remove this
interior hole.

\subsection{IVF: Extrapolation and State Distinctions}
\label{ssec:eval-ivf}

Keep $M_\mathrm{m}$ and compare
$$
  \begin{aligned}
    \Pi_0
      &=\{\mathbb Z_x\}\times\{y\leq0,y>0\},\\
    \Pi_1
      &=\{x<0,x=0,x>0\}\times\{y\leq0,y>0\}.
  \end{aligned}
$$
They have two and six box cells, respectively.

At the loop header, write $a=h_\mathrm{m}(o)$,
$c=h_\mathrm{m}(ozo)$, and $e=h_\mathrm{m}(\epsilon)$.
For $t\in M_\mathrm{m}$, put $\eta_t=\{(t,e)\}$.
Finite backward unfolding gives
$$
  G_n^+(x,y)=
  \begin{cases}
    \eta_c,&x=0,\ y\leq n,\\
    \eta_a,&x\neq0,\ y\leq n,\\
    \emptyset,&y>n.
  \end{cases}
$$
The recurrence uses the successor $(2x,y-1)$.
Its moving boundary does not stabilize.

With $\Pi_1$,
$$
  (\mathsf{extrap}_{\Pi_1}G_1^+)(x,y)=
  \begin{cases}
    \eta_c,&x=0,\\
    \eta_a,&x\neq0.
  \end{cases}
$$
This function is stable:
doubling preserves zero/nonzero, and the extrapolated value
no longer depends on the countdown layer.

For the loop-only infinite bound $\Omega=\{(a,a)\}$,
filtering once by the guard and then unfolding $n$ more
iterations gives candidate support $y>n$.
The retained partition instead stabilizes with $\Omega$ on
$y>0$.
These candidates are spurious but contain no $z$.

Backward propagation through the initial assignments gives
$$
  \widehat I_{\ivf,\Pi_1}
  =
  \{(\lambda,e),(\zeta,e),(a,a),(\lambda,a)\}
  \subseteq\alpha_\cip(E).
$$
Under $\Pi_0$, zero and nonzero cases are merged, allowing
both $\eta_a$ and $\eta_c$ from marked states.
Its result is the six-element structural result in
$M_\mathrm{m}$ and does not verify the property.

For example, in the $y\leq 0$ cell, the compiled graph admits a
path that visits the positive marker, exits the loop immediately,
and takes the zero guard. Each edge has a feasible instance in its
source cell. Along a concrete execution taking the positive marker,
however, $x=1$ when the zero guard is tested. The compiled cell
edges depend only on the numerical partition, so the violating
word remains admitted with any adequate temporal quotient.

\subsection{Work Counts and Precision Trade-offs}
\label{ssec:analysis-tradeoffs}

We count operations by evaluating the transfer equations
for the program in Section~\ref{ssec:eval-specification}.
The forward calculation uses synchronous sweeps, ordinary
interval widening with zero delay, and no narrowing.
On each sweep, we count one guarded postimage call per edge
and nonbottom source history coordinate, including calls
that return bottom. The final unchanged sweep is included.

For IVF, we compute one preimage per edge and target cell.
We retain a cell edge when the source cell's box intersects
that preimage. The resulting cell transitions are reused
throughout backward iteration. The infinite calculations
use the state-forgetting control-flow language as their
common temporal reference.

We computed the reported IIP and IVF counts using the
accompanying program, available at
\url{https://github.com/zayn7lie/ssc4ltl}.
A separate script reproduced the guarded postimage and
active-box counts for IIP and the preimage and retained
cell-edge counts for IVF.

\begin{table*}[t]
\centering
\begin{tabular}{llllrrc}
\hline
Analysis & Quotient & Numerical representation & Reached size
 & $|\widehat I^+|$ & $|\widehat I^\omega|$
 & Verifies $\varphi$\\\hline
IIP & $M_\ssc$ & one box per history
 & 24 active boxes & 3 & 3 & Yes\\
IIP & $M_\mathrm{s}$ & one box per history
 & 24 active boxes & 3 & 3 & Yes\\
IIP & $M_\mathrm{m}$ & one box per history
 & 21 active boxes & 3 & 2 & No\\
IVF & $M_\mathrm{m}$ & $\Pi_0$
 & 2 cells, 27 cell edges & 4 & 2 & No\\
IVF & $M_\mathrm{m}$ & $\Pi_1$
 & 6 cells, 63 cell edges & 2 & 2 & Yes\\\hline
\end{tabular}
\caption{Reference results for the same program and box operations.
IIP uses prefix endpoints; IVF uses entry-state partitions.
Reached sizes are representation-specific quantities.}
\label{tab:state-case}
\end{table*}

For IIP, $M_\mathrm{m}$ requires 176 guarded postimage calls
during fixed-point solving;
$M_\mathrm{s}$ and SSC each require 209.
For IVF, compiling cell transitions requires 28 preimage
calls for $\Pi_0$ and 84 for $\Pi_1$.
Compilation performs at most $sK^2$ box-intersection tests.
The resulting cell edges are reused during backward iteration.
These work categories are not compared as equal-cost operations.
The counts exclude quotient construction and final language
projection.

The example has $N=11$ program labels, $s=14$ control-flow
edges, and $d=2$ variables.

Let $q=|M|$, $r=|M^\circ|$, and let $c_M$ be the number
of overlap classes. If $p$ and $q'$ lie in the same
overlap class, then $\cl{\{p\}}=\cl{\{q'\}}$. Thus
Definition~\ref{def:iip} gives
$\alpha_\iip(T)(p)=\alpha_\iip(T)(q')$ for every
concrete trace set $T$.

An arbitrary full IIP table can also be compressed
without changing its concretization. Replace the values
within each overlap class by their meet. Concretization
requires a trace to satisfy every coordinate in its
class, and $\gamma'$ preserves meets.

A dense full mixed IIP table has $Nr$ raw coordinates
and can be stored in $Nc_M$ coordinates after compression.
The effective forward prefix table still has a dense
bound of $Nq$ boxes, since every finite idempair is
a singleton overlap class. For IVF, the finite and
infinite values together can be stored in $NKc_M$
membership bits, in addition to the state regions and
at most $sK^2$ cached cell transitions.

In this example, $M_\ssc$, $M_\mathrm{s}$, and
$M_\mathrm{m}$ have $4\,257$, $35$, and $17$ overlap
classes, respectively.

Quotient reduction from SSC to $M_\mathrm{s}$ preserves the
needed histories and sharply reduces the algebra sizes.
Further property-preserving reduction to $M_\mathrm{m}$ loses
precision for the effective one-box IIP analysis.
IVF retains this smaller quotient by spending more numerical
regions.

IIP widens growing intervals, and IVF extrapolates predecessor
regions across a fixed partition. The finer partition preserves the
distinction between zero and nonzero values of $x$.
Their remaining infinite idempairs show that these results
prove safety while leaving universal termination unestablished.

The configurations differ in propagation direction and in how they
represent the relation between states and temporal behaviors.
At a fixed state--temporal relation, the relevant nonconvex
support can also be retained by disjunctive IIP using separate
negative and positive boxes.
The example therefore demonstrates a trade-off between
quotient distinctions, state partitions, and numerical domains.
It does not establish uniform superiority of either analysis.
Runtime and memory claims require a broader implementation
study.

\section{Related work}\label{sec:relat}

\paragraph{B\"uchi abstraction.}
Hofmann and Chen~\cite{hofmann2014abstract} represent finite and
infinite trace languages by overlap-closed sets of linked pairs,
which they call patches. We use their abstraction and its exact
$\omega$-iteration operation with property-adequate quotients.
SSC supplies such a quotient directly from an LTL formula, and
the correlated analyses use its classes to retain information
about program states.

\paragraph{Algebraic recognition.}
Cohen, Perrin, and Pin~\cite{cohen1993expressive} use wreath products
to relate temporal definability on finite words to aperiodicity.
Diekert and Gastin~\cite{diekert2008firstorder} survey the
relationships among first-order definability, temporal logic, and
aperiodicity over finite and infinite words. Th\'erien and
Wilke~\cite{therien2002temporal} connect temporal substitution with
semidirect products and use that connection to characterize the
Until hierarchy. The SSC rule for Until gives an explicit instance
of this algebraic approach. It records suffix classes in order of
first occurrence. Multiplication acts on those lists by right
multiplication in the operand quotient, followed by deletion of
repeated entries. Lemma~\ref{lem:ssc-ltl} proves that the resulting
signatures preserve satisfaction under block substitution in
finite and infinite concatenations. Ad\'amek, Milius, and
Urbat~\cite{adamek2018categorical} develop a categorical account of
syntactic monoids, providing a broader setting for algebraic
recognition.

\paragraph{Automata translations and right congruences.}
Translations to parity automata through limit-deterministic
B\"uchi automata~\cite{esparza2017ltl} and to unambiguous
B\"uchi automata~\cite{jantsch2021ltl} provide state-complexity
baselines. Our size comparison measures the monoids supplied to
the same linked-pair analysis. Angluin and
Fisman~\cite{angluin2021regular} study when a leading right
congruence suffices for $\omega$-regular recognition. Families of
DFAs supplement that congruence with prefix-dependent progress
automata~\cite{li2023novel}. On the infinite-word restriction of
the property, SSC preserves both right-context membership and
membership of ultimately periodic words. These are the tests used
by the leading and progress congruences. SSC uses a single
two-sided congruence for concatenation of finite blocks.

\paragraph{LTL software model checking.}
Cook et al.~\cite{cook2007proving} instrument programs with their
temporal specifications and reduce liveness verification to fair
termination. Dietsch et al.~\cite{dietsch2015fairness} first check
finite prefixes of candidate violating paths for infeasibility,
which can discharge some obligations before a ranking function
is needed. With a monitor-induced quotient, our forward analysis
also operates on a product of the program and a finite monitor.
The worked example isolates a precision issue in that product.
When the canonical quotient merges the two marked histories,
their interval hull admits the infeasible zero branch.

\paragraph{Temporal and numerical abstraction.}
Forward IIP is an instance of trace
partitioning~\cite{mauborgne2005trace,rival2007trace} in which the
quotient image of a prefix selects a numerical
box~\cite{mine2017tutorial}. The entry-state partition in backward IVF
is related to the decision-tree domains of Urban and
Min\'e~\cite{urban2014decision} and the piecewise ranking-function
domains of Courant and Urban~\cite{courant2017precise}. IVF assigns
each cell a set of possible temporal behaviors. Urban and
Min\'e also infer preconditions for guarantee and recurrence
properties~\cite{urban2015proving,urban2017inference}. Urban,
Ueltschi, and M\"uller~\cite{urban2018abstract} derive a semantics
for branching-time CTL from operational traces and infer
sufficient preconditions, using underapproximating operators
for existential path quantification.

\paragraph{Structural trace semantics and verification.}
Cousot and Cousot~\cite{cousot2000temporal} study soundness and
completeness of trace abstractions for temporal calculi, including
an extended $\mu$-calculus. Urabe, Shimizu, and
Hasuo~\cite{urabe2016coalgebraic} characterize B\"uchi and parity
trace semantics using least and greatest fixed points. Georgiou,
Gleiss, and Kov\'acs~\cite{georgiou2020trace} automate loop
partial-correctness proofs using first-order trace logic.
Ioannidis et al.~\cite{ioannidis2025structural} develop Ticl for
compositional, mechanized proofs of safety and liveness. Our
structural equations compute overapproximations of maximal
finite and infinite executions, and verification reduces to
inclusion in the linked-pair abstraction of the specification.

\section{Conclusion}\label{sec:concl}

We established a direct syntax-directed
construction of finite monoid congruences
adequate for mixed LTL specifications,
together with explicit size bounds and
an effective enumeration procedure.
The canonical adequate quotient characterizes
the temporal distinctions needed for
recognizing a property, while the correlated
analyses show that additional distinctions
can be necessary for effective numerical
verification.

By combining these quotients with closed
idempair abstraction and state-sensitive
forward and backward analyses, we obtain
sound terminating verification procedures
under the stated abstraction and convergence
assumptions.

The examples demonstrate
that temporal quotienting and numerical partitioning jointly
determine verification precision, and distinguish dedicated
$\omega$-iteration from ordinary abstract greatest fixed points.
These results provide a syntax-directed construction connecting
temporal recognition with state-sensitive abstract interpretation.

Future work will assess the practical precision and computational
cost of the proposed analyses on infinite-state programs, comparing
quotient choices and numerical domains with existing verification
approaches. Property saturation provides a correctness constraint
for investigating quotient refinement and reduction as means of
balancing precision against cost. In particular, quotient selection
must account for history distinctions needed to preserve numerical
correlations, even when coarser quotients recognize the same property.
Since the idempair framework already accommodates
$\omega$-regular properties beyond LTL, another direction is to
develop syntax-directed quotient constructions for richer
specification languages and investigate policy-directed quotient
selection.

\section{AI Disclosure}

We used large language models to help organize and polish the
manuscript, refine definitions and proof arguments, and develop the
SSC Python implementation. The authors take responsibility for the
manuscript and implementation.

\bibliographystyle{ACM-Reference-Format}
\bibliography{ref.bib}

@inproceedings{urban2014decision,
  title = {A {{Decision Tree Abstract Domain}} for {{Proving Conditional Termination}}},
  booktitle = {Static {{Analysis}}},
  author = {Urban, Caterina and Min{\'e}, Antoine},
  editor = {{M{\"u}ller-Olm}, Markus and Seidl, Helmut},
  year = 2014,
  pages = {302--318},
  publisher = {Springer International Publishing},
  address = {Cham},
  doi = {10.1007/978-3-319-10936-7_19},
  isbn = {978-3-319-10936-7}
}

@inproceedings{urban2015proving,
  title = {Proving {{Guarantee}} and {{Recurrence Temporal Properties}} by {{Abstract Interpretation}}},
  booktitle = {Verification, {{Model Checking}}, and {{Abstract Interpretation}}},
  author = {Urban, Caterina and Min{\'e}, Antoine},
  editor = {D'Souza, Deepak and Lal, Akash and Larsen, Kim Guldstrand},
  year = 2015,
  pages = {190--208},
  publisher = {Springer},
  address = {Berlin, Heidelberg},
  doi = {10.1007/978-3-662-46081-8_11},
  isbn = {978-3-662-46081-8}
}

@article{urban2017inference,
  title = {Inference of Ranking Functions for Proving Temporal Properties by Abstract Interpretation},
  author = {Urban, Caterina and Min{\'e}, Antoine},
  year = 2017,
  journal = {Computer Languages, Systems \& Structures},
  series = {Special Issue on the 16th {{International Conference}} on {{Verification}}, {{Model Checking}}, and {{Abstract Interpretation}} ({{VMCAI}} 2015)},
  volume = {47},
  pages = {77--103},
  issn = {1477-8424},
  doi = {10.1016/j.cl.2015.10.001},
  urldate = {2026-10-08}
}

@article{arnold1985syntactic,
  title = {A Syntactic Congruence for Rational {$\omega$}-Languages},
  author = {Arnold, Andr{\'e}},
  year = 1985,
  journal = {Theoretical Computer Science},
  series = {Third {{Conference}} on {{Foundations}} of {{Software Technology}} and {{Theoretical Computer Science}}},
  volume = {39},
  pages = {333--335},
  issn = {0304-3975},
  doi = {10.1016/0304-3975(85)90148-3},
  urldate = {2026-05-31}
}

@inproceedings{courant2017precise,
  title = {Precise {{Widening Operators}} for {{Proving Termination}} by {{Abstract Interpretation}}},
  booktitle = {Tools and {{Algorithms}} for the {{Construction}} and {{Analysis}} of {{Systems}}},
  author = {Courant, Nathana{\"e}l and Urban, Caterina},
  editor = {Legay, Axel and Margaria, Tiziana},
  year = 2017,
  pages = {136--152},
  publisher = {Springer},
  address = {Berlin, Heidelberg},
  doi = {10.1007/978-3-662-54577-5_8},
  isbn = {978-3-662-54577-5}
}

@book{cousot2021principles,
  title = {Principles of {{Abstract Interpretation}}},
  author = {Cousot, Patrick},
  year = 2021,
  publisher = {The MIT Press},
  address = {Cambridge},
  isbn = {978-0-262-36152-1}
}

@inproceedings{hofmann2014abstract,
  title = {Abstract Interpretation from {{B\"uchi}} Automata},
  booktitle = {Proceedings of the {{Joint Meeting}} of the {{Twenty-Third EACSL Annual Conference}} on {{Computer Science Logic}} ({{CSL}}) and the {{Twenty-Ninth Annual ACM}}/{{IEEE Symposium}} on {{Logic}} in {{Computer Science}} ({{LICS}})},
  author = {Hofmann, Martin and Chen, Wei},
  year = 2014,
  series = {{{CSL-LICS}} '14},
  pages = {1--10},
  publisher = {Association for Computing Machinery},
  address = {New York, NY, USA},
  doi = {10.1145/2603088.2603127},
  urldate = {2025-11-23},
  isbn = {978-1-4503-2886-9}
}

@article{maler1997syntactic,
  title = {On Syntactic Congruences for {$\omega$}-Languages},
  author = {Maler, Oded and Staiger, Ludwig},
  year = 1997,
  journal = {Theoretical Computer Science},
  series = {Formal {{Language Theory}}},
  volume = {183},
  number = {1},
  pages = {93--112},
  issn = {0304-3975},
  doi = {10.1016/S0304-3975(96)00312-X},
  urldate = {2026-05-31}
}

@incollection{perrin2004semigroups,
  author       = {Dominique Perrin and
                  Jean{-}Eric Pin},
  title        = {Infinite words - automata, semigroups, logic and games},
  series       = {Pure and applied mathematics series},
  volume       = {141},
  publisher    = {Elsevier Morgan Kaufmann},
  year         = {2004},
  isbn         = {978-0-12-532111-2},
  bibsource    = {dblp computer science bibliography, https://dblp.org}
}

@inproceedings{cousot2019syntactic,
  title = {Syntactic and {{Semantic Soundness}} of {{Structural Dataflow Analysis}}},
  booktitle = {Static {{Analysis}}},
  author = {Cousot, Patrick},
  editor = {Chang, Bor-Yuh Evan},
  year = 2019,
  pages = {96--117},
  publisher = {Springer International Publishing},
  address = {Cham},
  doi = {10.1007/978-3-030-32304-2_6},
  isbn = {978-3-030-32304-2}
}

@article{buchi1960weak,
  title = {Weak {{Second-Order Arithmetic}} and {{Finite Automata}}},
  author = {B{\"u}chi, J. Richard},
  year = 1960,
  journal = {Mathematical Logic Quarterly},
  volume = {6},
  number = {1-6},
  pages = {66--92},
  publisher = {John Wiley \& Sons, Ltd},
  issn = {1521-3870},
  doi = {10.1002/malq.19600060105},
  urldate = {2026-11-24}
}

@incollection{richardbuchi1962decision,
  author    = {J. Richard B{\"u}chi},
  title     = {On a Decision Method in Restricted
               Second Order Arithmetic},
  booktitle = {Logic, Methodology and Philosophy of Science:
               Proceedings of the 1960 International Congress},
  editor    = {Ernest Nagel and Patrick Suppes and Alfred Tarski},
  publisher = {Stanford University Press},
  pages     = {1--11},
  year      = {1962}
}

@book{mcnaughton1971counterfree,
  title = {Counter-{{Free Automata}} ({{M}}.{{I}}.{{T}}. Research Monograph No. 65)},
  author = {McNaughton, Robert and Papert, Seymour A.},
  year = 1971,
  publisher = {The MIT Press},
  isbn = {978-0-262-13076-9}
}

@article{wolper1983temporal,
  title = {Temporal Logic Can Be More Expressive},
  author = {Wolper, Pierre},
  year = 1983,
  journal = {Information and Control},
  volume = {56},
  number = {1},
  pages = {72--99},
  issn = {0019-9958},
  doi = {10.1016/S0019-9958(83)80051-5},
  urldate = {2026-10-19}
}

@article{mine2017tutorial,
  title = {Tutorial on {{Static Inference}} of {{Numeric Invariants}} by {{Abstract Interpretation}}},
  author = {Min{\'e}, Antoine},
  year = 2017,
  journal = {Foundations and Trends in Programming Languages},
  volume = {4},
  number = {3-4},
  pages = {120--372},
  issn = {2325-1107},
  doi = {10.1561/2500000034},
  urldate = {2026-11-09}
}

@inproceedings{degiacomo2013linear,
  title = {Linear Temporal Logic and Linear Dynamic Logic on Finite Traces},
  booktitle = {Proceedings of the {{Twenty-Third}} International Joint Conference on {{Artificial Intelligence}}},
  author = {De Giacomo, Giuseppe and Vardi, Moshe Y.},
  year = 2013,
  series = {{{IJCAI}} '13},
  pages = {854--860},
  publisher = {AAAI Press},
  address = {Beijing, China},
  urldate = {2026-11-11},
  isbn = {978-1-57735-633-2}
}

@article{vardi1994reasoning,
  title = {Reasoning about {{Infinite Computations}}},
  author = {Vardi, M. Y. and Wolper, P.},
  year = 1994,
  journal = {Information and Computation},
  volume = {115},
  number = {1},
  pages = {1--37},
  issn = {0890-5401},
  doi = {10.1006/inco.1994.1092},
  urldate = {2026-11-24}
}

@article{therien2002temporal,
  title = {Temporal {{Logic}} and {{Semidirect Products}}: {{An Effective Characterization}} of the  {{Until Hierarchy}}},
  shorttitle = {Temporal {{Logic}} and {{Semidirect Products}}},
  author = {Th{\'e}rien, Denis and Wilke, Thomas},
  year = 2002,
  journal = {SIAM Journal on Computing},
  volume = {31},
  number = {3},
  pages = {777--798},
  issn = {0097-5397},
  doi = {10.1137/S0097539797322772},
  urldate = {2026-11-12}
}

@inproceedings{esparza2017ltl,
  title = {From {{LTL}} and {{Limit-Deterministic B\"uchi Automata}} to {{Deterministic Parity Automata}}},
  booktitle = {Tools and {{Algorithms}} for the {{Construction}} and {{Analysis}} of {{Systems}}},
  author = {Esparza, Javier and K{\v r}et{\'i}nsk{\'y}, Jan and Raskin, Jean-Fran{\c c}ois and Sickert, Salomon},
  editor = {Legay, Axel and Margaria, Tiziana},
  year = 2017,
  pages = {426--442},
  publisher = {Springer},
  address = {Berlin, Heidelberg},
  doi = {10.1007/978-3-662-54577-5_25},
  isbn = {978-3-662-54577-5}
}

@article{jantsch2021ltl,
  title = {From {{LTL}} to Unambiguous {{B\"uchi}} Automata via Disambiguation of Alternating Automata},
  author = {Jantsch, Simon and M{\"u}ller, David and Baier, Christel and Klein, Joachim},
  year = 2021,
  journal = {Formal Methods in System Design},
  volume = {58},
  number = {1},
  pages = {42--82},
  issn = {1572-8102},
  doi = {10.1007/s10703-021-00379-z},
  urldate = {2026-11-12}
}

@article{angluin2021regular,
  title = {Regular {\emph{{$\omega$}}}-Languages with an Informative Right Congruence},
  author = {Angluin, Dana and Fisman, Dana},
  year = 2021,
  journal = {Information and Computation},
  series = {Special {{Issue}} on {{Ninth International Symposium}} on {{Games}}, {{Automata}}, {{Logics}} and {{Formal Verification}} ({{GandALF}} 2018)},
  volume = {278},
  pages = {104598},
  issn = {0890-5401},
  doi = {10.1016/j.ic.2020.104598},
  urldate = {2026-11-12}
}

@inproceedings{li2023novel,
  title = {A {{Novel Family}} of~{{Finite Automata}} for~{{Recognizing}} and~{{Learning}} $\omega$-{{Regular Languages}}},
  booktitle = {Automated {{Technology}} for {{Verification}} and {{Analysis}}},
  author = {Li, Yong and Schewe, Sven and Tang, Qiyi},
  editor = {Andr{\'e}, {\'E}tienne and Sun, Jun},
  year = 2023,
  pages = {53--73},
  publisher = {Springer Nature Switzerland},
  address = {Cham},
  doi = {10.1007/978-3-031-45329-8_3},
  isbn = {978-3-031-45329-8}
}

@inproceedings{mauborgne2005trace,
  title = {Trace {{Partitioning}} in {{Abstract Interpretation Based Static Analyzers}}},
  booktitle = {Programming {{Languages}} and {{Systems}}},
  author = {Mauborgne, Laurent and Rival, Xavier},
  editor = {Sagiv, Mooly},
  year = 2005,
  pages = {5--20},
  publisher = {Springer},
  address = {Berlin, Heidelberg},
  doi = {10.1007/978-3-540-31987-0_2},
  isbn = {978-3-540-31987-0}
}

@inproceedings{urabe2016coalgebraic,
  title = {Coalgebraic {{Trace Semantics}} for {{Buechi}} and {{Parity Automata}}},
  booktitle = {27th {{International Conference}} on {{Concurrency Theory}} ({{CONCUR}} 2016)},
  author = {Urabe, Natsuki and Shimizu, Shunsuke and Hasuo, Ichiro},
  editor = {Desharnais, Jos{\'e}e and Jagadeesan, Radha},
  year = 2016,
  series = {Leibniz {{International Proceedings}} in {{Informatics}} ({{LIPIcs}})},
  volume = {59},
  pages = {24:1--24:15},
  publisher = {Schloss Dagstuhl -- Leibniz-Zentrum f\"ur Informatik},
  address = {Dagstuhl, Germany},
  issn = {1868-8969},
  doi = {10.4230/LIPIcs.CONCUR.2016.24},
  urldate = {2026-11-19},
  isbn = {978-3-95977-017-0}
}

@article{adamek2018categorical,
  title = {A {{Categorical Approach}} to {{Syntactic Monoids}}},
  author = {Adamek, Ji{\v r}{\'i} and Milius, Stefan and Urbat, Henning},
  year = 2018,
  journal = {Logical Methods in Computer Science},
  volume = {Volume 14, Issue 2},
  publisher = {Episciences.org},
  issn = {1860-5974},
  doi = {10.23638/LMCS-14(2:9)2018},
  urldate = {2026-12-09}
}

@inproceedings{georgiou2020trace,
  title = {Trace {{Logic}} for {{Inductive Loop Reasoning}}},
  booktitle = {2020 {{Formal Methods}} in {{Computer Aided Design}} ({{FMCAD}})},
  author = {Georgiou, Pamina and Gleiss, Bernhard and Kov{\'a}cs, Laura},
  year = 2020,
  pages = {255--263},
  issn = {2708-7824},
  doi = {10.34727/2020/isbn.978-3-85448-042-6_33},
  urldate = {2026-11-12}
}

@article{ioannidis2025structural,
  title = {Structural {{Temporal Logic}} for {{Mechanized Program Verification}}},
  author = {Ioannidis, Eleftherios and Zakowski, Yannick and Zdancewic, Steve and Angel, Sebastian},
  year = 2025,
  journal = {Proceedings of the ACM on Programming Languages},
  volume = {9},
  number = {OOPSLA2},
  pages = {1148--1175},
  doi = {10.1145/3763091},
  urldate = {2026-11-12}
}

@inproceedings{fleischer2015efficient,
  title = {Efficient {{Algorithms}} for {{Morphisms}} over {{Omega-Regular Languages}}},
  booktitle = {35th {{IARCS Annual Conference}} on {{Foundations}} of {{Software Technology}} and {{Theoretical Computer Science}} ({{FSTTCS}} 2015)},
  author = {Fleischer, Lukas and Kufleitner, Manfred},
  editor = {Harsha, Prahladh and Ramalingam, G.},
  year = 2015,
  series = {Leibniz {{International Proceedings}} in {{Informatics}} ({{LIPIcs}})},
  volume = {45},
  pages = {112--124},
  publisher = {Schloss Dagstuhl -- Leibniz-Zentrum f\"ur Informatik},
  address = {Dagstuhl, Germany},
  issn = {1868-8969},
  doi = {10.4230/LIPIcs.FSTTCS.2015.112},
  urldate = {2026-11-18},
  isbn = {978-3-939897-97-2}
}

@article{cousot2009biinductive,
  title = {Bi-Inductive Structural Semantics},
  author = {Cousot, Patrick and Cousot, Radhia},
  year = 2009,
  journal = {Information and Computation},
  series = {Special Issue on {{Structural Operational Semantics}} ({{SOS}})},
  volume = {207},
  number = {2},
  pages = {258--283},
  issn = {0890-5401},
  doi = {10.1016/j.ic.2008.03.025},
  urldate = {2026-11-19}
}

@article{wilke1993algebraic,
  title = {An Algebraic Theory for Regular Languages of Finite and Infinite Words},
  author = {Wilke, Thomas},
  year = 1993,
  journal = {International Journal of Algebra and Computation},
  volume = {3},
  pages = {447--490},
  doi = {10.1142/S0218196793000287}
}

@article{rival2007trace,
  author       = {Xavier Rival and
                  Laurent Mauborgne},
  title        = {The trace partitioning abstract domain},
  journal      = {{ACM} Trans. Program. Lang. Syst.},
  volume       = {29},
  number       = {5},
  pages        = {26},
  year         = {2007},
  url          = {https://doi.org/10.1145/1275497.1275501},
  doi          = {10.1145/1275497.1275501},
  bibsource    = {dblp computer science bibliography, https://dblp.org}
}

@inproceedings{cousot2000temporal,
  title = {Temporal Abstract Interpretation},
  booktitle = {Proceedings of the 27th {{ACM SIGPLAN-SIGACT}} Symposium on {{Principles}} of Programming Languages},
  author = {Cousot, Patrick and Cousot, Radhia},
  year = 2000,
  series = {{{POPL}} '00},
  pages = {12--25},
  publisher = {Association for Computing Machinery},
  address = {New York, NY, USA},
  doi = {10.1145/325694.325699},
  urldate = {2026-11-19},
  isbn = {978-1-58113-125-3}
}

@article{ramsey1930problem,
  title = {On a {{Problem}} of {{Formal Logic}}},
  author = {Ramsey, F. P.},
  year = 1930,
  journal = {Proceedings of the London Mathematical Society},
  volume = {s2-30},
  number = {1},
  pages = {264--286},
  publisher = {John Wiley \& Sons, Ltd},
  issn = {1460-244X},
  doi = {10.1112/plms/s2-30.1.264},
  urldate = {2026-11-24}
}

@inproceedings{cook2007proving,
  title = {Proving That Programs Eventually Do Something Good},
  booktitle = {Proceedings of the 34th Annual {{ACM SIGPLAN-SIGACT}} Symposium on {{Principles}} of Programming Languages},
  author = {Cook, Byron and Gotsman, Alexey and Podelski, Andreas and Rybalchenko, Andrey and Vardi, Moshe Y.},
  year = 2007,
  series = {{{POPL}} '07},
  pages = {265--276},
  publisher = {Association for Computing Machinery},
  address = {New York, NY, USA},
  doi = {10.1145/1190216.1190257},
  urldate = {2026-11-23},
  isbn = {978-1-59593-575-5}
}

@inproceedings{dietsch2015fairness,
  title = {Fairness {{Modulo Theory}}: {{A New Approach}} to {{LTL Software Model Checking}}},
  shorttitle = {Fairness {{Modulo Theory}}},
  booktitle = {Computer {{Aided Verification}}},
  author = {Dietsch, Daniel and Heizmann, Matthias and Langenfeld, Annie-Isabell V. and Podelski, Andreas},
  editor = {Kroening, Daniel and P{\u a}s{\u a}reanu, Corina S.},
  year = 2015,
  pages = {49--66},
  publisher = {Springer International Publishing},
  address = {Cham},
  doi = {10.1007/978-3-319-21690-4_4},
  isbn = {978-3-319-21690-4}
}

@inproceedings{urban2018abstract,
  title = {Abstract {{Interpretation}} of {{CTL Properties}}},
  booktitle = {Static {{Analysis}}},
  author = {Urban, Caterina and Ueltschi, Samuel and M{\"u}ller, Peter},
  editor = {Podelski, Andreas},
  year = 2018,
  pages = {402--422},
  publisher = {Springer International Publishing},
  address = {Cham},
  doi = {10.1007/978-3-319-99725-4_24},
  isbn = {978-3-319-99725-4}
}

@article{cohen1993expressive,
  title = {On the Expressive Power of Temporal Logic},
  author = {Cohen, Jo{\"e}lle and Perrin, Dominique and Pin, Jean-\'Eric},
  year = 1993,
  journal = {Journal of Computer and System Sciences},
  volume = {46},
  number = {3},
  pages = {271--294},
  publisher = {Academic Press},
  issn = {0022-0000},
  doi = {10.1016/0022-0000(93)90005-H},
  urldate = {2026-11-24}
}

@incollection{diekert2008firstorder,
  author    = {Diekert, Volker and Gastin, Paul},
  title     = {First-Order Definable Languages},
  booktitle = {Logic and Automata: History and Perspectives},
  editor    = {Flum, J{\"o}rg and Gr{\"a}del, Erich and Wilke, Thomas},
  series    = {Texts in Logic and Games},
  volume    = {2},
  pages     = {261--306},
  publisher = {Amsterdam University Press},
  year      = {2008},
  url       = {https://lsv.ens-paris-saclay.fr/Publis/PAPERS/PDF/DG-WT08.pdf}
}

\appendix

\section{Definitions}

\begin{definition}[Labels of Programs]\label{def:lab}
The label at or after the component is defined inductively:
\begin{itemize}
  \item For $\Prog \Coloneqq \Sl$,
  $\lat{\Prog} \triangleq \lat{\Sl}$ and
  $\laf{\Prog} \triangleq \laf{\Sl}$.

  \item For $\Sl \Coloneqq \Sl'\,\Stm$,
  $\lat{\Sl} \triangleq \lat{\Sl'}$,
  $\laf{\Sl'} \triangleq \lat{\Stm}$, and
  $\laf{\Sl} \triangleq \laf{\Stm}$.

  \item For $\Sl \Coloneqq \epsilon$,
  $\lat{\Sl} \triangleq \laf{\Sl}$.

  \item For $\Stm \Coloneqq \cb{\{}\Sl\cb{\}}$,
  $\lat{\Stm} \triangleq \lat{\Sl}$ and
  $\laf{\Stm} \triangleq \laf{\Sl}$.

  \item For $\Stm \Coloneqq \cb{while}\cb(\bexp\cb)\Stm_b$,
  $\laf{\Stm_b} \triangleq \lat{\Stm}$.

  \item For $\Stm \Coloneqq \cb{if}\cb(\bexp\cb)\Stm_t$,
  $\laf{\Stm_t} \triangleq \laf{\Stm}$.
\end{itemize}\end{definition}

\begin{definition}[In-labels of a component]\label{def:inlabs}
  We specify all labels in a component $c$ \cite[Section~4.2.6]{cousot2021principles} as $\lin{c}$ defined as:
\begin{itemize}
  \item For $\Prog \Coloneqq \Sl$,
  $\lin{\Prog} \triangleq \lin{\Sl}$.

  \item For $\Sl \Coloneqq \Sl'\,\Stm$,
  $\lin{\Sl} \triangleq \lin{\Sl'} \cup \lin{\Stm}$.

  \item For $\Sl \Coloneqq \epsilon$,
  $\lin{\Sl} \triangleq \emptyset$.

  \item For $\Stm \Coloneqq \cb{\{}\Sl\cb{\}}$,
  $\lin{\Stm} \triangleq \lin{\Sl}$.

  \item For $\Stm \Coloneqq \cb{while}\cb(\bexp\cb)\Stm_b$,
  $\lin{\Stm} \triangleq \{\lat{\Stm}\} \cup \lin{\Stm_b}$.

  \item For $\Stm \Coloneqq \cb{if}\cb(\bexp\cb)\Stm_t$,
  $\lin{\Stm} \triangleq \{\lat{\Stm}\} \cup \lin{\Stm_t}$.

  \item For $\Stm \Coloneqq \cb{;}$ or
  $\Stm \Coloneqq \cbx \mathrel{\cb{=}} \aexp\cb{;}$,
  $\lin{\Stm} \triangleq \{\lat{\Stm}\}$.
\end{itemize}
\end{definition}

\begin{definition}[Expressions Interpretation]\label{def:exp-intp}
  $\aintp{\aexp}: \Envs \to \Vals$ with $\aintp{\cb{1}}\sigma \triangleq 1, \aintp{\cbx}\sigma \triangleq \sigma(\cbx), \aintp{\cmn{\aexp_1}{\aexp_2}}\sigma \triangleq \aintp{\aexp_1}\sigma - \aintp{\aexp_2}\sigma$; $\bintp{B}: \Envs \to \{\true, \false\}$ with
  $$\bintp{\aexp_1 \mathrel{\cb{<}} \aexp_2}\sigma
  \triangleq
  \begin{cases}
    \true, & \aintp{\aexp_1}\sigma < \aintp{\aexp_2}\sigma,\\
    \false, & \text{otherwise},
  \end{cases}$$
  $$\bintp{\bexp_1 \mathbin{\cb{NAND}} \bexp_2}\sigma
  \triangleq
  \begin{cases}
    \false, &
    \bintp{\bexp_1}\sigma = \true
    \land \bintp{\bexp_2}\sigma = \true,\\
    \true, & \text{otherwise}.
  \end{cases}$$
\end{definition}

\begin{definition}[Finite traces]\label{def:fin-trace}
  A finite trace is defined as a nonempty word
  $\pi \Coloneqq s_0\ldots s_n \in \Stts_P^+$
  s.t. $\forall i<n:s_i\to_P s_{i+1}$.
  The transition length is
  $\len{\pi} \triangleq n$, with
  $\fst{\pi} \triangleq s_0$ and
  $\lst{\pi} \triangleq s_n$ with word length $|\pi|=n+1$.
  The set of finite traces is
  $\Trcs_P^+ \triangleq
  \{\pi=s_0\ldots s_n\in\Stts_P^+
  \mid \forall i<n:s_i\to_P s_{i+1}\}$.
\end{definition}

\begin{definition}[Infinite traces]\label{def:inf-trace}
  An infinite trace is an infinite word
  $\pi \Coloneqq s_0s_1\ldots\in\Stts_P^\omega$
  s.t. $\forall i\in\mathbb{N}:
  s_i\to_P s_{i+1}$.
  Define $\len{\pi}\triangleq\omega$ and
  $\fst{\pi}\triangleq s_0$, with $\lst{\pi}$ undefined.
  The set of infinite traces is
  $\Trcs_P^\omega\triangleq
  \{\pi\in\Stts_P^\omega
  \mid \forall i\in\mathbb{N}:
  \pi_i\to_P\pi_{i+1}\}$.
\end{definition}

\section{Proofs}\label{apx:prfs}

\begin{proof}[Proof of Thm.~\ref{thm:cmt-smt}]\labelprf{prf:cmt-smt}
  We prove by structural induction on program components with the inductive hypothesis (IH), $\Sem\sem{c} = \hat\Sem\sem{c}$ with $\Sem^+\sem{c} = \hat\Sem^+\sem{c}$, $\Sem^\omega\sem{c} = \hat\Sem^\omega\sem{c}$:
  \begin{itemize}
    \item For a skip $\Stm\Coloneqq\cb{;}$,
    $\sigma^{\lat{\Stm}}\to_P\sigma^{\laf{\Stm}}$
    by Def.~\ref{def:trans}. Since every execution from
    $\lat{\Stm}$ reaches $\laf{\Stm}$ in one step,
    $\Sem^\omega\sem{\Stm}=\emptyset$ by
    Def.~\ref{def:cmt-sem}. Thus,
    $\Sem\sem{\Stm}=\Sem^+\sem{\Stm}
    =\{\sigma^{\lat{\Stm}}\sigma^{\laf{\Stm}}
    \mid\sigma\in\Envs\}
    =\hat\Sem\sem{\Stm}$
    by Def.~\ref{def:smt-sem}.
    \item For an assignment
    $\Stm\Coloneqq\cassign{\cbx}{\aexp}$,
    $\sigma^{\lat{\Stm}}\to_P
    (\sigma[\cbx\mapsto\aintp{\aexp}\sigma])^{\laf{\Stm}}$
    by Def.~\ref{def:trans}.
    Since every execution reaches $\laf{\Stm}$ in one step,
    $\Sem^\omega\sem{\Stm}=\emptyset$ by
    Def.~\ref{def:cmt-sem}. Thus,
    $\Sem\sem{\Stm}=\Sem^+\sem{\Stm}
    =\{\sigma^{\lat{\Stm}}
    (\sigma[\cbx\mapsto\aintp{\aexp}\sigma])^{\laf{\Stm}}
    \mid\sigma\in\Envs\}
    =\hat\Sem\sem{\Stm}$
    by Def.~\ref{def:smt-sem}.

    \item For an empty statement list
    $\Sl\Coloneqq\epsilon$,
    $\lat{\Sl}=\laf{\Sl}$ by Def.~\ref{def:lab}.
    By Def.~\ref{def:cmt-sem}, no transition is contained in a finite maximal trace as $\lat\Sl = \laf\Sl$ resulting in $\Sem^\omega\sem{\Sl}=\emptyset$.
    Therefore,
    $\Sem\sem{\Sl}=\Sem^+\sem{\Sl}
    =\{\sigma^{\lat{\Sl}}\mid\sigma\in\Envs\}
    =\hat\Sem\sem{\Sl}$
    by Def.~\ref{def:smt-sem}.

    \item For a conditional
    $\Stm\Coloneqq\cif{\bexp}\Stm_t$,
    if $\bintp{\bexp}\sigma=\false$, then
    $\sigma^{\lat{\Stm}}\to_P
    \sigma^{\laf{\Stm}}$ by Def.~\ref{def:trans}, so maximal traces are $\ntest\sem\Stm$.
    If $\bintp{\bexp}\sigma=\true$, then
    $\sigma^{\lat{\Stm}}\to_P
    \sigma^{\lat{\Stm_t}}$ by Def.~\ref{def:trans}.
    Since $\laf{\Stm_t}=\laf{\Stm}$ by
    Def.~\ref{def:lab}, the remaining trace is 
    maximal trace of $\Stm_t$.
    By IH,
    $\Sem\sem{\Stm_t}=\hat\Sem\sem{\Stm_t}$.
    Thus
    $\Sem\sem{\Stm}
    =\ntest\sem\Stm\cup
    (\test\sem\Stm\tcdot\Sem\sem{\Stm_t})
    =\ntest\sem\Stm\cup
    (\test\sem\Stm\tcdot\hat\Sem\sem{\Stm_t})
    =\hat\Sem\sem{\Stm}$
    by Def.~\ref{def:smt-sem}.

    \item For a while loop
    $\Stm\Coloneqq\cwhile{\bexp}\Stm_b$,
    if $\bintp{\bexp}\sigma=\false$, then
    $\sigma^{\lat{\Stm}}\to_P
    \sigma^{\laf{\Stm}}$ by Def.~\ref{def:trans}.
    If $\bintp{\bexp}\sigma=\true$, then
    $\sigma^{\lat{\Stm}}\to_P
    \sigma^{\lat{\Stm_b}}$.

    By IH,
    $\Sem^+\sem{\Stm_b}=\hat\Sem^+\sem{\Stm_b}$
    and
    $\Sem^\omega\sem{\Stm_b}
    =\hat\Sem^\omega\sem{\Stm_b}$.
    So 
    $R_{\Stm}^+
    =\test\sem\Stm\tcdot\Sem^+\sem{\Stm_b}$
    is the set of completed iterations,
    and
    $R_{\Stm}^\omega
    =\test\sem\Stm\tcdot\Sem^\omega\sem{\Stm_b}$
    is the set of traces that diverge
    within the body after a true-guard transition.

    For the finite case, let
    $F(X)\triangleq
    \ntest\sem\Stm\cup(R_{\Stm}^+\tcdot X)$.
    By Defs.~\ref{def:trans} and~\ref{def:cmt-sem},
    induction on the naturals for numbers of completed iterations gives 
    $\{\pi\in\Sem^+\sem{\Stm} \\
    \mid \pi\text{ contains at most }n\text{ completed iterations}\} \\
    =F^{n+1}(\emptyset)$.
    Since
    $F(\bigcup_{n\in\mathbb{N}}X_n)
    =\bigcup_{n\in\mathbb{N}}F(X_n)$
    for any increasing chain $(X_n)_{n\in\mathbb{N}}$,
    we obtain
    $\Sem^+\sem{\Stm}
    =\bigcup_{n\in\mathbb{N}}F^{n+1}(\emptyset)
    =\mu F
    =\hat\Sem^+\sem{\Stm}$
    by Def.~\ref{def:smt-sem}.

    For the infinite case, let
    $G(Y)\triangleq
    R_{\Stm}^\omega\cup(R_{\Stm}^+\tcdot Y)$.
    By Defs.~\ref{def:trans} and~\ref{def:cmt-sem},
    $\Sem^\omega\sem{\Stm}
    =G(\Sem^\omega\sem{\Stm})$.
    So
    $\Sem^\omega\sem{\Stm}\subseteq\nu G$.
    Conversely, by definition of fixed point (fp),
    $\nu G=G(\nu G)$, so
    $\forall\pi\in\nu G$:
    $\pi\in R_{\Stm}^\omega
    \lor
    \exists\rho\in R_{\Stm}^+,
    \pi'\in\nu G:
    \pi=\rho\tcdot\pi'$.
    Since
    $\forall\rho\in R_{\Stm}^+:
    \len{\rho}\geq1$,
    repeated decomposition gives
    $\forall\pi=
    \sigma_0^{\ell_0}\sigma_1^{\ell_1}\ldots
    \in\nu G$:
    $\ell_0=\lat{\Stm}$
    and
    $\forall i\in\mathbb{N}:
    \ell_i\neq\laf{\Stm}$.
    Therefore,
    $\nu G\subseteq\Sem^\omega\sem{\Stm}$
    by Def.~\ref{def:cmt-sem}.

    Therefore,
    $\Sem^\omega\sem{\Stm}
    =\nu G
    =\hat\Sem^\omega\sem{\Stm}$,
    and
    $\Sem\sem{\Stm}
    =\Sem^+\sem{\Stm}\cup\Sem^\omega\sem{\Stm}
    =\hat\Sem^+\sem{\Stm}\cup\hat\Sem^\omega\sem{\Stm}
    =\hat\Sem\sem{\Stm}$.

    \item For a block
    $\Stm\Coloneqq\cbk{\Sl}$,
    $\lat{\Stm}=\lat{\Sl}$ and
    $\laf{\Stm}=\laf{\Sl}$ by Def.~\ref{def:lab}.
    Since the block introduces no additional
    transition by Def.~\ref{def:trans}, its maximal
    traces are $\Sem\sem\Sl$ by
    Def.~\ref{def:cmt-sem}.
    Thus,
    $\Sem\sem{\Stm}
    =\Sem\sem{\Sl}
    =\hat\Sem\sem{\Sl}
    =\hat\Sem\sem{\Stm}$
    by IH and
    Def.~\ref{def:smt-sem}.

    \item For a statement list
    $\Sl\Coloneqq\Sl'\,\Stm$,
    $\lat{\Sl}=\lat{\Sl'}$,
    $\laf{\Sl'}=\lat{\Stm}$, and
    $\laf{\Sl}=\laf{\Stm}$ by
    Def.~\ref{def:lab}.
    Every maximal execution of $\Sl$ either
    diverges in $\Sl'$, or reaches
    $\laf{\Sl'}$ and continues as a maximal
    execution of $\Stm$.
    Therefore,
    $\Sem\sem{\Sl}
    =\Sem\sem{\Sl'}\tcdot\Sem\sem{\Stm}$
    by Defs.~\ref{def:cmt-sem}
    and~\ref{def:trcs-concat}.
    By IH,
    $\Sem\sem{\Sl'}=\hat\Sem\sem{\Sl'}$
    and $\Sem\sem{\Stm}=\hat\Sem\sem{\Stm}$.
    So
    $\Sem\sem{\Sl}
    =\hat\Sem\sem{\Sl'}\tcdot
    \hat\Sem\sem{\Stm}
    =\hat\Sem\sem{\Sl}$
    by Def.~\ref{def:smt-sem}.

    \item For a program
    $\Prog\Coloneqq\Sl$,
    $\lat{\Prog}=\lat{\Sl}$ and
    $\laf{\Prog}=\laf{\Sl}$ by Def.~\ref{def:lab}.
    Thus
    $\Sem\sem{\Prog}
    =\Sem\sem{\Sl}
    =\hat\Sem\sem{\Sl}
    =\hat\Sem\sem{\Prog}$
    by Def.~\ref{def:cmt-sem}, IH, and Def.~\ref{def:smt-sem}.
  \end{itemize}

  Therefore, $\Sem\sem{c}=\hat\Sem\sem{c}$
  for any component $c\in\Pc_P$.
\end{proof}

\begin{proof}[Proof of Thm.~\ref{thm:sound-ilw}]\labelprf{prf:sound-ilw}
  By Defs.~\ref{def:ilw}
  and~\ref{def:trcs-concat},
  $\alpha_\ilw(\pi\tcdot\pi')
  =\alpha_\ilw(\pi)\alpha_\ilw(\pi')$
  for compatible finite $\pi$,
  and infinite left operands are absorbing.
  Thus, $\forall{X,Y\subseteq\Trcs_P}$:
  $\alpha_\ilw(X\tcdot Y)
  \subseteq
  \alpha_\ilw(X)\cdot\alpha_\ilw(Y)$.
  Moreover, $\alpha_\ilw$ is monotone and
  preserves arbitrary unions.

  For any guarded statement $\Stm$,
  $\alpha_\ilw(\test\sem{\Stm})
  \subseteq\test_\ilw\sem{\Stm}$
  and
  $\alpha_\ilw(\ntest\sem{\Stm})
  \subseteq\ntest_\ilw\sem{\Stm}$
  since every concrete guard transition is $\lat{\Stm}$.

  Proof by structural induction
  on program components:

  \begin{itemize}
    \item For a skip $\Stm\Coloneqq\cb{;}$,
    $\Sem_\ilw\sem{\Stm}
    =\alpha_\ilw(
    \{\sigma^{\lat{\Stm}}\sigma^{\laf{\Stm}}
    \mid\sigma\in\Envs\})
    =\{\lat{\Stm}\}
    =\hat\Sem_\ilw\sem{\Stm}$.

    \item For an assignment
    $\Stm\Coloneqq\cassign{\cbx}{\aexp}$,
    $\Sem_\ilw\sem{\Stm} \\
    =\alpha_\ilw(
    \{\sigma^{\lat{\Stm}}
    (\sigma[\cbx\mapsto\aintp{\aexp}\sigma])^{\laf{\Stm}}
    \mid\sigma\in\Envs\})
    =\{\lat{\Stm}\}
    =\hat\Sem_\ilw\sem{\Stm}$.

    \item For an empty statement list
    $\Sl\Coloneqq\epsilon$,
    $\Sem_\ilw\sem{\Sl}
    =\alpha_\ilw(
    \{\sigma^{\lat{\Sl}}\mid\sigma\in\Envs\})
    =\{\epsilon\}
    =\hat\Sem_\ilw\sem{\Sl}$.

    \item For a conditional
    $\Stm\Coloneqq\cif{\bexp}\Stm_t$,
    by Defs.~\ref{def:trans}~and~\ref{def:cmt-sem},
    $\Sem\sem{\Stm}
    =\ntest\sem{\Stm}\cup
    (\test\sem{\Stm}\tcdot\Sem\sem{\Stm_t})$.

    By IH,
    $\Sem_\ilw\sem{\Stm_t}
    \subseteq\hat\Sem_\ilw\sem{\Stm_t}$.
    Therefore,
    $\Sem_\ilw\sem{\Stm}
    \subseteq
    \ntest_\ilw\sem{\Stm}\cup
    (\test_\ilw\sem{\Stm}\cdot
    \Sem_\ilw\sem{\Stm_t})
    \subseteq
    \ntest_\ilw\sem{\Stm}\cup
    (\test_\ilw\sem{\Stm}\cdot
    \hat\Sem_\ilw\sem{\Stm_t})
    =\hat\Sem_\ilw\sem{\Stm}$.

    \item For a while loop
    $\Stm\Coloneqq\cwhile{\bexp}\Stm_b$,
    by IH,
    $\Sem_\ilw^+\sem{\Stm_b}
    \subseteq\hat\Sem_\ilw^+\sem{\Stm_b}$
    and
    $\Sem_\ilw^\omega\sem{\Stm_b}
    \subseteq\hat\Sem_\ilw^\omega\sem{\Stm_b}$.

    By the guard inclusions and words concatenation,
    $\alpha_\ilw(R_{\Stm}^+)
    \subseteq Q_{\Stm}^+$
    and
    $\alpha_\ilw(R_{\Stm}^\omega)
    \subseteq Q_{\Stm}^\omega$,
    where $R_{\Stm}^+$ and $R_{\Stm}^\omega$
    are defined in Def.~\ref{def:smt-sem}
    with Thm.~\ref{thm:cmt-smt}.

    For the finite case, let
    $F(X)\triangleq
    \ntest_\ilw\sem{\Stm}\cup
    (Q_{\Stm}^+\cdot X)$.
    By Defs.~\ref{def:trans}
    and~\ref{def:cmt-sem}, every finite maximal
    execution consists of finitely many completed
    iterations followed by a false-guard transition.
    Therefore,
    $\Sem_\ilw^+\sem{\Stm}
    \subseteq
    \bigcup_{n\in\mathbb{N}}
    (Q_{\Stm}^+)^n\cdot
    \ntest_\ilw\sem{\Stm}
    =\mu F
    =\hat\Sem_\ilw^+\sem{\Stm}$,
    with $(Q_{\Stm}^+)^0\triangleq\{\epsilon\}$ since
    $F$ preserves unions of increasing chains.

    For the infinite case, let
    $G(Y)\triangleq
    Q_{\Stm}^\omega\cup(Q_{\Stm}^+\cdot Y)$
    and $Z\triangleq\Sem_\ilw^\omega\sem{\Stm}$.
    By Defs.~\ref{def:trans}
    and~\ref{def:cmt-sem}, every infinite maximal
    execution either diverges within the body,
    or completes an iteration followed by another
    infinite maximal loop execution.
    By IH, the guard inclusions, and the soundness
    and monotonicity of concatenation,
    $Z\subseteq
    Q_{\Stm}^\omega\cup(Q_{\Stm}^+\cdot Z)
    =G(Z)$.
    Since $G$ is monotone,
    $Z\subseteq\nu G$ by the gfp property.
    Thus,
    $\Sem_\ilw^\omega\sem{\Stm}
    \subseteq\nu G
    =\hat\Sem_\ilw^\omega\sem{\Stm}$.

    Therefore,
    $\Sem_\ilw\sem{\Stm}
    =\Sem_\ilw^+\sem{\Stm}\cup
    \Sem_\ilw^\omega\sem{\Stm}
    \subseteq
    \hat\Sem_\ilw^+\sem{\Stm}\cup
    \hat\Sem_\ilw^\omega\sem{\Stm}
    =\hat\Sem_\ilw\sem{\Stm}$.

    \item For a block $\Stm\Coloneqq\cbk{\Sl}$,
    $\Sem_\ilw\sem{\Stm}
    =\Sem_\ilw\sem{\Sl}
    \subseteq\hat\Sem_\ilw\sem{\Sl}
    =\hat\Sem_\ilw\sem{\Stm}$
    by IH.

    \item For a statement list
    $\Sl\Coloneqq\Sl'\,\Stm$,
    $\Sem_\ilw\sem{\Sl}
    =\alpha_\ilw(
    \Sem\sem{\Sl'}\tcdot\Sem\sem{\Stm})
    \subseteq
    \Sem_\ilw\sem{\Sl'}\cdot
    \Sem_\ilw\sem{\Stm}
    \subseteq
    \hat\Sem_\ilw\sem{\Sl'}\cdot
    \hat\Sem_\ilw\sem{\Stm}
    =\hat\Sem_\ilw\sem{\Sl}$ by Def.~\ref{def:trcs-concat} and IH.

    \item For a program $\Prog\Coloneqq\Sl$,
    $\Sem_\ilw\sem{\Prog}
    =\Sem_\ilw\sem{\Sl}
    \subseteq\hat\Sem_\ilw\sem{\Sl}
    =\hat\Sem_\ilw\sem{\Prog}$
    by IH.
  \end{itemize}

  Therefore,
  $\forall c\in\Pc_P:
  \Sem_\ilw\sem{c}
  \subseteq\hat\Sem_\ilw\sem{c}$.
\end{proof}

\end{document}